\IfFormatAtLeastTF{2023-06-01}{\let\paperKernelLabel\label}{}
\documentclass[pra,aps,10pt,notitlepage,twocolumn,nofootinbib,superscriptaddress]{revtex4-2}
\ifdefined\paperKernelLabel\let\label\paperKernelLabel\fi

\usepackage[utf8]{inputenc}
\usepackage[T1]{fontenc}
\usepackage{lmodern}
\usepackage{amsmath,amssymb,amsthm,mathtools,bm}
\usepackage[dvipsnames]{xcolor}
\usepackage{relsize,soul}
\usepackage{graphicx,booktabs,microtype,needspace}
\usepackage[unicode,hidelinks,hypertexnames=false]{hyperref}

\makeatletter
\@ifclassloaded{revtex4-2}{\@ifpackageloaded{aliasctr}{}{}}{}
\makeatother

\makeatletter
\@ifpackageloaded{theorem}{\@ifpackageloaded{cleveref}{\RequirePackage{etoolbox}
    \AtBeginDocument{\patchcmd{\@thm}{\refstepcounter}{\Hy@theorem@refstepcounter}{}{
        \ifpatchable{\@thm}{\Hy@theorem@refstepcounter}{}{\PackageError{paper-hyperlinks}{Could not defer theorem link targets}{Check the theorem, cleveref and hyperref package versions.}}}}}{}}{}
\makeatother

\makeatletter

\providecommand{\UU}{}\renewcommand{\UU}{\mathbb{U}}

\providecommand{\ket}{}\renewcommand{\ket}[1]{\lvert#1\rangle}
\providecommand{\braket}{}\renewcommand{\braket}[2]{\langle#1\vert#2\rangle}
\providecommand{\ketbra}{}\renewcommand{\ketbra}[2]{\lvert#1\rangle\!\langle#2\rvert}

\newtoks\paper@measure@tokens
\newtoks\paper@native@tokens
\newtoks\paper@op@tokens
\newbox\paper@measurebox
\newbox\paper@nativebox
\newcount\paper@opaque@depth
\newif\ifpaper@scan@usefloor
\newif\ifpaper@scan@native

\def\paper@append#1#2{#1\expandafter{\the#1#2}}
\def\paper@both#1{\paper@append\paper@measure@tokens{#1}\paper@append\paper@native@tokens{#1}}

\def\paper@flatten@init#1{\paper@measure@tokens={}\paper@native@tokens={}\paper@op@tokens={}\paper@opaque@depth=0\relax
  \paper@scan@usefloorfalse\paper@scan@nativefalse
  \paper@scan#1\paper@end@scan}
\def\paper@scan{\futurelet\paper@next\paper@dispatch}
\def\paper@dispatch{\ifx\paper@next\paper@end@scan \let\paper@action\paper@finish
  \else\ifx\paper@next\bgroup \let\paper@action\paper@group
  \else\ifx\paper@next\@sptoken \let\paper@action\paper@space
  \else \let\paper@action\paper@token
  \fi\fi\fi\paper@action}
\def\paper@end@scan{\paper@end@scan}
\def\paper@finish\paper@end@scan{\ifpaper@scan@native
    \paper@measure@tokens=\paper@native@tokens
    \paper@scan@usefloorfalse
  \fi}
\def\paper@group#1{\paper@both{{#1}}\paper@scan}
\def\paper@define@space{\def\paper@space}
\expandafter\paper@define@space\space{\paper@both{ }\paper@scan}

\def\paper@token#1{\ifcsname paper@scan@\string#1\endcsname
    \csname paper@scan@\string#1\endcsname{#1}\else
    \paper@both{#1}\fi
  \paper@resume}
\def\paper@resume{\let\paper@action\paper@continuation
  \let\paper@continuation\paper@scan\paper@action}
\let\paper@continuation\paper@scan
\def\paper@handler#1#2{\expandafter\let\csname paper@scan@\string#1\endcsname#2}
\def\paper@open@opaque#1{\advance\paper@opaque@depth by 1 \paper@both{#1}}
\def\paper@close@opaque#1{\advance\paper@opaque@depth by -1 \paper@both{#1}}
\paper@handler\begin\paper@open@opaque
\paper@handler\end\paper@close@opaque
\paper@handler\left\paper@open@opaque
\paper@handler\right\paper@close@opaque

\def\paper@cell#1{\ifnum\paper@opaque@depth>0 \paper@both{#1}\else\paper@both{{}}\fi}
\paper@handler&\paper@cell
\def\paper@row#1{\ifnum\paper@opaque@depth>0 \paper@both{#1}\else
    \paper@both{{}}\let\paper@continuation\paper@row@options
  \fi}
\def\paper@row@options{\@ifstar{\paper@row@length}{\paper@row@length}}
\def\paper@row@length{\@ifnextchar[{\paper@row@skip}{\paper@scan}}
\def\paper@row@skip[#1]{\paper@scan}
\paper@handler\\\paper@row

\def\paper@bigop#1{\ifnum\paper@opaque@depth>0 \paper@both{#1}\else
    \paper@record@op{#1}\fi}
\def\paper@record@op#1{\paper@append\paper@native@tokens{#1}\paper@append\paper@measure@tokens{#1\nolimits}\paper@append\paper@op@tokens{#1\nolimits}\paper@scan@usefloortrue\let\paper@continuation\paper@limits@check}
\def\paper@limits@check{\@ifnextchar\limits{\paper@save@policy}{\@ifnextchar\nolimits{\paper@save@policy}{\@ifnextchar\displaylimits{\paper@save@policy}{\paper@scan}}}}
\def\paper@save@policy#1{\paper@append\paper@native@tokens{#1}\paper@scan}
\def\paper@register@ops#1{\ifx#1\paper@end@scan \let\paper@action\relax
  \else \paper@handler#1\paper@bigop \let\paper@action\paper@register@ops
  \fi\paper@action}
\paper@register@ops\sum\prod\coprod\bigcup\bigcap\bigsqcup\bigvee\bigwedge
  \bigodot\bigotimes\bigoplus\biguplus\int\oint\lim\limsup\liminf\sup\inf\max\min\paper@end@scan
\def\paper@named@op#1{\ifnum\paper@opaque@depth>0 \paper@both{#1}\else
    \let\paper@continuation\paper@named@check
  \fi}
\def\paper@named@check{\@ifstar{\paper@named@star}{\paper@both{\operatorname}\paper@scan}}
\def\paper@named@star#1{\paper@record@op{\operatorname*{#1}}\paper@resume}
\paper@handler\operatorname\paper@named@op
\def\paper@fraction#1{\ifnum\paper@opaque@depth=0 \paper@scan@nativetrue\fi\paper@both{#1}}
\paper@handler\over\paper@fraction
\paper@handler\atop\paper@fraction
\paper@handler\above\paper@fraction
\paper@handler\choose\paper@fraction
\paper@handler\brack\paper@fraction
\paper@handler\brace\paper@fraction

\def\paper@measure@setup{\let\label\@gobble
  \def\write##1##2{}\def\protected@write##1##2##3{}}
\def\paper@radius#1#2{\ifx#1\scriptstyle \dimen@ii=\fontdimen22\scriptfont2
  \else\ifx#1\scriptscriptstyle \dimen@ii=\fontdimen22\scriptscriptfont2
  \else \dimen@ii=\fontdimen22\textfont2
  \fi\fi
  \dimen@=\dimexpr\ht#2-\dimen@ii\relax
  \dimen@ii=\dimexpr\dp#2+\dimen@ii\relax
  \ifdim\dimen@ii>\dimen@ \dimen@=\dimen@ii\fi}
\def\paper@native@radius{\dimen@ii=\dimexpr\dimen@-\delimitershortfall/2\relax
  \divide\dimen@ by 500 \multiply\dimen@ by \delimiterfactor
  \divide\dimen@ by 2
  \ifdim\dimen@ii>\dimen@ \dimen@=\dimen@ii\fi}
\def\paper@measure@style#1#2#3{\ifnum#2=1000
    \setbox\paper@measurebox=\hbox{$\m@th#1\the\paper@native@tokens$}\paper@radius#1\paper@measurebox
    \paper@native@radius
  \else
    \setbox\paper@measurebox=\hbox{$\m@th#1\the\paper@measure@tokens$}\paper@radius#1\paper@measurebox
    \dimen@=\dimexpr\dimen@*#2/1000\relax
    \ifpaper@scan@usefloor
      \edef\paper@family@radius{\the\dimen@}\setbox\paper@nativebox=\hbox{$\m@th#1\the\paper@op@tokens$}\paper@radius#1\paper@nativebox \paper@native@radius
      \ifdim\paper@family@radius>\dimen@ \dimen@=\paper@family@radius\relax\fi
    \fi
  \fi
  \edef#3{\the\dimen@}}

\def\paper@open#1{\csname paper@open@#1\endcsname}
\def\paper@close#1{\csname paper@close@#1\endcsname}
\def\paper@open@abs{\lvert}
\def\paper@close@abs{\rvert}
\def\paper@open@norm{\lVert}
\def\paper@close@norm{\rVert}
\def\paper@open@ceil{\lceil}
\def\paper@close@ceil{\rceil}
\def\paper@open@floor{\lfloor}
\def\paper@close@floor{\rfloor}
\def\paper@open@set{\lbrace}
\def\paper@close@set{\rbrace}
\def\paper@open@paren{(}
\def\paper@close@paren{)}
\def\paper@open@square{[}
\def\paper@close@square{]}

\def\paper@pair@leftliteral#1#2#3{\mathopen{\hbox{\begingroup
\delimiterfactor=1000\relax
\delimitershortfall=0pt\relax
$\m@th#1\left\paper@open{#3}\vcenter{\hbox{\vrule height #2 depth #2 width 0pt}}\right.\kern-\nulldelimiterspace$\endgroup}}}
\def\paper@pair@rightliteral#1#2#3{\mathclose{\hbox{\begingroup
\delimiterfactor=1000\relax
\delimitershortfall=0pt\relax
$\m@th#1\kern-\nulldelimiterspace\left.\vcenter{\hbox{\vrule height #2 depth #2 width 0pt}}\right\paper@close{#3}$\endgroup}}}
\def\paper@pair@barliteral#1#2{\mathord{\hbox{\begingroup
\delimiterfactor=1000\relax
\delimitershortfall=0pt\relax
$\m@th#1\kern-\nulldelimiterspace\left.\vcenter{\hbox{\vrule height #2 depth #2 width 0pt}}\right\vert$\endgroup}}}
\def\paper@pair@leftstyles#1#2#3#4#5{\mathchoice
    {\paper@pair@leftliteral\displaystyle{#2}{#1}}{\paper@pair@leftliteral\textstyle{#3}{#1}}{\paper@pair@leftliteral\scriptstyle{#4}{#1}}{\paper@pair@leftliteral\scriptscriptstyle{#5}{#1}}}
\def\paper@pair@rightstyles#1#2#3#4#5{\mathchoice
    {\paper@pair@rightliteral\displaystyle{#2}{#1}}{\paper@pair@rightliteral\textstyle{#3}{#1}}{\paper@pair@rightliteral\scriptstyle{#4}{#1}}{\paper@pair@rightliteral\scriptscriptstyle{#5}{#1}}}
\def\paper@pair@barstyles#1#2#3#4{\mathchoice
    {\paper@pair@barliteral\displaystyle{#1}}{\paper@pair@barliteral\textstyle{#2}}{\paper@pair@barliteral\scriptstyle{#3}}{\paper@pair@barliteral\scriptscriptstyle{#4}}}
\def\paper@pair@manual#1#2#3{\mathopen{#2{\paper@open{#1}}}#3\mathclose{#2{\paper@close{#1}}}}
\def\paper@pair@emit#1#2#3#4#5#6{\paper@pair@leftstyles{#1}{#2}{#3}{#4}{#5}#6\paper@pair@rightstyles{#1}{#2}{#3}{#4}{#5}}
\def\paper@pair@prepare#1#2#3#4#5{\mathopen{\paper@measure@setup
  \paper@flatten@init{#4}\paper@measure@style\displaystyle{#3}\paper@style@display
  \paper@measure@style\textstyle{#3}\paper@style@text
  \paper@measure@style\scriptstyle{#3}\paper@style@script
  \paper@measure@style\scriptscriptstyle{#3}\paper@style@scriptscript
  \edef\paper@next{\noexpand#1\unexpanded{{#2}}{\paper@style@display}{\paper@style@text}{\paper@style@script}{\paper@style@scriptscript}\unexpanded{#5}}\expandafter}\paper@next
}
\def\paper@pair@auto#1#2#3#4{\paper@pair@prepare\paper@pair@emit{#1}{#2}{#3}{{#4}}}
\def\paper@pair@full#1#2{\paper@pair@prepare\paper@pair@emit{#1}{1000}{#2}{{#2}}}
\def\paper@pair@choose#1#2#3#4#5{\IfNoValueTF{#4}{\IfBooleanTF{#3}{\paper@pair@full{#1}{#5}}{\paper@pair@auto{#1}{#2}{#5}{#5}}}{\paper@pair@manual{#1}{#4}{#5}}}

\def\paper@set@inside{\mathchoice{\mkern1mu}{\mkern0.5mu}{\mkern0.5mu}{\mkern0.5mu}}
\def\paper@set@colon{\mathchoice{\mkern5mu\mathord{:}\mkern5mu}{\mathord{:}\mkern3mu}{\mathord{:}\mkern3mu}{\mathord{:}\mkern3mu}}
\def\paper@set@auto#1{\paper@pair@auto{set}{700}{#1}{\paper@set@inside#1\paper@set@inside}}
\def\paper@set@full#1{\paper@pair@prepare\paper@pair@emit{set}{1000}{#1}{{\paper@set@inside#1\paper@set@inside}}}
\def\paper@set@manual#1#2{\paper@pair@manual{set}{#1}{\paper@set@inside#2\paper@set@inside}}
\def\paper@setcond@auto#1#2{\paper@pair@prepare\paper@pair@emit{set}{700}{#1\mathord{}\mathrel{:}\mathord{}#2}{{\paper@set@inside#1\paper@set@colon#2\paper@set@inside}}}
\def\paper@setcond@full#1#2{\paper@pair@prepare\paper@pair@emit{set}{1000}{#1\mathord{}\mathrel{:}\mathord{}#2}{{\paper@set@inside#1\paper@set@colon#2\paper@set@inside}}}
\def\paper@setcond@manual#1#2#3{\paper@pair@manual{set}{#1}{\paper@set@inside#2\paper@set@colon#3\paper@set@inside}}

\def\paper@expect@barspace{\mathchoice{\mkern3mu}{\mkern1mu}{\mkern1mu}{\mkern1mu}}
\def\paper@expectcond@emit#1#2#3#4#5#6#7{\paper@pair@leftstyles{#1}{#2}{#3}{#4}{#5}#6\paper@expect@barspace\paper@pair@barstyles{#2}{#3}{#4}{#5}\paper@expect@barspace#7\paper@pair@rightstyles{#1}{#2}{#3}{#4}{#5}}
\def\paper@expectcond@auto#1#2{\paper@pair@prepare\paper@expectcond@emit{square}{700}{#1\mathord{}#2}{{#1}{#2}}}
\def\paper@expectcond@full#1#2{\paper@pair@prepare\paper@expectcond@emit{square}{1000}{#1\mathord{}#2}{{#1}{#2}}}
\def\paper@expectcond@manual#1#2#3{\mathopen{#1{\paper@open{square}}}#2\paper@expect@barspace\mathord{#1\vert}\paper@expect@barspace#3\mathclose{#1{\paper@close{square}}}}

\providecommand{\abs}{}
\RenewDocumentCommand{\abs}{s o m}{\paper@pair@choose{abs}{500}{#1}{#2}{#3}}
\providecommand{\norm}{}
\RenewDocumentCommand{\norm}{s o m}{\paper@pair@choose{norm}{500}{#1}{#2}{#3}}
\providecommand{\ceil}{}
\RenewDocumentCommand{\ceil}{s o m}{\paper@pair@choose{ceil}{700}{#1}{#2}{#3}}
\providecommand{\floor}{}
\RenewDocumentCommand{\floor}{s o m}{\paper@pair@choose{floor}{700}{#1}{#2}{#3}}
\providecommand{\paren}{}
\RenewDocumentCommand{\paren}{s o m}{\paper@pair@choose{paren}{500}{#1}{#2}{#3}}
\providecommand{\bracket}{}
\RenewDocumentCommand{\bracket}{s o m}{\paper@pair@choose{square}{700}{#1}{#2}{#3}}
\providecommand{\set}{}
\RenewDocumentCommand{\set}{s o m}{\IfNoValueTF{#2}{\IfBooleanTF{#1}{\paper@set@full{#3}}{\paper@set@auto{#3}}}{\paper@set@manual{#2}{#3}}}
\providecommand{\setcond}{}
\RenewDocumentCommand{\setcond}{s o m m}{\IfNoValueTF{#2}{\IfBooleanTF{#1}{\paper@setcond@full{#3}{#4}}{\paper@setcond@auto{#3}{#4}}}{\paper@setcond@manual{#2}{#3}{#4}}}

\providecommand{\tr}{}\renewcommand{\tr}{\operatorname{Tr}}
\def\paper@index#1{\if\relax\detokenize{#1}\relax\else_{#1}\fi}
\providecommand{\trace}{}
\RenewDocumentCommand{\trace}{s O{} o m}{\tr\paper@index{#2}\paper@pair@choose{square}{700}{#1}{#3}{#4}}
\providecommand{\prob}{}
\RenewDocumentCommand{\prob}{s o m}{\operatorname{Pr}\mkern1mu\paper@pair@choose{paren}{500}{#1}{#2}{#3}}
\providecommand{\expect}{}
\RenewDocumentCommand{\expect}{s O{} o m}{\mathbb{E}\paper@index{#2}\paper@pair@choose{square}{700}{#1}{#3}{#4}}
\providecommand{\expectcond}{}
\RenewDocumentCommand{\expectcond}{s O{} o m m}{\mathbb{E}\paper@index{#2}\IfNoValueTF{#3}
    {\IfBooleanTF{#1}{\paper@expectcond@full{#4}{#5}}{\paper@expectcond@auto{#4}{#5}}}
    {\paper@expectcond@manual{#3}{#4}{#5}}}
\providecommand{\BigO}{}
\RenewDocumentCommand{\BigO}{s o m}{\mathcal{O}\paper@pair@choose{paren}{500}{#1}{#2}{#3}}
\providecommand{\BigTO}{}
\RenewDocumentCommand{\BigTO}{s o m}{\widetilde{\mathcal{O}}\paper@pair@choose{paren}{500}{#1}{#2}{#3}}
\providecommand{\BigOmega}{}
\RenewDocumentCommand{\BigOmega}{s o m}{\Omega\paper@pair@choose{paren}{500}{#1}{#2}{#3}}
\providecommand{\BigTheta}{}
\RenewDocumentCommand{\BigTheta}{s o m}{\Theta\paper@pair@choose{paren}{500}{#1}{#2}{#3}}

\providecommand{\ddx}{}
\RenewDocumentCommand{\ddx}{o m}{\IfNoValueTF{#1}{\frac{\mathrm{d}}{\mathrm{d}#2}}{\frac{\mathrm{d}^{#1}}{\mathrm{d}#2^{#1}}}}

\makeatother

\allowdisplaybreaks[1]
\theoremstyle{plain}
\newtheorem{theorem}{Theorem}
\newtheorem{proposition}[theorem]{Proposition}
\newtheorem{lemma}[theorem]{Lemma}
\newtheorem{corollary}[theorem]{Corollary}
\theoremstyle{definition}
\newtheorem{definition}[theorem]{Definition}
\theoremstyle{remark}

\theoremstyle{plain}

\newcommand{\dd}{\mathop{}\!\mathrm d}
\newcommand{\iu}{\mathrm i}
\newcommand{\adj}{\dagger}

\newcommand{\C}{\mathbb C}
\newcommand{\R}{\mathbb R}
\newcommand{\N}{\mathbb N}
\newcommand{\Z}{\mathbb Z}
\renewcommand{\UU}{\mathrm U}
\newcommand{\SU}{\mathrm{SU}}

\newcommand{\E}{\mathbb E}
\newcommand{\one}{\mathbf 1}
\newcommand{\Qcl}{Q_{\mathrm{clean}}}
\newcommand{\Qenv}{Q_{\mathrm{env}}}
\newcommand{\seed}{h^{\circ}}
\newcommand{\rect}{\mathrm{rect}}

\newcommand{\ip}[2]{\langle #1,#2\rangle}

\newcommand{\eps}{\varepsilon}

\newcommand{\ve}{\boldsymbol{e}}
\newcommand{\rvec}{\boldsymbol{r}}

\DeclareMathOperator{\Tr}{Tr}
\DeclareMathOperator{\diag}{diag}

\DeclareMathOperator{\arctanh}{arctanh}

\hypersetup{pdftitle={Optimal Number of Queries for Deterministic and Exact Unitary Transposition},
  pdfauthor={Lei Zhang, Ziao Tang, Xin Wang}}

\ifdefined\hypersetup
\hypersetup{pdfcreator={},pdfproducer={}}
\else
\ifdefined{/Creator () /Producer ()}\fi
\fi
\ifdefined\pdfinfoomitdate\pdfinfoomitdate=1\fi
\ifdefined\pdfsuppressptexinfo\pdfsuppressptexinfo=-1\fi
\ifdefined\pdftrailerid\pdftrailerid{}\fi
\begin{document}
\title{Optimal Number of Queries for Deterministic and Exact Unitary Transposition}

\author{Lei Zhang}
\affiliation{QudeLeap Research, Guangzhou 510220, China}
\affiliation{Thrust of Artificial Intelligence, Information Hub,\\
The Hong Kong University of Science and Technology (Guangzhou), Guangzhou 511453, China}

\author{Ziao Tang}
\affiliation{Thrust of Artificial Intelligence, Information Hub,\\
The Hong Kong University of Science and Technology (Guangzhou), Guangzhou 511453, China}

\author{Xin Wang}
\email{felixxinwang@hkust-gz.edu.cn}
\affiliation{Thrust of Artificial Intelligence, Information Hub,\\
The Hong Kong University of Science and Technology (Guangzhou), Guangzhou 511453, China}

\begin{abstract}
Transposing a matrix exchanges its rows and columns.
How many times must a quantum circuit use an unknown $d$-dimensional unitary gate $U$ to apply its transpose $U^T$ exactly on every input and every run?
We show that the minimum number of uses grows as $d\ln d/4$.
Requiring the circuit to restore all its extra registers to their initial state doubles this cost to $d\ln d/2$ as $d$ grows.
Our circuits use interference between different paths to cancel unwanted outcomes.
The same interference rule limits how much progress any circuit can make per use of $U$, giving matching lower bounds.
\end{abstract}
\maketitle

\paragraph*{Introduction.\textemdash}
One call to an unknown $d$-dimensional unitary $U$ suffices to prepare a state encoding its transpose $U^T$ in a chosen basis.
Acting with $U$ on half of a maximally entangled pair in that basis yields this state, up to a wire swap.
How many calls does it take to apply $U^T$ deterministically and exactly to an arbitrary input?

Teleporting $\ket{\psi}$ through this state yields $U^T P\ket{\psi}$, where the Bell measurement identifies the generalized Pauli byproduct $P$.
The required correction $U^T P^\adj U^*$ generally depends on $U$, where $U^*$ denotes entrywise complex conjugation.
Postselecting the byproduct-free outcome succeeds with probability $1/d^2$, and heralded circuits raise this rate while keeping a failure branch~\cite{quintino2019reversing,quintino2019probabilistic}.
With all calls in parallel, even constant nonzero Haar-average process fidelity requires $\Omega(d^2)$ calls, and no finite number suffices for deterministic exact transposition~\cite{quintino2022deterministic,ishizaka2008asymptotic,yoshida2026one}.

Sequential circuits can feed earlier outputs into later calls~\cite{quintino2022deterministic}.
For qubits, four calls suffice for exact inversion~\cite{yoshida2023reversing} and hence also for transposition.
In dimension $d$, complex conjugation $U^*$ takes $d-1$ parallel calls~\cite{miyazaki2019complex,quintino2019probabilistic}, whereas implementing the adjoint $U^\adj=U^{-1}$ requires $\Theta(d^2)$ sequential calls~\cite{chen2024quantum,odake2025analytical,chen2026approximation,chen2026exact}.
For deterministic exact transposition, exchanging $U$ and $U^*$ in general-dimension inversion gave an $O(d^2)$-call circuit~\cite{chen2024quantum,odake2025analytical}, while the best known lower bound was $d+3$ for $d\ge3$~\cite{odake2025analytical}.
The asymptotic cost remained open.

We close this gap by determining the leading query count in fixed causal order.
The minimum is $(1/4+o(1))d\ln d$ when auxiliary memory may retain an input-independent record of $U$ and $(1/2+o(1))d\ln d$ when the memory must return to a fixed pure state up to phase.
Transposition thus lies strictly between linear conjugation and quadratic inversion.
The memory condition matters for interference.
Different records in the two arms can reveal which path was taken~\cite{abbott2020communication,vanrietvelde2021universal}.
A common record preserves interference even without a reset.
Of the three transformations in Table~\ref{tab:global}, only transposition changes its leading query count under reset.

\begin{figure*}[t]
\centering
\includegraphics[width=\textwidth]{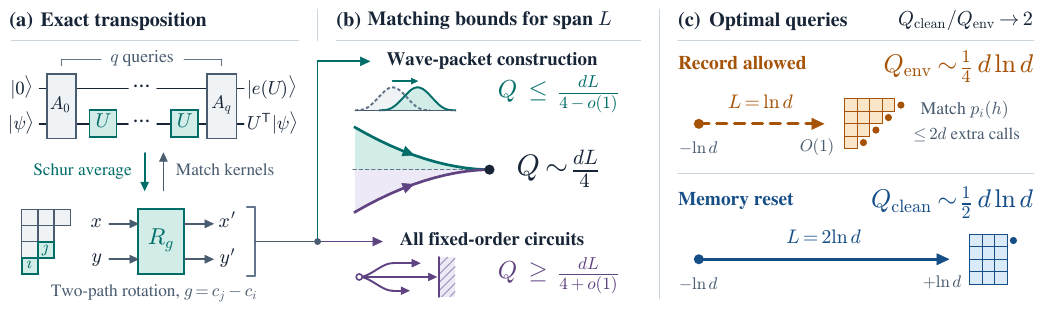}
\caption{Minimum query count $Q$ for deterministic and exact unitary transposition.
(a)~Schur averaging reduces each query to single-path moves and two-path rotations $R_g$. Matching Gram kernels converts schedules into circuits.
(b)~Wave packets advance $4-o(1)$ log-odds units per $d$ calls. At a fixed query count, the purple arrows compare the mean advances of different circuits. A coupled score rules out the hatched region.
The curves illustrate the matching asymptotic bounds $Q\sim dL/4$ where $L$ in this figure denotes the leading log-odds span.
(c)~Dots indicate legal marks. With a record, one circuit spans $\ln d$ to leading order and matches the shares $p_i(h)$. A separate reset circuit spans $2\ln d$ to reach a rectangle with a single legal mark.}
\label{fig:cost}
\end{figure*}

In each symmetry block, a call propagates one path or mixes two paths with amplitude inversely proportional to their separation (Figure~\ref{fig:cost}).
Chaining these rotations moves a wave packet across a logarithmic distance.
Reaching a single reset sector takes twice the leading distance needed when a record may remain.
The same mixing law bounds the progress of any fixed-order circuit, giving matching lower bounds.
We have formalized Theorem~\ref{thm:main} in Lean~4~\cite{quair2026lean}.
\paragraph*{Main Results.\textemdash}
We allow $q$ unconditional calls to $U\in\UU(d)$ in fixed causal order, including all calls used for preparation.
Before, between, and after calls, arbitrary $U$-independent isometries act on the query wire and a finite workspace.
Wire swaps serialize parallel calls at the same cost, and the workspace can store measurement outcomes coherently~\cite{chiribella2008transforming,chiribella2009theoretical}.

Exact transposition requires the reduced data channel $X\mapsto U^T X U^*$ for every $U\in\UU(d)$, even on inputs entangled with an arbitrary reference system.
On half of $\ket{\Phi_d}=d^{-1/2}\sum_{j=1}^d\ket{j,j}$, the reference and data end in the pure state $(I\otimes U^T)\ket{\Phi_d}$.
The workspace decouples, so every input $\ket{\psi}\in\C^d$ gives the joint output
\begin{equation}\label{eqn:output}
 \ket{e(U)}\otimes U^T\ket{\psi},
\end{equation}
where the unit vector $\ket{e(U)}$ is independent of $\ket{\psi}$.
We minimize $q$ over circuits satisfying Equation~\eqref{eqn:output} for all $U$.
Write $\Qenv(d)$ for this minimum and $\Qcl(d)$ for the minimum under reset, $\ket{e(U)}=\omega(U)\ket{0}$ with fixed $\ket{0}$ and $\abs{\omega(U)}=1$.

\begin{theorem}\label{thm:main}
For every integer $d\ge 2$, admissible circuits exist under both workspace conditions, so the minimum query counts $\Qenv(d)$ and $\Qcl(d)$ are finite and attained.
As $d\to\infty$, explicit fixed-order circuits and matching lower bounds establish
\begin{equation}\label{eqn:limits}
\begin{aligned}
 \Qenv(d)&=\left(\frac{1}{4}+o(1)\right)d\ln d,\\
 \Qcl(d)&=\left(\frac{1}{2}+o(1)\right)d\ln d,
\end{aligned}
\end{equation}
and their ratio $\Qcl(d)/\Qenv(d)$ converges to $2$.
Restricting $U$ from $\UU(d)$ to $\SU(d)$ leaves both $\Qenv(d)$ and $\Qcl(d)$ unchanged for every $d\ge 2$.
\end{theorem}

On $U=zV\in\UU(d)$ with $V\in\SU(d)$ and $z^d=\det U$, a $q$-call $\SU(d)$ circuit outputs $zV^T=U^T$ and absorbs $z^{q-1}$ into $\ket{e(U)}$ or $\omega(U)$ (Appendix~\ref{appendix:model}).

At $d=1024$, an explicit integer schedule achieves deterministic exact transposition with workspace reset in $6d+1=6145$ sequential calls, certifying $\Qenv(1024)\le\Qcl(1024)\le 6145$ (Appendix~\ref{appendix:finite}).
Reaching even a Haar-averaged process fidelity of $1/2$ in a single parallel layer requires at least $524287$ calls~\cite{quintino2022deterministic,ishizaka2008asymptotic,yoshida2026one}.

\begin{table}[t]
\caption{Minimum query counts for deterministic exact transformations at $d\ge3$~\cite{miyazaki2019complex,quintino2019probabilistic,chen2026exact}. The transposition row gives the leading terms as $d\to\infty$ (Theorem~\ref{thm:main}).}
\label{tab:global}
\centering
\begin{tabular*}{\columnwidth}{@{\extracolsep{\fill}}lcc@{}}
\toprule
Target & Record allowed & Reset required\\
\midrule
$U^*$ & $d-1$ & $d-1$\\
$U^T$ & $\sim d\ln d/4$ & $\sim d\ln d/2$\\
$U^\adj$ & $d^2+1$ & $d^2+d-1$\\
\bottomrule
\end{tabular*}
\end{table}

Coherently selecting between $U$ and $U^T$ has the same minimum query count as $U^T$ alone for every $d\ge2$ under either memory condition (Corollary~\ref{cor:choice}).
To implement $U\oplus U^T$ without controlled-$U$, known selector-controlled swaps route the wires through $q$ unconditional calls to $U$.
The $U$ branch uses one call on the input and the remaining $q-1$ to reproduce the auxiliary record of a recompiled transpose circuit, including its phase.
The common record factors out, preserving interference.
\paragraph*{Construction.\textemdash}
To analyze a $t$-call circuit isometry $W_t(U)$ acting on $\ket{\psi}$ via queries to $U$ alone, we multiply on the right by $U^*$ as an analytical test and set $L_t(U)=W_t(U)U^*$.
Because $U^T U^*=I$, producing the exact output $U^T\ket{\psi}$ for arbitrary $\ket{\psi}$ in Equation~\eqref{eqn:output} is equivalent to $L_q(U)=\ket{e(U)}\otimes I$.
In a signed basis, $U^*=(\det U)^{-1}\bigwedge^{d-1}U$ places $L_0(U)$ in the seed Young diagram $\seed=(d-1,0,\ldots)$ with one column of height $d-1$.
Each call to $U$ adds one tensor factor, so after $t$ calls our schedules occupy irreducible sectors of $U^*\otimes U^{\otimes t}$ indexed by Young diagrams $h=(h_0,h_1,\ldots)$ of $d-1+t$ cells with integer column heights $d\ge h_0\ge h_1\ge\ldots\ge 0$ and $h_0\ge d-1$~\cite{fulton1997young,grinko2025sequential}.
Writing $h+i$ for adding a cell to column $i$, a mark $i\ge 0$ couples the logical wire into $h+i$ and is legal when $h_i<d$ and either $i=0$ or $h_{i-1}>h_i$.
A legal mark $i$ has content $c_i=i-h_i$, and any two legal marks $i<j$ have integer gap $g=c_j-c_i\ge 2$.

Fixing a parent diagram $h$ and the two cells added by the logical wire and one query to $U$ leaves either one addition path or two.
A schedule starts with unit weight at $(\seed,0)$ and updates nonnegative mark weights across $q$ layers independently of $U$ and $\ket{\psi}$.
Each call appends a cell to $h$, exchanges the logical and newly queried wires, and splits each marked diagram's weight across finitely many moves.
Single-path moves apply when the added cell and surviving mark share a column or row, sending $(h,i)$ vertically to $(h+i,i)$ when mark $i$ remains legal in $h+i$, or horizontally to $(h+i,i+1)$ when a legal mark $i$ satisfies $h_i=h_{i+1}$.
Two distinct legal marks $i<j$ at gap $g=c_j-c_i$ admit two coupling paths $h\to h+i\to h+i+j$ and $h\to h+j\to h+i+j$.
One move takes weights $x^2$ from $(h,i)$ and $y^2$ from $(h,j)$ with chosen real signs on $x$ and $y$.
With $a_g=\sqrt{1-g^{-2}}$, Young's orthogonal form~\cite{vershik2005new} rotates $(x,y)^T$ into outgoing amplitudes ordered by the surviving mark,
\begin{equation}\label{eqn:letter-rotation}
 \binom{x'}{y'}=R_g\binom{x}{y},\quad
 R_g=\begin{pmatrix}a_g & -1/g \\ 1/g & a_g\end{pmatrix},
\end{equation}
sending $(x')^2$ to $(h+j,i)$ and $(y')^2$ to $(h+i,j)$, where weights with equal output labels add.

We compile a $q$-layer schedule into a $q$-call circuit by matching the Gram kernels $L_t(U)^\adj L_t(V)$ across $U,V\in\UU(d)$ (Appendix~\ref{appendix:model}).
Factoring a positive semidefinite move block realizes the incoming marked kernels before the call and the rotated outgoing sum after it.
Identical Gram kernels preserve the norm of every linear combination, so after padding a fixed isometry realigns flags and signs between layers.

Enforcing $L_q(U)=\ket{e(U)}\otimes I$ fixes the terminal mark weights in Figure~\ref{fig:cost}(c).
With a record allowed, occupied terminal diagrams $h$ satisfy $h_0=d$ with total weights $w_h$ summing to $1$, and within each $h$ its legal marks $i$ carry the conditional law $p_i(h)=\dim(h+i)/[d\dim(h)]$, giving joint weights $w_h p_i(h)$.
Memory reset requires $\ket{e(U)}=\omega(U)\ket{0}$ with $\omega(U)=\omega(I)(\det U)^{k-1}$ for a constant unit phase $\omega(I)$, placing all weight on one $k$-column rectangle $\rect_k=(d,\ldots,d,0,\ldots)$ at its sole legal mark $k$ with $q=(k-1)d+1$.

To reach $(\rect_{N+1},N+1)$ from $(\seed,0)$, we chain $N+1$ two-column triangular sweeps across $N$ joins.
In sweep $s$, columns $0,\ldots,s-1$ have height $d$, active columns $s$ and $s+1$ have heights $d-x$ and $d-y$ with $1\le x\le y\le d$ vacancies, and later columns vanish.
Amplitudes $u_z$ enter at $(x=z,y=d)$ on mark $s$, step via $R_{y+1-x}$ for $x<y$ and horizontal moves on $x=y$, and exit at $(x=0,y=z)$ on mark $s+1$ as $o_z$.
Set vacancy odds $t_z=z/(d+1-z)$ for $0\le z\le d$, so $t_0=0$, with $t_{d+1}=\infty$ and widths $\Delta_z=t_z-t_{z-1}$.
Encoding $u_z$ on $\xi\in(0,\infty)$ by $\psi(\xi)=u_z/\sqrt{\Delta_z}$ on $(t_{z-1},t_z)$ and zero above $t_d$ turns the sweep in Appendix~\ref{appendix:construction} into the integral transform
\begin{equation}\label{eqn:letter-transform}
 \phi(\xi)=\frac{1}{\xi}\int_0^\xi \psi(\tau)\,d\tau-\psi(\xi).
\end{equation}
Projecting $\phi(\xi)$ onto the normalized $\xi^{-1}$ mode on $(t_z,t_{z+1})$ recovers $o_z$ for $1\le z\le d$, and $m_u(z)=\sum_{j=1}^z u_j\sqrt{\Delta_j}$ gives the exact prefix balance
\begin{equation}\label{eqn:letter-prefix}
 \sum_{j=1}^{z-1}o_j^2=\sum_{j=1}^z u_j^2-\frac{m_u(z)^2}{t_z},\quad 1\le z\le d.
\end{equation}
At a join, a vertical move on mark $s+1$ reduces the vacancy count from $z$ to $z-1$.
The exit $o$ can therefore supply the next unit entrance $u^{\mathrm{next}}$ whenever $\sum_{j<z}o_j^2\le\sum_{j<z}(u_j^{\mathrm{next}})^2$ at each cut $1\le z\le d$.
Normalization fixes the full sum at $z=d+1$.

The variable $v=\ln\xi$ places the grid endpoints $t_1=1/d$ and $t_d=d$ at $-\ln d$ and $\ln d$.
For the envelopes $f(v)=e^{v/2}\psi(e^v)$ and $g(v)=e^{v/2}\phi(e^v)$, the Fourier transform gives $\widehat g=H\widehat f$ with all-pass multiplier and group delay
\begin{equation}\label{eqn:letter-delay}
 H(\omega)=\frac{1/2-\iu\omega}{1/2+\iu\omega},\qquad
 -\partial_\omega\arg H=\frac{4}{1+4\omega^2}.
\end{equation}
Averaging the group delay over the normalized input spectrum gives a mean displacement of at most four for any wave packet with finite first moment.
Symmetry fixes the local rotations and this sweep's response, so we shape the incident packet and route amplitudes between sweeps.
Wide low-frequency pulses advance by $4-o(1)$ per join, with slack on active cuts to absorb grid rounding (Figure~\ref{fig:cost}(b)).
Short two-join connectors link the pulses to the endpoints (Appendix~\ref{appendix:construction}).
Cell $(x,y)$ of sweep $s$ sits at call count $t=sd+d+1-x-y$, matching exit $(0,z)$ of sweep $s$ to entrance $(z,d)$ of sweep $s+1$ at time $(s+1)d+1-z$ so $N$ joins finish at $q=Nd+1$.
Two-join steps already give a finite circuit of $2(d-1)d+1$ calls for every $d\ge 2$, and crossing $2\ln d$ up to lower-order terms in $N=(1/2+o(1))\ln d$ joins yields $\Qcl(d)\le(1/2+o(1))d\ln d$.

When a record may remain, a separate circuit of $N=(1/4+o(1))\ln d$ joins moves the packet from $-\ln d$ to a log-odds value bounded independently of $d$.
Its final partial sweep emits branches at times $Nd+1+b$ for $0\le b\le B$, where $B<d$ is of order $d$, each with $N+1$ full columns and all weight on mark $N+1$ at height $b$.
The $b=0$ branch already lands on $(\rect_{N+1},N+1)$ at $Nd+1$, yet halting fails because branches with $b>0$ exit later with zero weight on legal empty column $N+2$ where $p_{N+2}(h)>0$.
The construction in Appendix~\ref{appendix:construction} freezes successive columns at strictly decreasing heights below $d$ while growing active columns to their right.
Whenever an active column gains a cell at gap $g\ge2$ from a frozen column $r$ on its left, the target share of $r$ rises from $p=p_r(h)$ to $p'=p\,g^2/(g^2-1)$.
The active column supplies the difference with the opposite sign,
\begin{equation}\label{eqn:letter-cancel}
 R_g\binom{\sqrt{p}}{-\sqrt{p'-p}}=\binom{\sqrt{p'}}{0},
\end{equation}
canceling the second output and keeping column $r$ frozen while the active column grows.

Let $S\le 2d$ be the total number of calls from the first exit to delivery.
A branch emerging at $Nd+1+b$ has exactly $S-b$ calls left, including any vertical moves before its first short sweep.
All branches reach one terminal diagram at $q=Nd+1+S=(1/4+o(1))d\ln d$.
Normalization fixes the first empty column's share.
\paragraph*{Lower Bound.\textemdash}
An arbitrary circuit may bypass sweeps and populate up to $q+1$ nonempty columns in superposition.
Still, for its $t$-call isometry $W_t(U)$, every entry of $L_t(U)=W_t(U)U^*$ lies in the matrix-coefficient span of $U^*\otimes U^{\otimes t}$.
Each call replaces one identity contraction in $L_t(U)^\adj L_t(V)$ by $U^\adj V$, leaving the workspace contractions unchanged.
This adapts the Gram-matrix method of adversary bounds and quantum transducers~\cite{belovs2015variations,belovs2023one,dubus2026optimal} to exact sequential calls.
Averaging $B^*\,L_s(AUB)^\adj L_s(AVB)\,B^T$ for $s=t,t+1$ over independent Haar unitaries $A,B\in\UU(d)$ separates parent diagrams $h$ by Schur orthogonality~\cite{fulton1997young,grinko2025sequential}.
For each $h$ and two-path extension $h+i+j$, the workspace contractions reduce to a real positive semidefinite $2\times 2$ block $T\succeq 0$.
Tracing out the query wire before the call gives the block contribution $\diag T$ to the incoming mark weights, and swapping the logical and query wires after the call gives the outgoing contribution $\diag(R_g T R_g^T)$ via Equation~\eqref{eqn:letter-rotation}, while single-path weights pass unchanged.
At $t=q$, Equation~\eqref{eqn:output} forces terminal weights onto $(\rect_k,k)$ with $q=(k-1)d+1$ under reset, or onto $p_i(h)$ within each occupied $h$ with $h_0=d$ when a record is allowed.

To bound progress across all circuits, we assign each legal mark a real score $V(h,i)$ that cannot increase along single-path moves or in expectation under any two-path block $T\succeq 0$.
For legal marks $i<j$ at gap $g=c_j-c_i$, incoming scores $(a,b)=\bigl(V(h,i),V(h,j)\bigr)$ and outgoing scores $(a',b')=\bigl(V(h+j,i),V(h+i,j)\bigr)$ give $\tr(DT)\ge 0$ for every $T\succeq 0$ precisely when $D=\diag(a,b)-R_g^T\diag(a',b')R_g\succeq 0$.
The trace and determinant conditions are
\begin{equation}\label{eqn:letter-dettest}
 a'+b'\le a+b,\quad (a-b)(a'-b')\le g^2(a-a')(b-b').
\end{equation}
Because $R_g$ mixes amplitude of order $1/g$ between marks $i$ and $j$, distinguishing the marks requires coupling distinct columns.
In $(h+j,i)$, mark $i$ stays in column $i$ while column $j$ gains a cell, so $a-a'$ measures mark $i$'s drop when column $j$ grows and $b-b'$ measures mark $j$'s drop when column $i$ grows.
Any separable score depending solely on the marked column's height leaves $a'=a$ and $b'=b$, violating Equation~\eqref{eqn:letter-dettest} whenever $a\neq b$.

For large $d$, set $X=\ln d$ and $\theta=1/X$, assuming $q\le dX$ since both lower bounds hold immediately when $q>dX$.
We track $N=q/d+O(1)$ columns and map their contents $c_\nu=\nu-h_\nu$ to regularized log-odds coordinates $\rvec=(r_0,\ldots,r_{N-1})\in[-2X,2X]^N$ with padding $L=\Theta(X^4)$.
Under reset, $h_k=0$ and $N=k+1$, so we set $r_\nu=\ln[(d+L+c_\nu)/(k+L-c_\nu)]$.
When a record may remain, Equation~\eqref{eqn:freer} uses a one-sided coordinate with $d+L+c_\nu$ capped at $d/X$.
On $[-2X,2X]^N$, Appendix~\ref{appendix:lower} builds smooth coupled scores $F_i(\rvec)$ obeying $r_i-(4+\theta)N\le F_i(\rvec)\le r_i$ by subtracting smooth height-$4$ steps at each $r_\nu$ from a linear baseline and flattening descents caused by clusters of nearby coordinates.
Adding a cell to column $\nu$ lowers $c_\nu$ by one and shifts $r_\nu$ by at most $O(1/L)$.
Quantitative derivative bounds on $F_i(\rvec)$, a bounded drift term, and extension outside the tracked region in Appendix~\ref{appendix:lower} certify the discrete single-path drops and Equation~\eqref{eqn:letter-dettest} on all diagrams while keeping $V(h,i)$ within $O(1)$ of $F_i(\rvec)$ on tracked slots.

Each column coordinate is nonincreasing, but the mark can change columns.
The expected score cannot increase, so $\Delta r=\E_{\mathrm{end}}[r]-r_0(\seed)\le(4+\theta)N+O(1)$.
Under reset, ending on $(\rect_k,k)$ moves the mark from $r_0(\seed)=-X+O(\ln X)$ to $r_k(\rect_k)=X-O(\ln X)$, a displacement of $2X-O(\ln X)$.
With a record allowed, $d-1+t<q+d$ cells let at most $n=q/d+O(1)$ columns reach $d+c_\nu\le d/X$, so we can merge all marks $i\ge n$ into slot $n$ and track $N=n+1=q/d+O(1)$ coordinates.
The seed now has $r_0(\seed)=O(\ln X)$.
Comparing the laws $p_i(h)$ in dimensions $d$ and $d+1$ gives $\sum_i p_i(h)/(d+L+c_i)\le 1/d$, bounding the weight near content $-d$.
This forces a mean displacement of at least $X-O(\ln X)$ on every occupied terminal diagram (Equation~\eqref{eqn:terminalcap}).
Dividing these two displacements by the same allowance of $4+o(1)$ per $d$ calls gives both lower bounds in Theorem~\ref{thm:main}.
\paragraph*{Conclusion.\textemdash}
Reducing each black-box query to a local rotation law turns circuit synthesis and optimality proofs into two sides of one transport problem.
The rotation angles steering our wave-packet constructions also govern the coupled-score bounds that exclude faster fixed-order circuits.
A similar pairing may clarify the query cost of other sequential unitary transformations where queries couple symmetry sectors locally.

Our proof of Theorem~\ref{thm:main} attains its two leading optima with separate circuit families.
At any fixed feasible delivery count $q$, releasing $U^T\ket{\psi}$ and then erasing the record without revisiting that output has minimum total cost $1+dW_q^{\min}$ over redesigned delivery and reset circuits (Appendix~\ref{appendix:records}).
Here $W_q^{\min}$ minimizes over $q$-call delivery circuits the maximum residual width of occupied terminal Young diagrams after deleting their first full column.
On both early-delivery families in Appendix~\ref{appendix:records}, the leading cost of emptying the record alone exceeds $(1/2)d\ln d$.
Can one circuit release $U^T\ket{\psi}$ at $(1/4+o(1))d\ln d$ calls and reset memory without touching that output within $(1/2+o(1))d\ln d$ total calls?

\onecolumngrid
\appendix
\setcounter{secnumdepth}{2}
\setlength{\abovedisplayskip}{5pt plus 2pt minus 2pt}
\setlength{\belowdisplayskip}{5pt plus 2pt minus 2pt}
\setlength{\belowdisplayshortskip}{4pt plus 2pt minus 2pt}
\allowdisplaybreaks[3]
\section{Circuit model and schedule equivalence}\label{appendix:model}

A schedule records the weight on each marked Young diagram after each query.
Theorem~\ref{thm:compile} turns schedules into circuits, Proposition~\ref{prop:exactflow} gives the converse, and Theorem~\ref{thm:dual} bounds progress in either description.
We write memory registers first in tensor products and use natural logarithms throughout.

\subsection{Quantitative bounds}\label{subsec:estimates}
Write $X=\ln d$ and $n=\lfloor X^{1/3}\rfloor$.
The bounds we will prove for all sufficiently large dimensions are
\begin{align}
 X/2-2\ln X-14
    &\le \frac{\Qcl(d)}d
      \le \frac X2+10^{11}n, \label{eqn:rate-cl}\\
 X/4-\tfrac74\ln X-22
    &\le \frac{\Qenv(d)}d
      \le \frac X4+(5\cdot10^{10}+2)n . \label{eqn:rate-env}
\end{align}
The lower estimates hold for $X\ge100$.
Both pairs of estimates hold simultaneously whenever $n\ge10^6$, which corresponds to $X\ge10^{18}$.
The upper bounds allow for integer rounding of the pulse knots and the prefix comparisons below.
Corollary~\ref{cor:reset} proves finiteness for every $d\ge2$.

\subsection{Circuit model and the data channel}
A $q$-slot circuit evolves a frame $W_t(U)$ on a logical input basis via
\begin{equation}\label{eqn:realizes}
 W_0=A_0,\qquad W_{t+1}(U)=A_{t+1}(I_{m_t}\otimes U)W_t(U).
\end{equation}
Here $A_0\colon\C^d\to\C^{m_0}\otimes\C^d$ and $A_{t+1}\colon\C^{m_t}\otimes\C^d\to\C^{m_{t+1}}\otimes\C^d$ ($0\le t<q$) are known $U$-independent isometries for finite workspace sizes $1\le m_0\le m_1\le\cdots\le m_q$.
Known swaps route registers across wires and serialize $p$ parallel calls at cost $p$.
When a record is allowed, discards can be deferred by keeping the discarded registers in memory.
Any adaptive inter-slot channel or instrument with finite Kraus family $\sum_a K_a^\adj K_a=I$ dilates to $\ket{\psi}\mapsto\sum_a\ket{a}\otimes K_a\ket{\psi}$.
Retaining $\ket{a}$ in memory conditions subsequent known gates under the final workspace constraint.
In variable-environment branches stopping before $q$ calls, controlled swaps route fresh initialized dummy states through remaining slots and retain their outputs without altering the data channel.
Pre-arrival preparation stores the logical input untouched in $\C^{m_0}$ ($m_0\ge d$) across preparation slots counted in Equation~\eqref{eqn:realizes}.
Only ordinary calls to $U$ are allowed, without postselection.

Set $[d]=\{1,\ldots,d\}$, write $M^*$ and $M^\adj$ for entrywise conjugate and adjoint, and take $\ip{\cdot}{\cdot}$ linear in its second slot.
With $A=W_q(U)$ and $v_{ij}=(A_{ai,j})_a$, matching $X\mapsto U^T XU^*$ on matrix units is equivalent to
\begin{equation}\label{eqn:choi}
 \ip{v_{k\ell}}{v_{ij}} = U_{ji}\,U_{\ell k}^*\qquad(i,j,k,\ell\in[d]).
\end{equation}
Picking $\alpha=U_{j_0 i_0}\ne0$ and $e(U)=v_{i_0j_0}/\alpha$ gives $\norm{e(U)}=1$, $\ip{e(U)}{v_{ij}}=U_{ji}$, and $\norm{v_{ij}}^2=|U_{ji}|^2$, so $v_{ij}=U_{ji}e(U)$ for all $i,j$ by rank-one Gram factorization.
This proves the variable-environment criterion in both directions.
When $e(U)$ is a phase times a fixed vector, a final known unitary maps that vector to $\ket{0}$.
For any reference space $\mathcal R$ and arbitrary $\psi_j\in\mathcal R$, input $\sum_j\ket{j}\otimes\psi_j$ has output coordinate $(a,i)$ equal to $e_a(U)\sum_j U_{ji}\psi_j$.
Mixed inputs follow by purification and partial trace.
Scaling $U$ by $z\in\C$ multiplies $W_q(U)$ by $z^q$.
Factoring any unitary as $zV$ with $V\in\SU(d)$ and $|z|=1$ via a $d$th root of $\det U$ leaves an allowed phase $z^{q-1}$ under either criterion, proving the $\SU(d)$ promise in Theorem~\ref{thm:main}.

\subsection{How a mark represents the data}
\begin{figure}[t]
\centering
\includegraphics{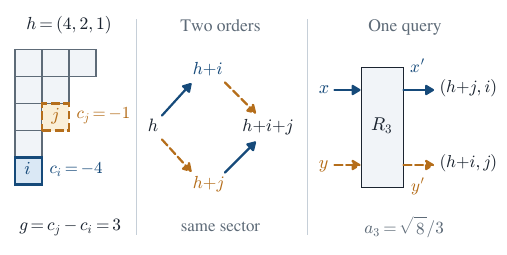}
\caption{Single-query Young block at $d=5$ and $t=3$ on $h=(4,2,1)$ of size $(d-1)+t=7$.
Legal marks $i=0$ and $j=1$ have gap $g=c_j-c_i=3$ and reach $h+i+j$ in either order, giving rotation $R_3$ with $a_3=\sqrt{8}/3$ under surviving-mark indexing.}
\label{fig:block}
\end{figure}

Precomposing $W_t(U)$ in Equation~\eqref{eqn:realizes} with a virtual factor $U^*$ defines $L_t(U)=W_t(U)U^*$, which equals $e(U)\otimes I$ at $t=q$ since $U^T U^*=I$.
Because $U^*$ transforms as $(\det U)^{-1}\Lambda^{d-1}U$ with single-column diagram $\seed=(d-1,0,\ldots)$, Schur--Weyl duality splits $U^*\otimes U^{\otimes t}$ into irreducible $\UU(d)$ sectors labeled by Young diagrams $h$.
We number columns from zero and start at $\seed$.
At step $t$, a parent $h=(h_0,h_1,\ldots)$ has $d-1+t$ cells, $h_{t+1}=0$, and nonincreasing integer heights in $[0,d]$ (eventually zero) with $h_0\ge d-1$.
Write $h+i$ for increasing $h_i$ by one.
A mark $i$ denotes the prospective cell below column $i$ coupling the logical input to $h$, and is legal when $h_i<d$ and either $i=0$ or $h_{i-1}>h_i$.
Its content is $c_i=i-h_i$, and legal marks $i<j$ satisfy $g_{ij}=c_j-c_i\ge2$.
Each call adds one cell and leaves one surviving mark, forming a two-cell extension of $h$ with one addition order in a shared row or column and two orders otherwise.
By Young's orthogonal form~\cite{vershik2005new}, exchanging the logical and query wires in a two-path block gives a rotation when outputs are ordered by the surviving mark (Figure~\ref{fig:block}).

A schedule, fixed independently of $U$ and the input, evolves weights $f_t(h,i)\ge0$ across layers from $f_0(\seed,0)=1$ and $f_0(h,i)=0$ elsewhere.
Layer $t$ uses one ordinary call to $U$ on $\C^d$, partitions each $f_t(h,i)$ across finitely many moves, and sums outputs by label into $f_{t+1}$.
\begin{enumerate}
\item From legal $(h,i)$, a vertical move sends weight to $(h+i,i)$ when $i$ stays legal at $h+i$.
\item From legal $(h,i)$ with $h_i=h_{i+1}$, a horizontal move sends weight to $(h+i,i+1)$.
\item On legal $i<j$ with $g=g_{ij}$ and $a_g=\sqrt{1-g^{-2}}$, real signed amplitudes $x,y$ of weights $x^2,y^2$ (either possibly zero) rotate via
\begin{equation}\label{eqn:rotation}
 \binom{x'}{y'}=R_g\binom{x}{y},\qquad
 R_g=\begin{pmatrix} a_g&-1/g\\1/g&a_g\end{pmatrix}.
\end{equation}
Send $(x')^2$ to $(h+j,i)$ and $(y')^2$ to $(h+i,j)$.
\end{enumerate}
Flags distinguish moves, and the signs set constructive or destructive interference within each move.

\subsection{A local matrix describes the interference}
Summing the outer products of signed amplitude pairs gives $T=\sum_\nu\binom{x_\nu}{y_\nu}(x_\nu,y_\nu)\succeq0$.
With $\diag$ listing diagonal entries, the incoming and outgoing weights are
\begin{equation}\label{eqn:twodiag}
 \diag T,\qquad \diag(R_g T R_g^T).
\end{equation}
For $g=2$, inputs $(1,\pm1)/\sqrt2$ give second-output weights $(2\pm\sqrt3)/4$, and a label distinguishing the paths sets the off-diagonal entry of $T$ to zero, giving $1/2$ in both cases.
Spectral decomposition splits every real $2\times2$ block $T\succeq0$ into at most two signed moves.

\begin{figure}[t]
\centering
\includegraphics{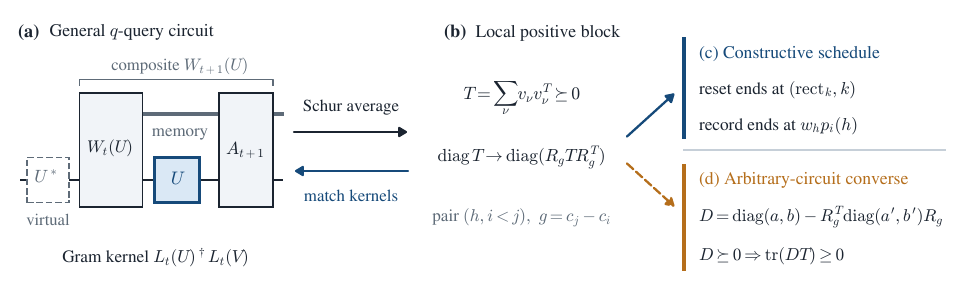}
\caption{Circuit-schedule equivalence via $2\times 2$ positive blocks.
(a) Fixed operations $A_t$ cancel in the two-device Gram kernel $L_t(U)^\adj L_t(V)$ across each call to $U$.
(b) Schur averaging isolates blocks $T\succeq0$ on legal pairs $(h,i<j)$ mapping $\diag T$ to $\diag(R_g T R_g^T)$.
(c) Factoring $T$ matches Gram kernels to compile schedules ending at $(\rect_k,k)$ or $w_h p_i(h)$.
(d) Dual blocks $D\succeq0$ certify $\tr(DT)\ge0$ per query.}
\label{fig:map}
\end{figure}

Arbitrary complex memory obeys the same real reduction because fixed isometries cancel in the two-device Gram kernel $L_t(U)^\adj L_t(V)$ (Figure~\ref{fig:map}).
Each call contracts the query wire against $I$ beforehand and against $U^\adj V$ afterward.
Haar averaging over joint input and output basis changes separates parents by Schur orthogonality and leaves a positive matrix on each two-cell extension~\cite{fulton1997young,grinko2025sequential} whose real part gives Equation~\eqref{eqn:twodiag}.
Conversely, factoring these blocks defines witness frames across one unconditional call whose matching Gram kernels align between adjacent layers by single known isometries (Section~\ref{subsec:spectral} through Section~\ref{subsec:readout}).

\subsection{Which distributions implement a gate?}
Reproducing the identity on the tested input fixes each mark's conditional weight at an occupied parent $h$ to its coupling sector's dimension fraction.
By the hook-content formula, for $h_w=0$ and $0\le i\le w$,
\begin{equation}\label{eqn:prob}
 p_i(h)=\frac{d+c_i}{d(w+1-c_i)}
          \prod_{\substack{0\le j\le w\\j\ne i}}
          \left(1-\frac{1}{c_i-c_j}\right).
\end{equation}
Appending a zero column preserves earlier entries and appends zero.
The weight $p_i(h)$ is positive precisely at legal marks.
A full first column zeroes $d+c_0$ at $i=0$, equal heights $h_{i-1}=h_i$ zero the $j=i-1$ factor, and every remaining factor at a legal mark is positive.
Normalization follows from the partial fractions
\begin{equation}\label{eqn:trace-law}
 B_h(z)=\frac{z+d}{z-w}\prod_{i<w}\left(1-\frac{1}{z-c_i}\right)
       =1+\sum_{i=0}^{w}\frac{d\,p_i(h)}{z-c_i}.
\end{equation}
Its residues give Equation~\eqref{eqn:prob} and its $1/z$ coefficient at infinity is $d$.
Every exact circuit has these terminal weights by Equation~\eqref{eqn:ro-terminal}, and any schedule meeting them admits a final alignment, possibly in a different circuit.
\begin{theorem}[Compilation and endpoints]\label{thm:compile}
A schedule of $q$ such layers implements a variable-environment transpose if its terminal weights at each parent $h$ are $w_h p_i(h)$, where $w_h$ is that parent's total weight.
It implements a reset transpose if all its weight ends at $(\rect_k,k)$, where $\rect_k=(d,\ldots,d,0,\ldots)$ has $k\ge1$ full columns.
\end{theorem}

Conversely (Proposition~\ref{prop:exactflow}), the blocks of Figure~\ref{fig:map} map every $q$-query circuit satisfying Equations~\eqref{eqn:realizes} and~\eqref{eqn:choi} to a $q$-layer schedule meeting Theorem~\ref{thm:compile}.
In the reset case, $\rect_k$ has $kd$ cells and carries the one-dimensional representation $(\det U)^{k-1}$, so growing $\seed$ takes $q=kd-(d-1)=1+dR$ queries with integer $R=k-1\ge0$.
The bound $q\ge d+3$ for $d\ge3$~\cite{odake2025analytical} excludes $R\in\{0,1\}$ and gives $\Qcl(d)\ge2d+1$ for all $d\ge3$.
With a $U$-dependent workspace, terminal weight may occupy many parents $h$ with $h_0=d$, each carrying $p_i(h)$ from Equation~\eqref{eqn:prob}.
Halting an incomplete sweep therefore requires redistributing weight across all legal columns.
A potential whose expectation never increases bounds the average over all terminal parents.

\subsection{An unrestricted test for lower bounds}
A real function $V(h,i)$ on legal marks is a \emph{comparison} through time $q$ if at every parent on levels $0\le t<q$ it never increases along one-path moves and passes a pair test on every legal $i<j$.
With $x=V(h,i)$, $y=V(h,j)$, $u=V(h+j,i)$, and $v=V(h+i,j)$, the test is
\begin{equation}\label{eqn:dual}
 u+v\le x+y,\qquad (x-y)(u-v)\le g_{ij}^2(x-u)(y-v).
\end{equation}
These trace and determinant inequalities characterize $\diag(x,y)-R_g^T\diag(u,v)R_g\succeq0$ and bound arbitrary complex amplitudes of any multiplicity.

\begin{theorem}[Circuit comparison]\label{thm:dual}
For any comparison through time $q$, every exact circuit in Equation~\eqref{eqn:realizes} satisfies the corresponding conclusion below.
\begin{enumerate}
\item In the reset case, $q=(k-1)d+1$ for some integer $k\ge1$ and
$V(\rect_k,k)\le V(\seed,0)$. Moreover any reset phase relative to
a fixed environment vector satisfies
$\omega(U)=(\det U)^{k-1}\omega(I)$.
\item In the variable-environment case, there is a parent $h$ at level $q$
such that $\sum_i p_i(h)V(h,i)\le V(\seed,0)$, summing over legal marks.
The parent may depend on the comparison.
\end{enumerate}
\end{theorem}

\subsection{One positive matrix for a query}\label{subsec:spectral}

Reading one invariant positive matrix on the parent sector, logical wire, and query wire before and after exchanging the last two factors establishes the full two-way reduction between circuits and schedules.

\begin{proposition}[Exact schedule criterion]\label{prop:exactflow}
For each $d\ge2$ and $q\ge1$, exact transposition is feasible precisely when a $q$-layer schedule of Appendix~\ref{appendix:model} reaches the corresponding endpoint in Theorem~\ref{thm:compile}.
For a variable environment the occupied terminal parents can be chosen to have a full first column.
Their weights are the squared Haar norms of the irreducible components of the record.
\end{proposition}

\paragraph*{The two coupling orders.}
Write $D=\C^d$, and identify a column list $h$ with its Young diagram.
Use the irreducible representation $D_h(U)=(\det U)^{-1}\mathbb S_h(U)$ on $V_h$ of dimension $n_h$, where $\mathbb S_h$ is the Schur functor.
Thus $D_{\seed}=U^*$ up to a choice of basis.
By Schur--Weyl duality and the one-cell Pieri rule~\cite{fulton1997young}, the distinct summands at time $t$ of $U^*\otimes U^{\otimes t}$ are exactly these $D_h$.
Further, $V_h\otimes D=\bigoplus_{i\ {\rm legal}} V_{h+i}$, $\frac{n_{h+i}}{dn_h}=p_i(h)$.
For the ratio, in the hook-content formula divide the dimension after adding a cell by the old dimension.
Equivalently use the hook product for the transposed diagram with $w+1$ rows padded by zeros.
Its factorials give $(w+1-c_i)^{-1}$ and the Vandermonde ratio gives the product in Equation~\eqref{eqn:prob}.
The new content contributes $d+c_i$.
Denote the projector onto each summand by $\Pi_{h,i}$.

Couple two copies of $D$ successively.
A final diagram $l$ has one path from $h$ for two cells in the same row or column and two paths otherwise.
The swap on the two factors is a sign on a single path.
For paths $ij,ji$ with $i<j$, Young's orthogonal form~\cite{vershik2005new} gives
\begin{equation}\label{eqn:swap-form}
 S=\begin{pmatrix}1/g&a_g\\ a_g&-1/g\end{pmatrix},
 \qquad g=c_j-c_i,\qquad a_g=\sqrt{1-g^{-2}}.
\end{equation}
Indeed the two added cells are the last two entries of a standard tableau extending any tableau of $h$.
The determinant twist is common to both paths.
Listing the output by the surviving mark reverses the two rows of $S$, giving exactly $R_g$.

\paragraph*{Reading a positive matrix.}
For $G=U^\adj V$ and a matrix $X$ on $V_h\otimes D$ define
\begin{equation}\label{eqn:kernel-coefficients}
 \Gamma_h(X;G)_{ij}=\Tr[(D_h(G)\otimes\ketbra{i}{j})X],
 \qquad M_{h,i}=\frac{d}{n_{h+i}}\Gamma_h(\Pi_{h,i};G).
\end{equation}
Here the $i,j$ in a matrix entry are basis indices, whereas the second subscript on $M$ denotes a mark.
Invariance and partial trace give $M_{h,i}(I)=I$.
The kernels $M_{h,i}$ are linearly independent as functions of $G$.
Indeed Schur orthogonality recovers every matrix entry of each $X_h$ from $\sum_h\Gamma_h(X_h;G)$, and the projectors for a fixed $h$ are orthogonal.

For a positive matrix $Z_h$ on $V_h\otimes D\otimes D$ define its two kernels by
\begin{equation}\label{eqn:tworeads}
 K^-_{ij}=\sum_h\Tr[(D_h(G)\otimes\ketbra{i}{j}\otimes I)Z_h],
 \qquad
 K^+_{ij}=\sum_h\Tr[(D_h(G)\otimes\ketbra{i}{j}\otimes G)Z_h].
\end{equation}
The last factor is the query index.
Suppose $Z_h$ commutes with $D_h(B)\otimes B\otimes B$ for every $B$.
Schur's lemma gives the block form $Z_h=\bigoplus_l \frac{d}{n_l} I_{V_l}\otimes T_{hl}$, $T_{hl}\succeq0$, where $T_{hl}$ acts on the one or two paths to $l$.
Then the coefficients of $M$ in $K^-$ are the incoming path weights $\diag T_{hl}$ summed at each mark.
Indeed tracing out the last factor kills cross terms between inequivalent intermediate shapes and takes each path projector to $(n_l/n_{h+i})\Pi_{h,i}$ by invariance and trace.
In $K^+$ first swap the last two indices, then restrict $D_h(G)\otimes G$ to its summands.
The trace kills off-diagonal paths in this new order.
The outgoing weights are therefore the diagonal entries of $R_gT_{hl}R_g^T$ in surviving-mark order, or the unchanged scalar for a single path.

Only the real part of $T_{hl}$ enters either diagonal.
It is positive on real vectors and splits into at most two real rank-one terms.
Each gives precisely one signed move of Equation~\eqref{eqn:rotation}.
Conversely these outer products reconstruct a positive block from any list of moves.
This is the whole local equivalence.

\subsection{From a schedule to a circuit}\label{subsec:compile}
We prove Theorem~\ref{thm:compile} by realizing Equation~\eqref{eqn:tworeads} as the Gram kernels of finite-dimensional input frames before and after one call.
A frame $F(U)$ has one column per logical basis state and Gram kernel $F(U)^\adj F(V)$.

\begin{lemma}[Simultaneous alignment]\label{lem:alignment}
Two frame families into finite-dimensional spaces $\mathcal H_1$ and $\mathcal H_2$ with identical Gram kernels and $\dim\mathcal H_1\le\dim\mathcal H_2$ are related by a single known isometry $\mathcal H_1\to\mathcal H_2$.
Without the dimension bound, such an isometry exists after zero-padding $\mathcal H_2$.
\end{lemma}
\begin{proof}
The common kernel fixes the norm of every finite linear combination $\sum_\alpha c_\alpha F(U_\alpha)\ket{i_\alpha}$, so sending each column at each $U$ to its counterpart defines a unitary map between the finite-dimensional spans $S_1\subset\mathcal H_1$ and $S_2\subset\mathcal H_2$.
Since $\dim S_1=\dim S_2$ and $\dim\mathcal H_1\le\dim\mathcal H_2$, we have $\dim S_1^\perp\le\dim S_2^\perp$, and extending by any isometry $S_1^\perp\to S_2^\perp$ yields a single known isometry $\mathcal H_1\to\mathcal H_2$.
\end{proof}

\paragraph*{One call.}
At layer $t$, factor $Z_h=Y_hY_h^\adj$ and use the column index $\gamma$ of $Y_h$ as a memory label.
The frame $F(U)_{(h,a,\gamma,k),i}=\sum_b D_h(U)_{ab}(Y_h)_{(b,i,k),\gamma}$ has kernel $K^-$ by contracting $a,\gamma,k$.
Applying $U$ to $k$ replaces the last identity by $U^\adj V$, giving $K^+$.
No operation implementing $D_h(U)$ is assumed.
Zero-padding the workspace index $(h,a,\gamma)$ across layers to nondecreasing finite dimensions $1\le m_0\le m_1\le\cdots\le m_q$ that dominate each layer's index count and the terminal record dimension commutes with $I_{m_t}\otimes U$.
At each interior join the outgoing and incoming weight lists agree, so the kernels agree and Lemma~\ref{lem:alignment} yields a known isometry $A_t\colon\C^{m_{t-1}}\otimes\C^d\to\C^{m_t}\otimes\C^d$, including any new choice of flags and signs.

\paragraph*{Start, finish and clock.}
In the basis where $D_{\seed}(U)=U^*$, the first projector is the singlet line spanned by $\sum_i\ket{\bar i}\otimes\ket{i}$, so $M_{\seed,0}(G)=G^*$.
At $t=0$, the bare test frame $U^*\colon\C^d\to\C^d$ has the same kernel $(U^*)^\adj V^*=G^*$ and $\dim\C^d\le m_0 d$, so Lemma~\ref{lem:alignment} yields a known isometry $A_0\colon\C^d\to\C^{m_0}\otimes\C^d$ matching $W_0U^*$ to the initial witness frame.
At each terminal parent, summing the projectors gives
\begin{equation}\label{eqn:environment-gram}
 \sum_i p_i(h)M_{h,i}(G)=\frac{\tr D_h(G)}{n_h}I,
 \qquad e_h(U)=\frac{\operatorname{vec}D_h(U)}{\sqrt{n_h}} .
\end{equation}
Padding $e(U)=\bigoplus_h\sqrt{w_h}\,e_h(U)$ with zeros to $\C^{m_q}$ produces a target frame $e(U)\otimes I$ with matching kernel, so Lemma~\ref{lem:alignment} gives $A_q$ with $W_q(U)U^*=e(U)\otimes I$.
Multiplying on the right by $U^T$ gives $W_q(U)=e(U)\otimes U^T$.
For $h=\rect_k$, $k$ is the unique legal mark so $p_k(\rect_k)=1$, and $D_{\rect_k}(U)=(\det U)^{k-1}$ fixes the record up to phase.

When a piece starts or ends at several times, let $X_t,Y_t$ denote its outgoing and incoming sums of marked kernels at time $t$.
With external inputs $I_t$ and outputs $O_t$ the rule is
\begin{equation}\label{eqn:gram-clock}
 (X_t,Y_{t+1})=(K^-,K^+)\ \text{for one layer},\qquad X_t-Y_t=I_t-O_t .
\end{equation}
Direct sums add both equations.
Equal interfaces cancel at matching times.
If the only external terms are the initial input and final output, with all moves inside the clock, the intervening kernels agree at every layer.
This proves compilation with exactly the stated number of calls.

\subsection{From an arbitrary circuit to a schedule}\label{subsec:readout}
Let $L_t(U)=W_t(U)U^*$.
Average its kernel over independent Haar unitaries $A,B$,
\begin{equation}\label{eqn:twirled-kernel}
 K_t(U,V)=\int\!\!\int B^*\, L_t(AUB)^\adj L_t(AVB)\, B^T\,\dd A\,\dd B .
\end{equation}
The average is an analytical device.
This Haar average preserves the seed and a scalar terminal kernel stays scalar.
Known isometries cancel from Gram products.

\paragraph*{Both marginals at once.}
Each entry of $L_t$ is a matrix coefficient combination of $U^*\otimes U^{\otimes t}$.
Write, with $r$ the physical memory and $k$ the next query wire, $(L_t(U))_{(r,k),i}=\sum_{h,a,b} D_h(U)_{ab}\,Y^h_{(b,i,k),(r,a)}$.
All multiplicities have been absorbed in $Y^h$.
Integrating over $A$ kills cross terms between different $h$ and contracts the row index $a$ with factor $1/n_h$.
Before the query the wire contracts with $I$, and after the query it contracts with $(AUB)^\adj(AVB)=B^\adj G B$.
Thus both averages are exactly Equation~\eqref{eqn:tworeads} with
\begin{equation}\label{eqn:twirled-block}
 Z_h=\frac1{n_h}\int T_h(B)Y^h(Y^h)^\adj T_h(B)^\adj\,\dd B,
 \qquad T_h(B)=D_h(B)\otimes B\otimes B .
\end{equation}
In particular $K_t=K^-$ and $K_{t+1}=K^+$.
The $B$ on the logical index comes from transposing the right input factor $B^T$ on the coefficient index.
The third comes from the query contraction.
Positivity and invariance are immediate.
Independence of the marked kernels makes the weights from adjacent calls identical at every interface.

\paragraph*{The endpoint.}
For $W_q(U)=e(U)\otimes U^T$, each coordinate of the record is a homogeneous polynomial of degree $m=q-1\ge0$, and in particular $q\ge1$.
Indeed for a fixed memory coordinate $a$ write $P_{ij}(U)=(W_q(U))_{ai,j}$ from Equation~\eqref{eqn:realizes}, which defines a homogeneous polynomial of degree $q$ on all $d\times d$ complex matrices and satisfies $P_{ij}(U)=e_a(U)U_{ji}$ on $\UU(d)$.
The polynomials $P_{ij}$ obey $U_{\ell k}P_{ij}=U_{ji}P_{k\ell}$ on all complex matrices, because fixing the two unitary factors of a singular value decomposition and varying the diagonal on the unit torus forces every Fourier coefficient of the difference to vanish.
Since $d\ge2$, choosing $(k,\ell)\ne(i,j)$ gives coprime indeterminates $U_{ji}$ and $U_{\ell k}$, so $U_{ji}$ divides $P_{ij}$ with a common polynomial quotient $e_a$ independent of $(i,j)$, and $\norm{e(U)}=1$ forces $q\ge1$.

Expand $e(U)=\sum_\lambda C_\lambda\operatorname{vec}U_\lambda$ in polynomial irreducibles of $\UU(d)$ with $m$ cells and column heights at most $d$.
Write $h$ for $\lambda$ with one full column prepended, so $h$ is a valid parent at level $q$ and $D_h=U_\lambda$.
The same two Haar integrals give
\begin{equation}\label{eqn:ro-terminal}
 K_q=\sum_h w_h\,\frac{\tr D_h(G)}{n_h}I,\qquad
 w_h=\frac{\|C_\lambda\|_{\rm HS}^2}{n_h},\qquad
 f_q(h,i)=w_h p_i(h).
\end{equation}
Indeed one average contracts the row indices and the other contracts the column indices, each contributing $1/n_h$.
The last identity follows from Equation~\eqref{eqn:environment-gram} and linear independence of the marked kernels.
The weights sum to one by setting $G=I$.
This proves the variable-environment assertion of Proposition~\ref{prop:exactflow}.

For reset, $e(U)=\omega(U)v_0$ for a fixed unit vector $v_0$, so $\omega(U)=\ip{v_0}{e(U)}$ extends to a homogeneous degree-$m$ polynomial whose restriction to $A\diag(z_1,\ldots,z_d)A^\adj$ has modulus one on the unit torus.
It has a single monomial, with coefficient $\omega(I)$ by setting $z_1=\cdots=z_d=1$.
Otherwise choose a generic linear functional separating the exponent vectors.
The difference of its extreme exponents has a unique nonzero coefficient in the squared modulus on the torus, a contradiction.
By continuity of the torus Fourier coefficients and connectedness of $\UU(d)$, the exponent vector is independent of $A$.
Permutation matrices $A$ make all entries equal to some integer $R\ge0$, so spectral diagonalization of $U\in\UU(d)$ gives
\begin{equation}\label{eqn:reset-phase}
 q-1=dR,\qquad \omega(U)=\omega(I)(\det U)^R .
\end{equation}
Only the rectangle $\rect_{R+1}$ occurs, at its unique legal mark $R+1$.
This completes Proposition~\ref{prop:exactflow}.

\paragraph*{The converse.}
For a two-path block the drop of expected score is $\tr[(\diag(x,y)-R_g^T\diag(u,v)R_g)T_{hl}]$, nonnegative by Equation~\eqref{eqn:dual}.
The one-path inequalities give the other drops.
Sum over layers.
The rectangular endpoint gives the reset bound, while Equation~\eqref{eqn:ro-terminal} bounds the weighted mean of the parent scores by the seed score.
At least one occupied parent obeys that bound, proving Theorem~\ref{thm:dual}.
\section{Sweep constructions and query upper bounds}\label{appendix:construction}

A \emph{sweep} fills one column of a Young diagram to height $d$ while preparing an amplitude distribution on the next (Figure~\ref{fig:array}).
A full chain ends at a rectangle and resets the memory (Corollary~\ref{cor:reset}).
Stopping halfway and freezing columns in succession gives the required mark distribution with at most $2d$ additional calls (Proposition~\ref{prop:env}).

\subsection{Transport in a triangle}
In sweep $i$ the first $i$ columns are full, columns $i,i+1$ have heights $d-x,d-y$ and all later columns are empty.
Write $H(x,y)$ and $V(x,y)$ for real amplitudes at marks $i$ and $i+1$, respectively, on the triangle $1\le x\le y\le d$.
Only the first of these marks is available on the diagonal.
Put $k=y+1-x$, which is the content gap whenever $x<y$.
At a cell with $x<y$ the local rule is
\begin{equation}\label{eqn:transport}
 \begin{pmatrix} H(x,y-1)\\ V(x-1,y)\end{pmatrix}
   =R_k\begin{pmatrix}H(x,y)\\ V(x,y)\end{pmatrix}.
\end{equation}
On the diagonal use the horizontal move $V(x-1,x)=H(x,x)$, with $V(x,x)=H(x,x-1)=0$.
The entrance $u_x=H(x,d)$ specifies the whole array.
Its exit is $o_z=V(0,z)$.
Only squared entries need to match between cells.

To solve the recurrence, set $D=d+1$, $l_j=D-j$, $w_j=u_j\sqrt{l_j(l_j+1)}$, $w_{d+1}=0$ and $e_j=(w_j-w_{j+1})/l_j$.
The amplitudes are
\begin{equation}\label{eqn:slope}
 H(x,y)=\frac{\sum_{j=x}^y(y+1-j)e_j}{\sqrt{k(k+1)}},\qquad
 V(x,y)=\frac{\sum_{j=x}^y(j-x)e_j}{\sqrt{(k-1)k}} .
\end{equation}
Use zero for $V$ on the diagonal and omit the $j=0$ term on the exit edge.
Indeed the two numerators add to $k\sum_{j=x}^y e_j$.
Decreasing $y$ subtracts $\sum_{j=x}^y e_j$ from the first numerator, and decreasing $x$ adds this sum to the second.
Substitution gives Equation~\eqref{eqn:transport} and the diagonal rule.
The numerator of $H(x,d)$ telescopes to $w_x$.

Define odds, mass and first moment by
\begin{equation}\label{eqn:vacancy-odds}
 t_z=\frac{z}{D-z},\qquad \Delta_z=t_z-t_{z-1}=\frac{D}{l_z(l_z+1)},\qquad
 M_u(z)=\sum_{j=1}^z u_j^2,\qquad  m_u(z)=\sum_{j=1}^z u_j\sqrt{\Delta_j}.
\end{equation}
Represent the entrance by $\psi(\xi)=u_j/\sqrt{\Delta_j}$ on $t_{j-1}<\xi<t_j$ and zero beyond $t_d$.
Write $m(\xi)=\int_0^\xi\psi$, so $m(t_z)=m_u(z)$.
The exit is the difference between the running mean and the current amplitude, $\phi(\xi)=m(\xi)/\xi-\psi(\xi)$.
It vanishes below $t_1$.
On $(t_z,t_{z+1})$ with $t_{d+1}=\infty$ it equals $(m_u(z)-t_z w_{z+1}/\sqrt D)/\xi$.
Since $\int_{t_z}^{t_{z+1}}\xi^{-2}\dd\xi=D/[z(z+1)]$, its signed coefficient along the normalized reciprocal is $o_z$ by summation by parts in Equation~\eqref{eqn:slope}.

\begin{lemma}[Exit cuts]\label{lem:exit-cut}
Each exit prefix is the squared deviation from the mean on the incoming prefix,
\begin{equation}\label{eqn:exitcut}
 M_o(z-1)=M_u(z)-\frac{m_u(z)^2}{t_z}=:C_u(z)
\end{equation}
for $1\le z\le d$, and $M_o(d)=M_u(d)$.
\end{lemma}
\begin{proof}
Integrate $\psi^2-\phi^2=(m^2/\xi)'$ up to $t_z$ or infinity.
The boundary term vanishes at zero and infinity.
\end{proof}

\subsection{A test for joining the arrays}
\begin{figure}[t]
\centering
\includegraphics{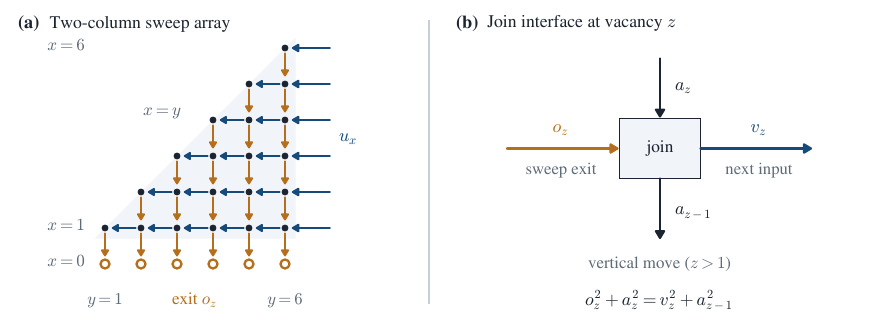}
\caption{Two-column triangular sweep array and inter-sweep join interface.
(a) Illustrated at $d=6$, two active columns with $1\le x\le y\le d$ vacancies evolve from right-edge inputs $u_x$ at $y=d$ to bottom exits $o_z$ at $x=0$ and $y=z$, applying $R_{y+1-x}$ for $x<y$ and the deterministic downward step $x\to x-1$ along $x=y$.
(b) At each vacancy count $z$, sweep exit $o_z$ and carry $a_z$ arrive synchronously in the same Schur sector, where a zero-query join redistributes weight into the next sweep input $v_z$ and one vertical cell-filling step $a_{z-1}$ for $z>1$.}
\label{fig:array}
\end{figure}

For real unit vectors $u,v$ of length $d$ write $u\leadsto v$ if
\begin{equation}\label{eqn:join}
 C_u(z)\le M_v(z-1)\qquad(1\le z\le d).
\end{equation}
By Lemma~\ref{lem:exit-cut}, the quantities $a_z=\sqrt{M_v(z)-M_o(z)}$ are real, with $a_0=a_d=0$.
For $z=d,d-1,\ldots,1$ use the balance $o_z^2+a_z^2=v_z^2+a_{z-1}^2$.
The first term on the right enters the new sweep.
If $z>1$ the second term makes one vertical move, reducing the vacancy at the same mark to $z-1$.
At $z=1$ there is no weight to carry.
This realizes the join of Figure~\ref{fig:array}.
All four terms refer to the same marked parent before the outgoing moves.

For $1\le b\le d$ define the \emph{atom} at $b$ by
\begin{equation}\label{eqn:atom}
 A^{[b]}_x=\one_{\{x\le b\}}\sqrt{\Delta_x/t_b}.
\end{equation}
Its only nonzero slope $e_j$ is at $j=b$.
Its mass function is $\min(t_z/t_b,1)$ and its exit cut is $\max(0,1-t_b/t_z)$.
Hence this atom has zero exit weight at $z<b$.

\begin{proposition}[Clock and endpoints]\label{prop:clock}
A chain with $N$ joins, beginning with $A^{[1]}$ and ending with $A^{[d]}$, gives a reset circuit with $Nd+1$ calls.
For a final atom $A^{[b]}$ with $b\le d$, the chain gives a partial schedule with exits of weight $o_{d-h}^2$ at times $Nd+1+h$ for $0\le h\le d-b$.
Each such exit has $N+1$ full columns followed by a marked column of height $h$.
\end{proposition}
\begin{proof}
The physical time of $(i,x,y)$ is \phantomsection\label{eqn:clock}$id+d+1-x-y$.
It is the size of the parent less $d-1$, and increases by one with each move.
The boundaries $(i,0,z)$ and $(i+1,z,d)$ agree in parent, mark and time.
Every nonzero cell of an atom satisfies $x\le b\le y$ by Equation~\eqref{eqn:slope}.
Thus the initial array uses only $x=1$, beginning at the seed at time zero.
This also excludes all cells with $h_0<d-1$.
In subsequent sweeps the first column is full.
For $i<N$, every interior move starts by $(i+1)d-1$, and each join carry starts by $Nd$.
In the last array $x\ge1$ and $y\ge b$ on every occupied cell, so its moves start by $Nd+d-b$.
The final possible exit is reached one tick after the last move.

Sum the local balances at each physical time.
Internal edges and the vertical carries at each join cancel.
The initial weight is one and the uncancelled terms are exactly the stated exits.
For $b=d$ the only exit is the mark after $N+1$ full columns at time $Nd+1$.
All nonzero moves are earlier, by the support just established.
Apply Theorem~\ref{thm:compile}.
For smaller $b$ the same cancellation permits a continuation separately at each exit time.
\end{proof}

A concrete calculation at $d=3$ ($D=4$, with odds $t_1=1/3$, $t_2=1$, and $t_3=3$) illustrates both the triangle solution and the join constraint in Equation~\eqref{eqn:join}.
Starting from the initial atom $u=A^{[1]}=(1,0,0)$, applying $R_3$ at $(1,3)$, $R_2$ at $(1,2)$, and the horizontal move at $(1,1)$ produces exit amplitudes $(o_1,o_2,o_3)=(\sqrt{6}/3,\sqrt{2}/3,1/3)$.
Their cumulative exit weights $M_o(0)=0$, $M_o(1)=2/3$, and $M_o(2)=8/9$ match the closed-form cuts $C_u(z)=1-(3t_z)^{-1}$ of Lemma~\ref{lem:exit-cut}.
A direct single-join transition from $A^{[1]}$ to $A^{[2]}=(1/\sqrt{3},\sqrt{2/3},0)$ fails Equation~\eqref{eqn:join} at $z=2$, since $C_{A^{[1]}}(2)=2/3$ exceeds $M_{A^{[2]}}(1)=1/3$.
The intermediate profile $v=(\sqrt{2/3},\sqrt{1/3},0)$ satisfies $A^{[1]}\leadsto v$ with equality at $z=2$ and lowers the second exit cut to $C_v(2)=1/9\le M_{A^{[2]}}(1)$, completing the transition from $A^{[1]}$ to $A^{[2]}$ in two joins.

\subsection{The phase filter behind a sweep}\label{subsec:filter}

\begin{figure}[htbp]
\centering
\includegraphics{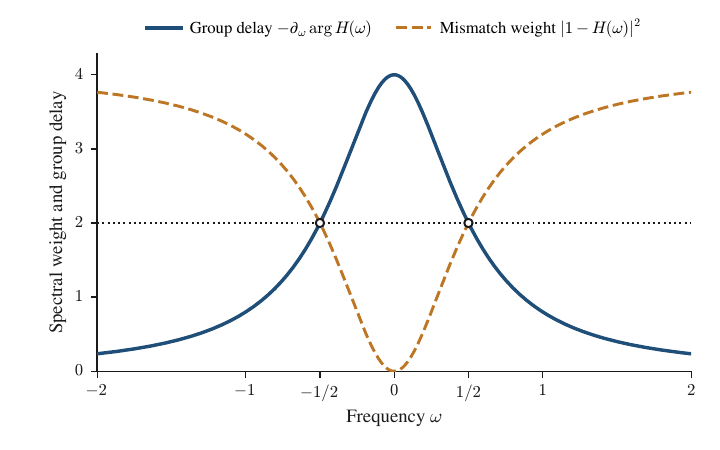}
\caption{Spectral response of the sweep in Equation~\eqref{eqn:filter}.
The group delay $|1+H|^2$ (solid) peaks at $4$.
The spectral average of $|1-H|^2$ (dashed) is the shortfall from $4$ in mean log-odds displacement.
The curves cross at $\omega=\pm1/2$ at the mean displacement $2$ of a single cutoff (dotted).}\label{fig:filter}
\end{figure}

Set $v=\ln\xi$, $f(v)=\sqrt{\xi}\psi(\xi)$ and $g(v)=\sqrt{\xi}\phi(\xi)$, so that the running-mean reflection becomes causal and translation-invariant in logarithmic odds.
The derivative identity of Lemma~\ref{lem:exit-cut} becomes $f^2-g^2=((f+g)^2)'$ in $v$.
For a unit entrance integrate against $-v$.
The boundary terms vanish exponentially, giving
\begin{equation}\label{eqn:delaynorm}
 \int v(g^2-f^2)\,\dd v=\|f+g\|_2^2=4-\|g-f\|_2^2 .
\end{equation}
Thus the same identity controls every cut and the mean log-odds displacement per sweep.
Equivalently $f+g$ is the convolution of $f$ with $\one_{v\ge0}e^{-v/2}$.
With Fourier convention $e^{-\iu\omega v}$ we obtain the all-pass relation $\widehat g=H\widehat f$ with
\begin{equation}\label{eqn:filter}
 H=\frac{1/2-\iu\omega}{1/2+\iu\omega},
 \quad |1+H|^2=-\partial_\omega\arg H=\frac4{1+4\omega^2}.
\end{equation}
By Parseval's identity, the mean displacement in Equation~\eqref{eqn:delaynorm} equals the spectral average of the group delay $-\partial_\omega\arg H$ against $|\widehat f(\omega)|^2$ (Figure~\ref{fig:filter}).
Broad envelopes concentrated near $\omega=0$ approach the maximum displacement of $4$ with vanishing distortion $\|g-f\|_2$, whereas sharp cutoffs place spectral weight at larger $|\omega|$ and leave trailing exit mass that tightens the prefix cuts.
For the atom in Equation~\eqref{eqn:atom} the entrance and exit densities relative to $\ln t_b$ are $e^v$ on $v<0$ and $e^{-v}$ on $v>0$, whose means differ by $2$, yet comparing the continuous cumulative masses after a single-step shift $s$ requires $1-e^{-v}\le e^{v-s}$ for $0\le v\le s$, which at $v=s/2$ forces $2e^{-s/2}\ge1$ and thus $s\le\ln4<2$.

Quantum signal processing and singular-value transformation~\cite{low2017optimal,gilyen2019quantum} shape the response by adjusting interleaved phases.
Here Young's orthogonal form fixes the filter.
We shape the incident packet and choose the carries between sweeps.
The comparison in Appendix~\ref{appendix:lower} uses the same rotation in a Gram-matrix bound~\cite{belovs2015variations,belovs2023one,dubus2026optimal}.

\subsection{Short chains and the cost of a long chain}
There is a two-join connector from $A^{[a]}$ to $A^{[b]}$ whenever $a<b$ and $\lambda=t_a/t_b\ge1/4$.
Take the intermediate entrance to be a nonnegative multiple of $\sqrt{\Delta_x}$ on each of $[1,a]$ and $(a,b]$, with masses $1-\lambda,\lambda$, respectively, and zero elsewhere.
Its exit cut is zero through $a$.
At $b$ its moment is $2\sqrt{\lambda(1-\lambda)t_b}$, giving cut $1-4\lambda(1-\lambda)\le\lambda$.
For $a<z\le b$ the first transition has cut at most $1-\lambda$ and the intermediate entrance already has this much mass through $z-1$.
In the second transition the cut is at most $\lambda$ and the last entrance already has this much mass.
For $z>b$ each new entrance has total mass through $z-1$.
This checks Equation~\eqref{eqn:join} for both joins.

It suffices to have $b\le2a$ and $D-a\le2(D-b)$.
In particular consecutive indices give a reset circuit with $2(d-1)d+1$ calls for every $d\ge2$.
If $2p\le d$ and $p\le2^k$, repeated ceiling division of $p$ by two, read in reverse, gives a chain $1\to p$ with at most $2k$ joins.
Reflection $a\mapsto D-a$ and reversal of the index list give a chain $D-p\to d$ of the same cost.

The two-join connectors handle the discrete endpoints near $z=1$ and $z=d$, at logarithmic odds $\ln t_1=-\ln d$ and $\ln t_d=\ln d$.
Across the bulk of this $2\ln d$ span, Section~\ref{subsec:pulse} translates a broad entrance pulse at log-odds shift $4-O(n^{-2})$ per join, covering the full interval in $(1/2+o(1))X$ joins and the half-interval into the bounded-odds region $d\le C(d-b)$ in $(1/4+o(1))X$ joins.

\begin{lemma}[Full and partial chains]\label{lem:chains}
Let $X=\ln d$, $n^3\le X<(n+1)^3$, $n\in\N$, $n\ge10^6$.
\begin{enumerate}
\item There is a chain from $A^{[1]}$ to $A^{[d]}$ with
$Nd+1\le d(X/2+10^{11}n)$.
\item For each integer $C\le n$, $C\ge1$, there is a common $N$
with $Nd+1\le d(X/4+5\cdot10^{10}n)$ such that for every $1\le b\le d$ with $d\le C(d-b)$ there is a chain of $N$ joins from $A^{[1]}$ to $A^{[b]}$.
\end{enumerate}
\end{lemma}

To obtain the two constants, Section~\ref{subsec:pulse} uses $L=n^2$ on an ideal odds grid of logarithmic spacing $2\ln(1+2/L)\approx 4/L$.
Each pulse keeps an atom-like head up to its inner knot $a_m$ followed by a smooth transition ramp across $J=2^{31}n^3$ grid steps of total log-odds width $\Theta(n)$, and shifts by $S=L-1$ grid steps per join.
By Equation~\eqref{eqn:exitcut} the mass lost on an $L$-step window must stay strictly below the squared normalized moment there, leaving room for rounding the ideal grid to discrete odds $t_z$, while the spare step $L-S=1$ covers all integer positions between adjacent knots.
The $\Theta(n)$ ramp width, the endpoint connectors, and the $O(n^{-2})$ shortfall below shift $4$ across distance $2X$ each add $O(n)$ joins.
For the partial chain, once the inner knot $a_m$ has advanced just over $X$ log-odds units past $-\ln d$, we have $a_m\ge b$ for every target with $d\le C(d-b)$, so a single join reaches $A^{[b]}$ with a common join count $N$.

\subsection{A discrete pulse with room for rounding}\label{subsec:pulse}

We prove Lemma~\ref{lem:chains}.
The proof has two independent sources of loss.
A slowly changing sequence of ratios gives a strict margin for a moving sum.
Rounding the ideal grid changes the coefficients in a moment recurrence.
We budget the second loss against the first \emph{before} normalizing the entrances.
All cut and mass formulas in Appendix~\ref{appendix:construction} are homogeneous of degree two in the entrance.

\subsubsection{The ratio sequence}
It suffices initially to assume $n\ge2$.
Set $L=n^2$, $S=L-1$, $r=\frac L{L+2}$, $M=2^{30}n^3$, $J=2M$, $\rho=r^{-2}$.
We will use $r^L\ge1/16$.
Indeed with $v=1/(2L)$, Bernoulli's inequality gives $(1-v)^L\ge1/2$, and $(1-v)^{-4}\ge1+4v=r^{-1}$.

Construct nondecreasing numbers $w_i$ for $i\ge0$ in $[r,1/r]$, equal to $r$ for $i\le L$ and to $1/r$ for $i\ge L+J$.
We require
\begin{equation}\label{eqn:ramp}
 L(w_j-w_i)\le2^{-28}D_L(w_j)\quad (i\le j\le i+L),
 \qquad D_L(w)=\frac1L+L^2(w-1)^2 .
\end{equation}
For $\chi(x)=nx/(1+n|x|)$ first clip $(i-L-M)/M$ to the interval $[\chi(-2r),\chi(2)]$.
Apply $\chi^{-1}(u)=u/[n(1-|u|)]$ to the clipped value, obtaining $x_i$, and put $w_i=1+x_i/L$.
The endpoints give the required constants.
For $x=x_i\le y=x_j$ on a window of length $L$, the inequality $y|x|-x|y|\ge0$ gives $n(y-x)\le(\chi(y)-\chi(x))(1+n|x|)(1+n|y|)$.
Also, $x^2\le y^2+4(y-x)$ on $[-2,2]$ gives $(1+n|x|)(1+n|y|)\le 2+2L\bigl(y^2+4(y-x)\bigr)$.
Since clipping is 1-Lipschitz, $\chi(y)-\chi(x)\le L/M$.
Use $Mn=2^{30}L^2$ and bring the term containing $y-x$ to the left to get Equation~\eqref{eqn:ramp}.

Define the ideal overlap $P_i$, block amplitude $B_i$ and mass $A_i$ by
\begin{equation}\label{eqn:block-amplitudes}
 P_0=r^L,\quad A_0=P_0^2,\qquad
 P_i=\frac{P_{i-1}}{w_i},\quad
 B_i=\frac{P_i(1-rw_i)}{\sqrt{1-r^2}},\quad
 A_i=A_{i-1}+B_i^2\quad(i\ge1).
\end{equation}
These $A_i$ are numbers, distinct from the atoms $A^{[b]}$.
Through $i=L$ we have $A_i=P_i^2=r^{2(L-i)}$, so $A_L=P_L=1$.
Also $B_i\ge0$ and $B_i=0$ for $i\ge L+J$.
On a grid of ratio $\rho$, the ideal moment obeys \phantomsection\label{eqn:pulseover}$rP_i+\sqrt{1-r^2}\,B_{i+1}=P_{i+1}$.

\subsubsection{How much mass may move in one join?}
We claim the following uniform margin for all $j\ge0$,
\begin{equation}\label{eqn:window}
 A_{L+j}-A_j\le (1-2^{-17}/L)P_{L+j}^2 .
\end{equation}
First freeze the ratio at $w\in[r,1/r]$.
Set
\begin{equation}\label{eqn:geometric-parameters}
 b(w)=\frac{(1-rw)^2}{1-r^2},\quad
 W=b(w)\sum_{a=0}^{L-1}w^{2a},\qquad
 F=1+w^L-(1-r)\sum_{a=0}^L w^a .
\end{equation}
Two useful identities are
\begin{align}
 (1-r^2)(1+w)(1-W)&=F\bigl[(1-rw)w^L+(w-r)\bigr],\label{eqn:factor1}\\
 (L+2)F&=1+w^L+\sum_{i=0}^L(1-w^i)(1-w^{L-i}).\label{eqn:factor2}
\end{align}
For Equation~\eqref{eqn:factor1} multiply by $1-w$, sum both geometric series and factor the difference of squares.
At $w=1$ substitute directly.
Equation~\eqref{eqn:factor2} follows by expansion and $(L+2)(1-r)=2$.
Each reflected product in Equation~\eqref{eqn:factor2} is at least $(1-w)^2 r^L i(L-i)$, by writing the two differences as geometric sums.
Using $\sum_{i=0}^L i(L-i)=L(L^2-1)/6$ and $L\ge4$ gives $F\ge\frac1{2L}+\frac{L^2(1-w)^2}{256}$.
The bracket in Equation~\eqref{eqn:factor1} is at least $(1-r)/16$.
Use its first term when $w\le1$ and its second otherwise.
The coefficient of $1-W$ is at most $6(1-r)$.
Consequently $1-W\ge2^{-16}D_L(w)$.
For a window ending at $i=L+j$ we have $P_{i-a}\le P_i w_i^a$ and $w_i^a\le16$ for $0\le a\le L$.
Also $b$ is 2-Lipschitz on the ratio interval, since $0\le1-rw\le1-r^2$.
Hence for $a<L$, $\frac{B_{i-a}^2}{P_i^2} \le b(w_i)w_i^{2a}+512(w_i-w_{i-L})$.
Summing spends at most $512\cdot 2^{-28}D_L(w_i)$ of the available margin, by Equation~\eqref{eqn:ramp}.
This proves Equation~\eqref{eqn:window}.

\subsubsection{Integer knots}
Retain $D=d+1$ and $t_z=z/(D-z)$.
Put
\begin{equation}\label{eqn:rounded-grid}
 K=2^{30}(J+L)L^2,\quad \eps=\frac{8L}{K},\qquad
 T_i=\frac Kd\rho^i,\quad
 a_i=\left\lfloor\frac{DT_i}{1+T_i}\right\rfloor,\quad u_i=t_{a_i}.
\end{equation}
Here $u_i$ denotes a rounded odds value.
Take $K\le d$ and use indices $0\le i\le H$ with $\rho^H\le(d/K)^2$.
Thus $K/d\le T_i\le d/K$.
The first estimate below holds for $0\le i\le H$ and the successive-knot estimates for $0\le i<H$,
\begin{equation}\label{eqn:round}
 (1-4/K)T_i\le u_i\le T_i,\qquad
 (1-4/K)r^2\le\frac{u_i}{u_{i+1}}\le r^2+8/K .
\end{equation}
Indeed $0\le T_i-u_i<(1+T_i)/(D-a_i)\le(1+T_i)^2/D$.
The endpoints of the odds range give $K(1+T_i)^2\le4DT_i$.
Taking successive ratios proves the second estimate.
Put $\lambda_i=u_i/u_{i+1}$.
Since $K\ge2^{30}L$ and $1-r^2\ge1/L$, we have $4/K\le\eps<1$, $\lambda_i\ge(1-\eps)r^2$ and $1-\lambda_i\ge(1-\eps)(1-r^2)>0$.
Thus the $u_i$ and $a_i$ increase strictly, with $1\le a_i\le d$.
Taking square roots gives
\begin{equation}\label{eqn:momentcoeff}
 \sqrt{\lambda_i}\ge(1-\eps)r,\qquad
 \sqrt{1-\lambda_i}\ge(1-\eps)\sqrt{1-r^2}.
\end{equation}
The total rounding allowance we need satisfies
\begin{equation}\label{eqn:pulsebudget}
 2(J+S)\eps+1024/K\le2^{-17}/L,
\end{equation}
as is seen by multiplying by $K$ and substituting its value.

\subsubsection{From knots to all physical cuts}
For $m+J\le H$ define an unnormalized entrance $f_m$ by
\begin{equation}\label{eqn:pulse-entrance}
 \frac{f_m(x)}{\sqrt{\Delta_x}}=
 \begin{cases}
  1/\sqrt{u_m},&x\le a_m,\\[2pt]
  B_{L+j+1}/\sqrt{u_{m+j+1}-u_{m+j}},
     & a_{m+j}<x\le a_{m+j+1},\quad 0\le j<J,\\[2pt]
  0,&x>a_{m+J}.
 \end{cases}
\end{equation}
A constant multiplier $c$ over an odds interval of width $\delta$ contributes $c^2\delta$ to the mass and $c\delta$ to the moment.
Thus at $a_{m+j}$ the mass is $A_{L+j}$ and the moment is $\sqrt{u_{m+j}}E_j$, where $E_0=1$, $E_{j+1}=\sqrt{\lambda_{m+j}}E_j+ \sqrt{1-\lambda_{m+j}} B_{L+j+1}$.
This includes the zero tail.
By \hyperref[eqn:pulseover]{the recurrence}, Equation~\eqref{eqn:momentcoeff} and nonnegativity, $E_j\ge(1-\eps)^jP_{L+j}$.
Hence for $j\le J+S$ and $m+j\le H$,
\begin{equation}\label{eqn:knotcut}
 C_{f_m}(a_{m+j})=A_{L+j}-E_j^2
    \le A_{L+j}-(1-2j\eps)P_{L+j}^2
 \le A_j-\frac{1024}K P_{L+j}^2 .
\end{equation}
The last line uses Equations~\eqref{eqn:window} and~\eqref{eqn:pulsebudget}.

Suppose $m+S+J\le H$.
We check the join from $f_m$ to $f_{m+S}$.
For $a_{m+j}<z\le a_{m+j+1}$, $0\le j<S+J$, it suffices to compare the old cut at the upper knot to the new mass at the lower knot.
For $j\ge S$ the latter is $A_{L+j-S}=A_{j+1}$, which suffices by Equation~\eqref{eqn:knotcut} at $j+1$.
If $j<S$ it is $\frac{u_{m+j}}{u_{m+S}}\ge(1-4/K)r^{2(S-j)} =(1-4/K)A_{j+1}$.
Since $A_{j+1}\le1$ and $P_{L+j+1}\ge r^{j+1}\ge1/16$, the subtracted term in Equation~\eqref{eqn:knotcut} covers $4/K$.
This is where using $S=L-1$ gives exactly the required index.
For $z\le a_m$ the old cut is zero.
Beyond the final new knot the new mass has reached $A_{L+J}$.
Dividing each entrance by $\sqrt{A_{L+J}}$ now proves Equation~\eqref{eqn:join} at every integer $z$.

\subsubsection{Counting the two traversals}
Set $E=K\rho^{J+L}$, $k=2\cdot10^{10}n$ and $p=2^k$.
For $n\ge10^6$ and $n^3\le X<(n+1)^3$ we have \phantomsection\label{eqn:edgecover}$4E\le p$ and $2p^2\le d$.
Indeed $4/(L+2)\le\ln\rho\le4/L$, $K\le2^{62}n^7$, so $\ln(4E)\le \ln4+62+7n+4(2^{31}n+1)\le10^{10}n$.
Use $1/2\le\ln 2\le1$ and $1+4\cdot10^{10}n\le n^3$.
At the left end $a_J\le2K\rho^J\le p$, so we can enter the first normalized pulse from $A^{[p]}$ in a single join.
In the other direction a pulse with $a_m\ge b$ can leave in a single join to $A^{[b]}$, since its cut vanishes through $a_m$.
The connectors in Appendix~\ref{appendix:construction} cost at most $2k$ joins per end.

For the full chain take $H$ maximal subject to $\rho^H\le(d/K)^2$.
It satisfies $H\ge J$.
With $m=\lfloor(H-J)/S\rfloor$, use the pulses with starting indices $0,S,\ldots,mS$.
We have $H+1\le mS+J+S+1$, so $T_{mS} E>d$.
Consequently $D-a_{mS}<1+\frac{D}{1+T_{mS}}\le1+2E\le p$.
We can leave for $A^{[D-p]}$ and finish with the reflected connector.
The counts obey $N\le m+4k+2$ and $m\le \frac{2X}{S\ln\rho}\le\frac{L+2}{2(L-1)}X\le\frac X2+16n$, where the last step uses $X<(n+1)^3$ and $L=n^2$.

For the partial chain choose $m$ such that $\rho^{mS}\le d<\rho^{(m+1)S}$.
Take $H=(m+1)S+J$.
This is a valid grid since $K^2\rho^{S+J}\le E^2\le d$.
At the last pulse $T_{(m+1)S}>K$, whence $u_{(m+1)S}\ge K-4\ge C$.
For every target satisfying $d\le C(d-b)$, $t_b\le C$, so a single final join works.
We need $N\le m+2k+3$ and now $m\le X/(S\ln\rho)\le X/4+8n$.
In both cases multiply by $d$ and add one, obtaining precisely the bounds in Lemma~\ref{lem:chains}.\qed

\begin{corollary}\label{cor:reset}
The right side of Equation~\eqref{eqn:rate-cl} holds for $n\ge10^6$.
Both query costs are finite for every $d\ge2$.
\end{corollary}
\begin{proof}
Apply Proposition~\ref{prop:clock} to the first chain in Lemma~\ref{lem:chains}, or to the consecutive connectors for finiteness.
A fixed final state is also admissible under the variable-environment condition.
\end{proof}

\subsection{Finishing with a variable environment}\label{subsec:free}
Stopping the sweep chain halfway via the second part of Lemma~\ref{lem:chains} reaches bounded logarithmic odds in $(1/4+o(1))d\ln d$ calls and leaves each exit branch of Proposition~\ref{prop:clock} concentrated on a single mark.
Specifically, the exit branches arrive across query times $Nd+1+h$ for $0\le h\le d-b$, with all weight on the first incomplete column of height $h$, which is empty when $h=0$.
By Theorem~\ref{thm:compile}, an exact variable-environment circuit requires every occupied terminal parent $h$ at one common final time to distribute its weight across all legal marks according to the exact delivery law $p_i(h)$ of Equation~\eqref{eqn:prob}.

\begin{figure}[t]
\centering
\includegraphics{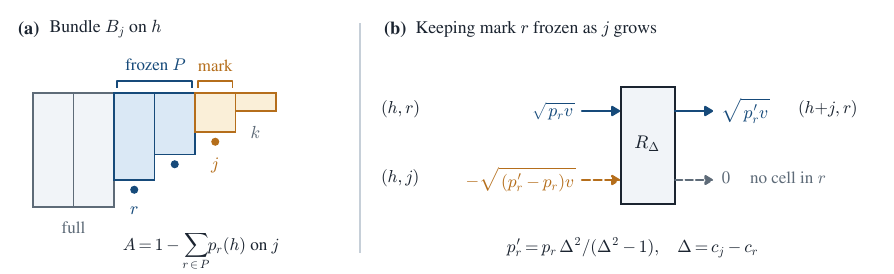}
\caption{Single-layer compensation of frozen column shares during the record-allowed ending.
(a) Within bundle $B_j$ on parent $h$, full columns carry no legal mark, frozen columns $r\in P$ hold prescribed shares $p_r(h)$, and the remaining bundle share $A$ resides on the single active mark $j$ (and analogously on active mark $k$ in $B_k$).
(b) When active column $j$ grows at content separation $\Delta=c_j-c_r$, pairing $(h,r)$ with signed compensation amplitude taken from $(h,j)$ inside $R_\Delta$ updates the surviving mark weight on $(h+j,r)$ to $p_r' v$ and cancels the second output so frozen column $r$ gains no cell.}
\label{fig:compensation}
\end{figure}

We bridge this gap within at most $2d$ additional calls measured from the earliest exit $Nd+1$ by appending a cascade of progressively shorter two-column sweeps.
Once an active column attains its target height, we \emph{freeze} it so that subsequent layers add no further cells to that column.
As active columns to the right of a frozen column $r$ continue to grow, Equation~\eqref{eqn:prob} increases the terminal weight share $p_r$ required on mark $r$.
As Figure~\ref{fig:compensation} illustrates, that exact required increment equals the extra weight needed on the growing active column to cancel the unwanted output of the two-mark rotation, so one query layer advances the active sweep and updates every frozen mark share with equality.

\subsection{Compensation at a frozen column}
We retain the full columns in the diagram and the clock.
Their factors in Equation~\eqref{eqn:prob} cancel at later marks by telescoping the product on the left.
Keep a list $P$ of frozen columns, followed by two active columns $j,k=j+1$ at heights $a,t$ with $0\le t\le a\le m<d$.
At this parent let $A=1-\sum_{r\in P}p_r(h)$.
We will have $A>0$.
Define a unit distribution $B_j$ to put mass $p_r(h)$ at each frozen mark $r$ and the remaining $A$ at $j$.
Define $B_k$ similarly.
A distribution with an illegal active mark may only occur with zero coefficient.
We use the word \emph{bundle} for either distribution, to keep track of its frozen and active parts together.
Other legal marks outside a specified bundle have weight zero.
In particular, $A$ may include the share that the terminal law would assign to a further empty column on the right.

When $j$ grows, a frozen mark $r$ to its left has gap $\Delta=c_j-c_r>1$.
The single changing factor in Equation~\eqref{eqn:prob} gives
\begin{equation}\label{eqn:old-increment}
 p'_r=p_r(h+j)=p_r(h)\frac{\Delta^2}{\Delta^2-1},
 \qquad p'_r-p_r(h)=\frac{p_r(h)}{\Delta^2-1}.
\end{equation}
Ask for the output amplitudes $(\sqrt{p'_r v},0)$ on the pair $r,j$.
The inverse of Equation~\eqref{eqn:rotation} requires squared inputs $p_r(h)v$ and $(p'_r-p_r(h))v$.
The outgoing weight is entirely on $r$, and $j$ has grown by one.
Thus to retain all the frozen shares of a bundle of mass $v$ we need the extra input $(A-A_j)v$ on $j$, where $A_j=A(h+j)$.
If $j$ remains legal after growth, the remaining $A_jv$ can follow the vertical move.
The compensation calculation also applies to growth of $k$.
A vertical move retaining $k$ would require it to remain legal.
In the joins below the vertical move grows $j$ from $(a,0)$ with $a<m$, so the new height is at most $m<d$ and is strictly below that of the preceding column.

For the active pair let $g=a-t+1$, $s=1/g$, $c=\sqrt{1-s^2}$.
Prescribe signed active outputs $y$ on $j$ after $k$ grows and $z$ on $k$ after $j$ grows.
Their requested bundle masses are $y^2/A_k$ and $z^2/A_j$.
Apply the inverse rotation to the active outputs and add the cost of Equation~\eqref{eqn:old-increment}.
The necessary active inputs are
\begin{equation}\label{eqn:compensate}
 X_j=(cy+sz)^2+(A/A_j-1)z^2,\qquad
 X_k=(cz-sy)^2+(A/A_k-1)y^2.
\end{equation}
Thus $(X_j+X_k)/A=y^2/A_k+z^2/A_j$.
The frozen inputs together supply exactly the old shares of these bundles.
For $a=t$ take $y=0$, omit $A_k$ and use the horizontal move.
This step implements the whole compensation with one query layer, including on the diagonal.

\subsection{A stage that freezes one more column}
We measure positions by \emph{height} from now on.
For a law $F$ on nonnegative integers write $C_F(i)=\sum_{a<i}F_a$.
An ideal triangular array of size $m$ has real amplitudes $H_{a,t},V_{a,t}$ for $0\le t\le a<m$, exit amplitudes $V_{m,t}$ and
\begin{equation}\label{eqn:shortideal}
 (H_{a,t},V_{a,t})=(cy+sz,cz-sy),\qquad
 y=H_{a,t+1},\quad z=V_{a+1,t},\qquad H_{a,a+1}=0 .
\end{equation}
Its entrance and exit laws are $F_a=H_{a,0}^2$, $G_t=V_{m,t}^2$, extended by zero.
Their totals agree by interior cancellation and we normalize both laws to one.

\begin{lemma}[One short sweep]\label{lem:short}
Let $1000\le m<d$.
The frozen heights are strictly less than $d$.
Read from right to left, they begin at or above $3m/2$ and increase by factors of at least $3/2$.
The list may be empty.
Suppose $G$ is supported on $0\le t<\ell$, where $1\le\ell\le m$, and $3t\le2m$, $G_t\ge1/m$ on that range.
There is a physical stage with probability laws $U$ on $0,\ldots,m$ and $v$ on $0,\ldots,\ell-1$ such that
\begin{equation}\label{eqn:physicalcuts}
 C_U(i)\le C_F(i)+\frac1{10m}\quad(i\le m),\qquad
 C_v(i)\ge\frac{24}{25} C_G(i)\quad(i\le\ell).
\end{equation}
It accepts $U_a$ in the left bundle at $(a,0)$ and emits $v_t$ at $(m,t)$ with column $j$ newly frozen and $k$ the new left active column.
Every emitted bundle has all its frozen shares exactly.
For an empty old list, $U_a=0$ if $a<m$ and $F_a=0$.
\end{lemma}

The proof in Section~\ref{subsec:freeze} designs the input backwards.
First it reserves mass at $(m,0)$ to install the new frozen mark.
For the interior it scales the ideal array by one common factor and routes the extra terms of Equation~\eqref{eqn:compensate} on separate flags.
They are nonnegative even when the ideal amplitudes have opposite signs.
Conservation of total mass then bounds the discrepancy on \emph{every} entry prefix.
A second carry on the exit edge installs the new frozen share at each height.
The inequalities in Equation~\eqref{eqn:physicalcuts} are used only to show that adjacent arrays can be joined.
The circuit satisfies the final probability law with equality.

Along the exit edge of Lemma~\ref{lem:short}, the carry reserved at $(m,0)$ on column $j$ explains both how the newly frozen mark acquires its share and why adjacent stages remain synchronized on a single query clock.
When an interior trajectory reaches $(m,t)$, column $j$ has attained height $m$ while the active mark sits on column $k=j+1$ at height $t$.
Stepping the reserved carry along $(m,0)\to(m,1)\to\cdots\to(m,\ell-1)$ grows column $k$ one cell per slot and combines with the interior exit at each height $t$ to release a complete bundle of mass $v_t$ for the enlarged frozen list $(P,m)$, with all frozen shares exact and the active weight on column $k$.
Because transferring height $m$ from the active pair to the frozen list preserves the total number of cells in the parent diagram, the emitted state $(m,t)$ for list $P$ has the exact same diagram and physical query time as the entrance state $(t,0)$ of the next shorter stage.

\subsection{Exact compensation and the exit carry}\label{subsec:freeze}
We give the details of Lemma~\ref{lem:short}.
Fix an ideal array of size $m$ with $1000\le m<d$.
The amounts on the entrance and exit edges will be \emph{total} masses of bundles.
Within a bundle the active mass equals its total mass times the available fraction $A(a,t)$ at that height pair.

\subsubsection{Bounds uniform in the frozen list}
Consider a column of height $h$ with $0<h<d$.
List $L$ heights on its left and $R$ on its right, followed by a zero column.
Denote them by $\ell_\nu,r_\nu$ in order of increasing distance from it, with the nearest neighbor at index zero on each side.
Its probability is
\begin{equation}\label{eqn:products}
 p=\frac{d-h+L}{d(h+R+1)}
    \prod_{\nu<L}\frac{\ell_\nu-h+\nu}{\ell_\nu-h+\nu+1}
    \prod_{\nu<R}\frac{h-r_\nu+\nu+2}{h-r_\nu+\nu+1}.
\end{equation}
This is Equation~\eqref{eqn:prob} after combining the last zero factor with the denominator.
The full columns can be included in $L$ or removed by cancelling consecutive factors.
For $\ell_\nu\le d$ and $r_\nu\le2h/3$ the two products are bounded above, respectively, by $\frac{d-h}{d-h+L}$, $\frac{h/3+R+1}{h/3+1}$.
Indeed each factor is largest at the neighbor's upper bound and the resulting products telescope.
Thus $p\le3/h$.

This applies to every frozen column.
Summing a geometric series beginning at height $3m/2$ gives $\sum_{r\in P}p_r\le6/m$.
The gap to either active mark is at least $1+m/2$.
Hence, for either legal active growth $i$, Equation~\eqref{eqn:old-increment} gives
\begin{equation}\label{eqn:reserve}
 1-\eps\le A\le1,\qquad 0\le A-A_i\le\delta,\qquad
 \eps=6/m,\qquad\delta=24/m^3 .
\end{equation}
On the exit edge set $A_t=A(m,t)$, write $p_t$ for the probability of mark $j$ at heights $(m,t)$, and put $b_t=p_t/A_t$.
For $3t\le2m$, Equation~\eqref{eqn:products} gives $p_t\le3/m$, whence $0\le b_t\le\eps$.
The gap from $j$ to $k$ is at least $1+m/3$ and $p_{t+1}-p_t\le27/m^3$ by the same increment formula.
Therefore
\begin{equation}\label{eqn:share}
 0\le b_{t+1}-b_t=
 \frac{p_{t+1}-p_t+b_t(A_t-A_{t+1})}{A_{t+1}}
 \le\frac{102}{m^3}.
\end{equation}

\subsubsection{A backward construction with nonnegative remainders}
Bypass the triangle with mass $b_0$ at $(m,0)$ in the left bundle.
For $t<\ell$ prescribe total exit mass $q_t$ in the right bundle by
\begin{equation}\label{eqn:delivery}
 \sigma=\frac{1-b_0}{\sum_{t<\ell}G_t/A_t},\qquad
 q_t=\frac{\sigma G_t}{A_t}.
\end{equation}
Use zero beyond that range.
These exits sum to $1-b_0$, and their active parts have precisely the masses $\sigma G_t$.

Suppose a cell already has required active outputs $\sigma y^2+u$ and $\sigma z^2+v$, with $y,z$ from Equation~\eqref{eqn:shortideal} and $u,v\ge0$.
Use Equation~\eqref{eqn:compensate} three times on distinct flags for the pairs $(\sqrt{\sigma}\,y,\sqrt{\sigma}\,z)$, $(\sqrt u,0)$, $(0,\sqrt v)$.
The required active inputs are $\sigma H_{a,t}^2+u'$ and $\sigma V_{a,t}^2+v'$, where
\begin{equation}\label{eqn:correction-pair}
 u'=c^2u+s^2v+(A/A_j-1)(\sigma z^2+v),\qquad
 v'=s^2u+c^2v+(A/A_k-1)(\sigma y^2+u).
\end{equation}
Both are corrections by nonnegative amounts.
At $a=t$, $y=u=v'=0$ and the $A_k$ term is absent.
The recursion starts with no extra mass on the exit or on the unavailable boundary and proceeds in decreasing $a+t$.
The same signed interference as in the ideal array is used on the first flag.
The other flags ensure that an additional requirement at either output cannot decrease a required input.
In particular, every cell with $t\ge\ell$ has zero physical mass.
Indeed the prescribed exit there is zero.
In descending order of $a+t$, both successors of such a cell have zero required mass, with the missing horizontal successor at a tie also counted as zero.
Conservation and nonnegativity force both input masses to vanish.
This includes the two extra flags.

At an entrance cell write $u'_{a,0}$ for the resulting correction.
By the total balance after Equation~\eqref{eqn:compensate}, summing the cells cancels every interior edge.
The entrance law satisfies
\begin{equation}\label{eqn:entrance-law}
 U_a=\frac{\sigma F_a+u'_{a,0}}{A(a,0)}\quad(a<m),\qquad
 U_m=b_0,\qquad \sum_{a<m}U_a=1-b_0 .
\end{equation}
If there are no frozen columns, $A=1$ throughout and all corrections are zero.
This proves the support statement.

Set $A_*=A(0,0)$.
At most $2m$ increments separate any cell from $(0,0)$, so $A_*-2m\delta\le A_t\le A_*$ by Equation~\eqref{eqn:reserve}.
Summing these inequalities with weights $q_t$ gives
\begin{equation}\label{eqn:shortbudget}
 0\le A_*(1-b_0)-\sigma
    =\sum_{t<\ell}q_t(A_*-A_t)\le2m\delta .
\end{equation}
All differences $A_*U_a-\sigma F_a$ for $a<m$ are nonnegative.
Their sum is the middle term in Equation~\eqref{eqn:shortbudget}.
The same bound holds on every prefix.
Since $\sigma\le A_*$ and $A_*\ge1/2$, $C_U(i)\le C_F(i)+2m\delta/A_* \le C_F(i)+1/(10m)$, $i\le m$.
This use of the global budget avoids accumulating a separate amplification factor at each layer.

\subsubsection{Installing the new frozen share}
Set $D_\ell=0$ and for $t<\ell$ define
\begin{equation}\label{eqn:carry-mass}
 D_t=\frac{\sum_{s=t}^{\ell-1}q_s}{1-b_t},\qquad
 v_t=D_t-D_{t+1},\qquad c_t=b_tD_t .
\end{equation}
Here $c_t$ is a carry mass, with $c_\ell=0$.
We have $D_0=1$, $c_0=b_0$ and
\begin{align}
 q_t+c_t&=v_t+c_{t+1},\label{eqn:carrytotal}\\
 (1-b_t)v_t&=q_t-(b_{t+1}-b_t)D_{t+1}.\label{eqn:carrysplit}
\end{align}
The last product vanishes at the final index.
By Equations~\eqref{eqn:reserve} and~\eqref{eqn:delivery}, $1-2\eps\le\sigma\le1$, $(1-2\eps)G_t\le q_t\le G_t/(1-\eps)$, $0\le D_t\le2$.
For $t+1<\ell$, Equation~\eqref{eqn:share} gives $b_{t+1}-b_t\le102/m^3\le\eps G_t$.
Consequently $(1-4\eps)G_t\le v_t\le(1+3\eps)G_t$, using $\eps\le 1/100$.
The $v_t$ are nonnegative and telescope to one.
This gives the remaining bound in Equation~\eqref{eqn:physicalcuts}.

We finally verify the moves implementing these numbers.
At $(m,t)$ we receive $q_t$ in the right bundle and $c_t$ in the left.
Release $v_t$ in a bundle with $j$ now frozen.
It uses active shares $p_t v_t$ on $j$ and $(A_t-p_t)v_t$ on $k$, and the usual shares on the old list.
To send $c_{t+1}$ on to $(m,t+1)$, grow $k$ and retain $j$.
The target active mass is $p_{t+1}D_{t+1}$ on $j$.
By Equation~\eqref{eqn:old-increment} the inverse rotation needs $p_tD_{t+1}$ on $j$ and $(p_{t+1}-p_t)D_{t+1}$ on $k$.
The compensation for all the older frozen columns also comes from $k$.
The combined demand there beyond the released part is $\bigl[p_{t+1}-p_t+(A_t/A_{t+1}-1)p_{t+1}\bigr]D_{t+1} = A_t(b_{t+1}-b_t)D_{t+1}$.
This is exactly the surplus by Equation~\eqref{eqn:carrysplit}.
The corresponding identity on $j$ follows from $D_t=v_t+D_{t+1}$, and the old inputs balance by Equation~\eqref{eqn:carrytotal}.
The released $v_t$ has the new left bundle at $(t,0)$ for the frozen list $(P,m)$.
Appending a zero column preserves every previous probability.
The carry $c_{t+1}$ retains the old left bundle at $(m,t+1)$ with list $P$.
Only this carry uses a slot, and it is zero at $t=\ell-1$.
This proves Lemma~\ref{lem:short}.\qed

\subsection{Synchronizing the exits}
Choose the largest $j$ with $4000(2^j+1)\le d$.
The partial chain ends at the atom $b=d-2^j$.
Since $d<12000\cdot 2^j$, its final log odds are bounded independently of $d$.
Its exits arrive at heights $0\le h\le 2^j$.
We follow them by stages of sizes $m_j,m_{j-1},\ldots,m_0,2000,1000$, $m_\nu=2000(2^\nu+1)$.
Each stage freezes one column.
Its exit supplies the next entrance by a prefix comparison in height, reversing the vacancy convention in Equation~\eqref{eqn:join}.
Let $S_j$ be the sum of the sizes.
A branch arriving $h$ slots after the first exit needs $S_j-h$ more slots, so every branch finishes at the same time.
The last stage leaves its active mark on the first empty column.
All the other legal marks have exactly their prescribed shares, which fixes the last one by normalization.

\begin{proposition}[Exact channel without reset]\label{prop:env}
The right side of Equation~\eqref{eqn:rate-env} holds for $n\ge10^6$.
\end{proposition}
The construction uses $Nd+1+S_j$ calls with $S_j\le2d$.
Section~\ref{subsec:stages} checks all stage interfaces, including the final two sizes and the common terminal clock.

\subsection{Joining and timing the short stages}\label{subsec:stages}
\subsubsection{Joining the shorter sweeps}
A law $p$ at different heights of the same active column can supply a law $q$ there if $C_p(i)\ge C_q(i)$ at every cut and their totals agree.
The incoming carry at height $i$ is $C_p(i)-C_q(i)$.
Release $q_i$ and send the nonnegative surplus up one step by the compensated vertical move.
The first and last carries vanish.
Only heights through the new size are used.
This is the height version of Equation~\eqref{eqn:join}.

Here are ideal arrays that give ample room for such joins.
For $0\le u<m$ take $J>0$ with $J^2=(m+1)/((m-u)(u+1))$.
On $t\le u\le a$ put
\begin{equation}\label{eqn:elementary-array}
 H_{a,t}^{(u)}=\frac{J(u-t+1)}{\sqrt{g(g+1)}},\qquad
 V_{a,t}^{(u)}=\frac{J(a-u)}{\sqrt{(g-1)g}},
 \qquad g=a-t+1 .
\end{equation}
Use $V=0$ at $a=t=u$ and zero outside the stated support.
Substitution gives Equation~\eqref{eqn:shortideal}, including the boundary.
Summation of reciprocal differences gives
\begin{equation}\label{eqn:shortatom}
\begin{aligned}
 F_a&=\frac{(m+1)(u+1)}{(m-u)(a+1)(a+2)}
      \quad (u\le a<m), & G_t&=\frac{(m+1)(m-u)}{(u+1)(m-t)(m-t+1)}
      \quad (0\le t\le u),\\
 C_F(i)&=\frac{(m+1)(i-u)}{(m-u)(i+1)}
      \quad (u\le i\le m), & C_G(i)&=\frac{(m-u)i}{(u+1)(m+1-i)}
      \quad (0\le i\le u+1).
\end{aligned}
\end{equation}
Both totals are one.
If $m\ge200(u+1)$, $G_t\ge0.99/(u+1)$ on its support and $C_F(i)\le1.01(1-u/i)$ for $u<i\le m$.

For $d\ge8000$ take the largest $j$ with $2m_j\le d$, where $m_j=2000(2^j+1)$.
We have $4000\cdot2^j\le d<12000\cdot2^j$.
Once $n=\lfloor(\ln d)^{1/3}\rfloor\ge10^6$, we have $d\ge8000$ and the second part of Lemma~\ref{lem:chains} with $C=12000$ supplies the chain to $b=d-2^j$.
By Proposition~\ref{prop:clock} the exit heights of that chain are at most $2^j$.
Use size $m_j$ and parameter $2^j$ with an empty frozen list.
By Lemma~\ref{lem:short} the first entrance has support on heights at least $2^j$, which suffices for the join.

Continue with sizes $m_{j-1},\ldots,m_0$ and parameters $2^{j-1},\ldots,1$.
Consecutive sizes have ratio at least $3/2$, as required.
To join parameter $2u$ to $u$ at new size $k$, the only cuts to check have $1\le i<2u+1$.
Put $z=i/(2u+1)$.
Then \phantomsection\label{eqn:joindecay}$C_{F_{\rm new}}(i)+\frac1{10k}\le0.95z \le\frac{24}{25}C_{G_{\rm old}}(i)$.
The right inequality follows from the lower bound on $G_t$.
For $i\le u$, $C_{F_{\rm new}}(i)=0$ and $k\ge200(u+1)$ suffice.
For $i>u$ use $u/(2u+1)\ge1/3$ and $1/(10k)\le0.01$.
The left inequality then follows from $0.95z+1.01/(3z)\ge2\sqrt{0.95\cdot1.01/3}>1.02$.
By Lemma~\ref{lem:short} this checks the physical joins.

\subsubsection{The last two sizes and the clock}
The last parameter-one stage has size $4000$.
For size $m=2000$ take a linear combination of the two arrays with $u=0,1$, using coefficients $\beta=\frac{\sqrt{1/3}}{V^{(1)}_{m,1}}$ and $\alpha=\frac{\sqrt{2/3}-\beta V^{(1)}_{m,0}}{V^{(0)}_{m,0}}$.
The array $\alpha(H^{(0)},V^{(0)})+\beta(H^{(1)},V^{(1)})$ has exit law $(2/3,1/3)$.
Since $V^{(0)}_{m,0}=1$ and $0\le V^{(1)}_{m,0}\le V^{(1)}_{m,1}$, we have $\alpha^2\le2/3$.
Its ideal entry mass at zero is at most $(2/3)(m+1)/(2m)\le17/50$.
At size $1000$ use the zero-parameter array, whose ideal entry mass at zero is at most $51/100$.
The only nontrivial cut in each join is $i=1$, and $\frac{17}{50}+\frac{1}{20000}<\frac{24}{25}\frac{0.99}{2}$, $\frac{51}{100}+\frac{1}{10000}<\frac{24}{25}\frac23$.
Both stages satisfy the support and minimum mass conditions of Lemma~\ref{lem:short}.
The last physical exit is concentrated at height zero.
Now all legal marks except the first empty column are frozen.
Their prescribed weights fix the empty column by normalization, giving the terminal law.

\begin{proof}[Proof of Proposition~\ref{prop:env}]
With $N+1$ full columns the physical time of a short stage is $\tau=Nd+1+\sum_{r\in P}h_r+a+t$.
Each move advances time by one.
Freezing changes the names of the columns and preserves the sum.
The incoming height $h$ at the first short stage appears at $Nd+1+h$ and has exactly $S_j-h$ slots left, where $S_j=\sum_{\nu=0}^j 2000(2^\nu+1)+2000+1000 =2000\cdot2^{j+1}+2000j+3000\le2d$.
The inequality uses $2m_j\le d$ and $j\le2^j$.
Let $T$ be the time at $(0,0)$ in a stage of size $m$.
By Section~\ref{subsec:freeze}, every nonzero interior move has $a<m$ and $t<\ell$ and so starts by $T+m+\ell-2$.
An exit carry can start only for $t<\ell-1$, and an entrance carry only for $a<m$.
Thus every move in this stage finishes by $T+m+\ell-1$.
The next stage begins at $T+m$ and has size at least $\ell-1$.
In the final stage $\ell=1$.
Hence no move starts at or after the common terminal time.

At each time add all moves with that time label.
The entrance and exit distributions of adjacent pieces cancel including the vertical carries, so this is one schedule of $Nd+1+S_j$ slots.
By Theorem~\ref{thm:compile} it implements an exact transpose with a variable environment.
Apply Lemma~\ref{lem:chains} and $2\le 2n$ to finish.
\end{proof}

The two schedules yield the upper bounds in Equations~\eqref{eqn:rate-cl} and~\eqref{eqn:rate-env}.
The full chain ends on a determinant rectangle.
Early exit leaves one nonrectangular parent with all legal marks occupied and one irreducible record sector.\par
\section{Arbitrary-circuit lower bounds and proof of optimality}\label{appendix:lower}

An arbitrary circuit can keep many columns active in superposition and bypass sweeps altogether.
By Theorem~\ref{thm:dual}, a lower bound follows from scores $V(h,i)$ that never increase on single-path moves and satisfy Equation~\eqref{eqn:dual} on each two-path block.
For input scores $x,y$ and output scores $u,v$, the determinant condition reads $(x-y)(u-v)\le g_{ij}^2(x-u)(y-v)$.
The surviving mark stays in its column while its partner grows.
Scoring each mark from its own column alone would give $x=u$, $y=v$, violating the condition whenever $x\ne y$.

We therefore couple the scores through the log-odds coordinates of all active columns.
The continuous inequality below limits the loss to about four units per coordinate.
Its discrete application compares a span of $2\ln d$ for reset with a span of $\ln d$ under the more general terminal law, to leading order.

\subsection{The continuous inequality}
Let $N\ge1$ and $\rvec=(r_0,\ldots,r_{N-1})\in\R^N$.
Throughout the converse put $K(t)=e^{t/2}-e^{-t/2}$, $K(t)^2=e^t+e^{-t}-2$.
The reason for this particular gap function is the identity
\begin{equation}\label{eqn:mobius}
 K\left(\ln\frac{v}{B-v}-\ln\frac{u}{B-u}\right)^2
 =(v-u)^2\frac{B}{u(B-u)}\frac{B}{v(B-v)}
       \quad (0<u,v<B).
\end{equation}
The last two factors are the derivatives of log odds at the two arguments.
This converts the square of a real gap into the square of the integer gap in Equation~\eqref{eqn:dual}, with precisely the two local speeds.

\begin{definition}\label{def:smooth}
A smooth comparison of cost $\kappa$ consists, for every $N$, of functions $F_i(\rvec)$, $J_{ij}(\rvec)$ for $0\le i,j<N$, with $D_N=C N^A$ for constants $A\in\Z_{\ge0}$, $C\ge1$ independent of $N$.
The following estimates must hold throughout the specified cube,
\begin{align}
 r_i-\kappa N\le F_i(\rvec)&\le r_i,\qquad 0\le J_{ij}(\rvec)\le1 ,
       \label{eqn:price}\\
 (F_j(\rvec)-F_i(\rvec))^2
    &\le K(r_j-r_i)^2\,J_{ij}(\rvec)J_{ji}(\rvec),\label{eqn:cross}\\
 |J_{ij}(\rvec)-J_{ji}(\rvec)|&\le D_N |r_j-r_i|.\label{eqn:change}
\end{align}
For each $\delta\ge0$, with $\rvec'=\rvec-\delta\ve_j$ in the same cube, where $\ve_j$ is a coordinate unit vector, we also require
\begin{align}
 0&\le F_i(\rvec)-F_i(\rvec')\le\delta,\label{eqn:monodrop}\\
 |F_i(\rvec)-F_i(\rvec')-J_{ij}(\rvec)\delta|&\le D_N\delta^2.\label{eqn:drop}
\end{align}
\end{definition}
One can read $J_{ij}$ as the slope of $F_i$ in coordinate $j$.
For use on diagrams the finite estimates above suffice.
In particular, Equation~\eqref{eqn:cross} forces $F_i=F_j$ whenever $r_i=r_j$.

\begin{theorem}[Comparison on the required interval]\label{thm:smooth}
For every $0<\theta\le1$ and every $N$ there is a smooth comparison on $[-2/\theta,2/\theta]^N$ with $\kappa=4+\theta$, $D_N=128\theta^{-2}$.

\end{theorem}

The proof constructs preliminary scores from a nondecreasing profile.
Proposition~\ref{prop:response} bounds its response to one coordinate, and Theorem~\ref{thm:weakcross} pairs two responses using Lemma~\ref{lem:endpoint}.
Averaging the scores over a small cube and adding a common drift then gives Theorem~\ref{thm:smooth}.

\subsection{Fitting affine functions to descents}\label{subsec:pressure}

In the continuous analysis $h$ denotes a real profile.
For $a,z\in\R$ define the logistic step and its unit-integral derivative density by
\begin{equation}\label{eqn:logistic-step}
 \ell_a(z)=\frac{1}{1+\exp((a-z)/2)},\qquad
 q_a(z)=\ell'_a(z)=\tfrac12\ell_a(z)\bigl(1-\ell_a(z)\bigr),
\end{equation}
and form the raw profile
\begin{equation}\label{eqn:profile}
 h(z)=h_{\rvec}(z)=z-4\sum_{i=0}^{N-1}\ell_{r_i}(z),
\end{equation}
which satisfies $z-4N\le h_{\rvec}(z)\le z$ for all $z\in\R$.

\begin{figure}[htbp]
\centering
\includegraphics{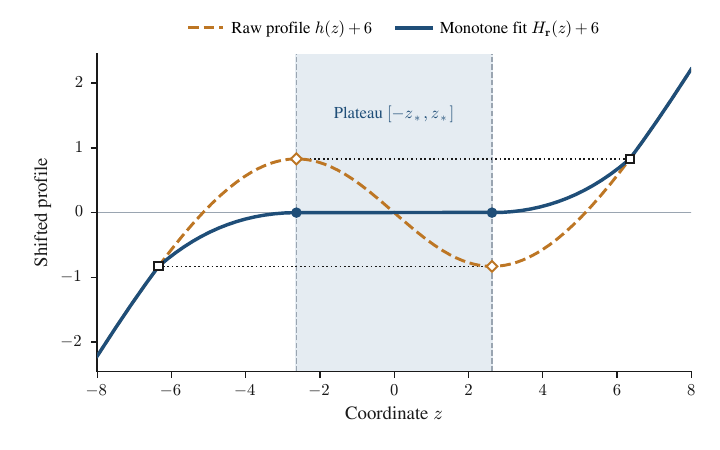}
\caption{Monotone profile construction for three coincident positions at $z=0$.
The dashed curve shows the shifted raw profile $h(z)+6=z-6\tanh(z/4)$, which reverses slope between local extrema at $(\mp z_*,\pm M_*)$ (open diamonds) with $z_*=2\ln(2+\sqrt{3})$ and $M_*=M_0+6=2\sqrt{3}-z_*$.
The solid curve shows the monotone fitted profile $H_{\rvec}(z)+6$ from integrating the interpolated level weights across the descent.
On the shaded plateau $[-z_*,z_*]$ between $(\pm z_*,0)$ (filled circles), $H_{\rvec}(z)+6$ stays flat in $z$ while retaining positive sensitivity to shifts of the three positions.
Dotted horizontal guides project the extremum levels $\pm M_*$ to the excursion endpoints $(\pm y_0,\pm M_*)$ solving $h(\pm y_0)+6=\pm M_*$ (open squares), beyond which $H_{\rvec}(z)+6$ coincides with $h(z)+6$.}\label{fig:crowd}
\end{figure}

Each step $4\ell_{r_i}$ subtracts up to $1/2$ from the slope.
Three coincident coordinates already create a descent (Figure~\ref{fig:crowd}).
We flatten these descents while retaining sensitivity to shifts of the coordinates, as required by Equation~\eqref{eqn:cross}.

For one descent from $M_0$ to $m_0$, we interpolate between the level indicators of the two rising branches with weight $(M_0+2-t)/(M_0-m_0+4)$ at level $t\in[m_0,M_0]$ and integrate over $t$.
Overlapping descents couple the weights at the expanded endpoints $M_i+2$ and $m_i-2$.
In Figure~\ref{fig:crowd} the raw slope is $-1/2$ at the origin.
The fitted profile departs from the raw one for $|z|<y_0\approx6.35$ and is flat between the extrema at $\pm z_*\approx\pm2.63$.
Advancing any one of the three positions raises both extremum levels and lifts the plateau.

\subsubsection{The finite system}
Between its local extrema $h$ is strictly monotone.
There are only finitely many such extrema, because $h'$ is a rational function of $\exp(z/2)$, with positive denominators and limit one at both ends.
Zeros of $h'$ without a sign change do not split a monotone interval.
The graph has increasing tails, so its decreasing pieces can be listed from left to right as $[a_i,b_i]$, with $b_i<a_{i+1}$.
In this list, indices refer to descents.
Write $M_i=h(a_i)$, $m_i=h(b_i)$, $u_i=M_i+2$, $l_i=m_i-2$.
We use the same construction for continuous profiles with increasing tails tending to $\pm\infty$ and finitely many strictly monotone pieces of this kind.
An empty list is allowed.
A useful crossing property follows by inspecting the pieces.
Whenever $x<y$ and $h(x)\ge t\ge h(y)$, some descent has $a_i<y$, $b_i>x$ and $m_i\le t\le M_i$.
This also holds if there is equality at one or both ends, by strict increase off the descents.

For each $i$ take the nearest index $L(i)<i$ with $M_{L(i)}\ge M_i$, and the nearest $R(i)>i$ with $m_{R(i)}\le m_i$, when they exist.
A missing left neighbor means the constant function zero, a missing right neighbor the constant function one.
Solve for affine functions $f_i(t)=\beta_i-\alpha_i t$ by the equations
\begin{equation}\label{eqn:fit}
 f_i(u_i)=f_{L(i)}(u_i),\qquad f_i(l_i)=f_{R(i)}(l_i).
\end{equation}
The arguments of the neighbor functions belong to their expanded intervals.
In fact $m_{L(i)}\le M_i\le M_{L(i)}$ when $L(i)$ exists.
If its minimum were higher than $M_i$, the crossing property between that minimum and $a_i$ would give a nearer qualifying descent.
Thus $l_{L(i)}<u_i\le u_{L(i)}$.
By reflection $l_{R(i)}\le l_i<u_{R(i)}$ on the other side.

\begin{lemma}[Finite maximum principle]\label{lem:max}
Consider finitely many affine functions on nondegenerate closed intervals with a real order parameter assigned to each.
Suppose any positive value at an upper endpoint can be passed, without decrease and at the same argument, to a function of strictly smaller order at a point of its interval strictly above its lower endpoint.
Suppose a positive value at a lower endpoint can likewise be passed to strictly larger order at a point of its interval strictly below its upper endpoint.
Then all the functions are nonpositive throughout their intervals.
\end{lemma}
\begin{proof}
If the largest value is positive, choose a function of greatest order attaining it.
The maximum occurs at an endpoint by affinity.
A lower endpoint would pass it to a larger order.
Thus some upper endpoint attains the maximum.
Among such upper endpoints choose one of least order.
Its value passes to a smaller order at a point strictly above the lower endpoint.
By affinity the upper endpoint there attains that maximum.
This contradicts minimality.
\end{proof}

Apply Lemma~\ref{lem:max} with order $a_i$ to the homogeneous difference of two solutions of Equation~\eqref{eqn:fit}, then to the negative difference.
The homogeneous system has zero kernel.
It is square with two unknown coefficients per descent, so Equation~\eqref{eqn:fit} has a unique solution.
The same argument applied to $-f_i$ and $f_i-1$ gives $0\le f_i\le1$ on $[l_i,u_i]$.
Under reflection $h^*(z)=-h(-z)$ the corresponding lines are $1-f_i(-t)$ by uniqueness.

\subsubsection{An order relation for overlapping intervals}
\begin{lemma}\label{lem:lineorder}
Let $h\le\widetilde h$ pointwise and put tildes on the data of the second system.
Suppose $a_i<\widetilde b_j$ and $t\in[m_i,M_i]\cap[\widetilde m_j,\widetilde M_j]$.
Then $f_i(v)\le\widetilde f_j(v)\;(t-2\le v\le t+2)$.
\end{lemma}
\begin{proof}
Use all pairs with $a_i<\widetilde b_j$ for which the two expanded intervals overlap in positive length.
On the overlap take the difference $f_i-\widetilde f_j$ with order $a_i+\widetilde b_j$.
We check the upper endpoint rule in Lemma~\ref{lem:max}.

If $u_i\le\widetilde u_j$, a positive difference at $u_i$ implies $L(i)$ exists since $\widetilde f_j\ge0$.
Replace $i$ by $L(i)$.
The order decreases, the difference is preserved, and the common argument is above both lower endpoints.
If $\widetilde u_j<u_i$, then $\widetilde h(a_i)\ge h(a_i)>\widetilde M_j$.
In view of $a_i<\widetilde b_j$ and the decrease of $\widetilde h$ on its $j$th piece, we have $a_i<\widetilde a_j$.
The crossing property from $a_i$ to $\widetilde a_j$ at level $\widetilde M_j$ shows that $\widetilde L(j)$ exists with $\widetilde b_{\widetilde L(j)}>a_i$.
Replacing $j$ by this neighbor gives the required passage again.

Reflection exchanges the roles of the profiles in reverse order and preserves the difference after reversing the argument.
Reflection symmetry gives the lower endpoint rule.
The maximum principle applies on every overlap, which includes $[t-2,t+2]$ for a pair in the statement.
\end{proof}

Set \phantomsection\label{eqn:gammas}$\gamma_i^+=\alpha_i-\alpha_{L(i)}$ and $\gamma_i^-=\alpha_i-\alpha_{R(i)}$ with missing slopes zero.
The matching equations give, as identities on the whole line,
\begin{equation}\label{eqn:packet}
 f_i(v)-f_{L(i)}(v)=\gamma_i^+(M_i+2-v),\qquad
 f_i(v)-f_{R(i)}(v)=-\gamma_i^-(v-m_i+2).
\end{equation}
Both coefficients are nonnegative.
Apply Lemma~\ref{lem:lineorder} to $L(i),i$ in the same system at level $M_i$, or use $f_i\ge0$ if the left neighbor is absent.
This proves the first assertion, and reflection gives the second.

\subsubsection{A fitted value at each spatial point}
For $t\ge h(z)$ let $i$ be the last top strictly to the left of $z$ with $M_i\ge t$.
Write $U_h(z,t;v)=f_i(v)$, or zero if there is no such top.
The crossing property shows $m_i\le t$ for this choice.
If $z$ belongs to the descent, use $m_i\le h(z)$.
Otherwise $m_i>t$ would force a later eligible top before $z$.
Thus the value is in $[0,1]$ for $t-2\le v\le t+2$.
For $t\le h(z)$ reflection defines a separate companion $1-U_{h^*}(-z,-t;-v)$, using the first bottom strictly to the right of $z$ of level at most $t$, or one if absent.
Equation~\eqref{eqn:split} requires both expressions up to and including $t=h(z)$.
The function $D_h$ below uses $U_h$ at equality and the reflected companion only for $t<h(z)$.

Define the function of level
\begin{equation}\label{eqn:level-function}
 D_h(z,t)=
 \begin{cases}
   U_h(z,t;t), & t\ge h(z),\\
   1-U_{h^*}(-z,-t;-t),&t<h(z).
 \end{cases}
\end{equation}
If $h\le\widetilde h$ then $D_h\le D_{\widetilde h}$.
Indeed, for $t\ge\widetilde h(z)$ and a selected $a_i$ of $h$, the second profile goes from $\widetilde h(a_i)\ge t$ to $\widetilde h(z)\le t$.
Its last eligible descent has $\widetilde b_j>a_i$, so Lemma~\ref{lem:lineorder} applies.
For $t<h(z)$ reflect.
In the intermediate case the selected top and bottom lie on opposite sides of $z$, so the same lemma proves the stronger inequality
\begin{equation}\label{eqn:split}
 U_h(z,t;v)\le 1-U_{\widetilde h^*}(-z,-t;-v)
 \quad\bigl(h(z)\le t\le\widetilde h(z),\quad |v-t|\le2\bigr).
\end{equation}
Missing selections use the bounds zero and one.

Take $A$ below all bottoms and $h(z)$, and $B$ above all tops and $h(z)$.
Define
\begin{equation}\label{eqn:area}
 H_h(z)=A+\int_A^B D_h(z,t)\,\dd t .
\end{equation}
For lower levels $D_h=1$, for higher levels $D_h=0$.
Hence the definition is independent of $A,B$ and is order preserving in $h$.
Translation of either argument or value commutes with the construction.
In particular $H_{h+c}=H_h+c$ and $H_{h(\,\cdot+u)}(z)=H_h(z+u)$.
For a straight line $h(z)=z+c$, there are no descents and $H_h=h$.

\subsubsection{Excursions, including tied extrema}
\begin{figure}[t]
\centering
\includegraphics{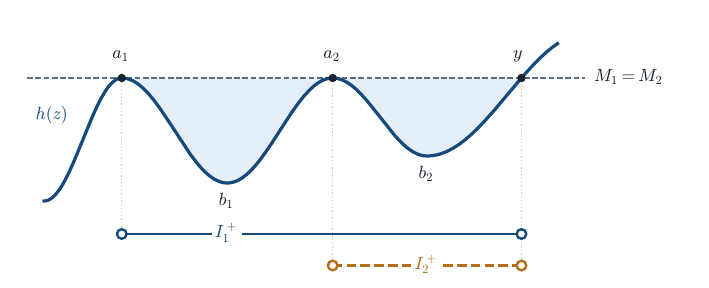}
\caption{Nested upper-excursion intervals for a profile $h(z)$ with tied local maxima $M_1=M_2$ at $a_1<a_2$.
Reaching but not exceeding the common peak at $a_2$ leaves the first excursion open, so $I_1^+=(a_1,y)$ and $I_2^+=(a_2,y)$ share the right boundary $y$.}
\label{fig:ties}
\end{figure}

There is a finite formula for Equation~\eqref{eqn:area}.
For each top define $y_i=\inf\{y>a_i:h(y)>M_i\}$, $I_i^+=(a_i,y_i)$.
We have $a_i<y_i$, $h(y_i)=M_i$ and $h\le M_i$ throughout the closed interval.
The lower excursion $I_i^-=(x_i,b_i)$ is obtained by reflection.
Thus $h(x_i)=m_i$ and $h\ge m_i$ throughout.
As in Figure~\ref{fig:ties}, an intervening contact at exactly the old level does not stop an excursion.
This convention is essential when equal tops or equal bottoms occur.

To derive the formula, list the tops $a_i<z$ whose levels are at least $t\ge h(z)$ and at least as large as every intervening top strictly before $z$.
Start at the rightmost eligible top, and follow $L$ until it is missing.
These are exactly the listed tops, including ties.
By telescoping Equation~\eqref{eqn:packet}, $U_h(z,t;v)$ is the sum of $\gamma_i^+(M_i+2-v)$ over the list.
Integrate at $v=t$ for $t\ge h(z)$, and reflect for $t<h(z)$.
With $\Phi(d)=2d+d^2/2$, $\chi_i^\pm=\one_{I_i^\pm}$, and $A_i^\pm=\gamma_i^\pm\chi_i^\pm$, this gives
\begin{equation}\label{eqn:fitH}
 H_h(z)=h(z)+\sum_i A_i^+(z)\Phi(M_i-h(z))
             -\sum_i A_i^-(z)\Phi(h(z)-m_i).
\end{equation}
At $t=h(z)$ the list contains $i$ exactly for $a_i<z\le y_i$.
Indeed, if $z>y_i$ and $h(z)\le M_i$, some point strictly between $a_i$ and $z$ has value above $M_i$.
The maximum on $[a_i,z]$ is then attained at a higher intervening top.
Conversely on $[a_i,y_i]$ the level $M_i$ is never exceeded.
The reflected list uses $x_i\le z<b_i$.
Replacing these half-open intervals by open intervals in Equation~\eqref{eqn:fitH} has no effect because $\Phi(0)=0$.
Each summand is continuous, including at tied contacts.

For the profile Equation~\eqref{eqn:profile} write $H_{\rvec}=H_h$ and define
\begin{equation}\label{eqn:ws}
 w=1-\sum_i A_i^+(2+M_i-h)-\sum_i A_i^-(2+h-m_i),\qquad
 s=\sum_i A_i^+-\sum_i A_i^- .
\end{equation}
Except for the finitely many endpoints, differentiation gives
\begin{equation}\label{eqn:fitderiv}
 H_{\rvec}'=w h',\qquad 2|s|\le w\le1 .
\end{equation}
Away from the excursion endpoints, apply Equation~\eqref{eqn:split} to the same profile at $t=h(z)$ and evaluate at $v=t\pm2$.
Telescoping identifies the two nonnegative differences with $w\pm2s$.
The bound $w\le1$ follows from the nonnegative coefficients.
In the interior of each descent the two selections at $t=h(z)$ give the same line, so $w=0$ there.
Off the descents $0\le h'\le1$.
Thus $H_{\rvec}'\in[0,1]$ except at finitely many endpoints.
By continuity we can add these increment bounds across the endpoints.
Together with comparison with straight lines this proves
\begin{equation}\label{eqn:fit-bounds}
 z-4N\le H_{\rvec}(z)\le z,\qquad
 0\le H_{\rvec}(y)-H_{\rvec}(x)\le y-x\quad(x\le y).
\end{equation}
Increasing a mark increases the raw profile pointwise, so the fitted one is nondecreasing in each coordinate.
Translation gives $H_{\rvec+u\one}(z)=H_{\rvec}(z-u)+u$.
By monotonicity and Equation~\eqref{eqn:fit-bounds}, $\|H_{\rvec}-H_{\rvec'}\|_\infty\le \|\rvec-\rvec'\|_\infty$.

\subsubsection{A normalized gap that remains defined at coincidences}
Let $D_{\rvec}(z)=H_{\rvec}(z)-z$.
All unbounded integrals below are over $\R$ with Lebesgue measure.
Set
\begin{equation}\label{eqn:weak-P}
 P_i(\rvec)=r_i+\int q_{r_i}(z)D_{\rvec}(z)\,\dd z
  =\int q_0(t)\bigl(H_{\rvec}(r_i+t)-t\bigr)\,\dd t.
\end{equation}
Both expressions converge by Equation~\eqref{eqn:fit-bounds}.
The first shows $r_i-4N\le P_i\le r_i$.
The second shows that $P_i$ is nondecreasing in each position.
It is translation covariant.
Comparing configurations at sup distance $u$ with uniform shifts by $\pm u$ shows that $P_i$ is $1$-Lipschitz in the supremum norm.
Permutations of positions permute the $P_i$.

For distinct indices $i,j$ put $a=r_i$, $b=r_j$, allowing $a=b$.
Let $c=\cosh((b-a)/4)$ and define
\begin{equation}\label{eqn:gdef}
 g(z)=\ell_a(z)(1-\ell_b(z))\ell_b(a)
 =\frac{1}{4c\bigl(c+\cosh((z-(a+b)/2)/2)\bigr)},\quad
 T=2g(\ell_a+\ell_b-1).
\end{equation}
Elementary manipulation gives
\begin{equation}\label{eqn:g-id}
 \ell_a-\ell_b=K(b-a)g,\quad q_aq_b=c^2g^2,\quad
 g'=-T/4,\quad q_b-q_a=K(b-a)T/4.
\end{equation}
In particular $2g\le q_a+q_b$ and $|T|\le2g$.
Define
\begin{equation}\label{eqn:weak-W}
 W_{ij}(\rvec)=\int (g+TD_{\rvec}/4)\,\dd z
             =\int g H_{\rvec}'\,\dd z .
\end{equation}
For the second identity integrate by parts using bounded $D_{\rvec}$, exponential decay of $g$ and Lipschitz continuity of $H_{\rvec}$.
Because $2(\ln\ell_b-\ln\ell_a)$ is a primitive of $\ell_a-\ell_b$ with limits $a-b$ and zero, we have $K(b-a)\int g=b-a$.
Equation~\eqref{eqn:weak-P}, Equation~\eqref{eqn:g-id}, and Equation~\eqref{eqn:weak-W} now imply
\begin{equation}\label{eqn:gapfactor}
 P_j-P_i=K(b-a)W_{ij},\qquad 0\le W_{ij}=W_{ji}\le1.
\end{equation}
At $a=b$ the integral in Equation~\eqref{eqn:weak-W} still defines $W_{ij}$ without division by zero, which avoids singularities when we regularize the comparison near coincident positions.

By Equation~\eqref{eqn:gapfactor}, controlling the preliminary score difference $P_j-P_i$ reduces to bounding $W_{ij}^2$ by the product of the directional derivatives of $P_i$ with respect to $r_j$ and of $P_j$ with respect to $r_i$.
Through Equation~\eqref{eqn:weak-P}, each cross derivative averages the directional response of $H_{\rvec}(z)$ as one coordinate $r_p$ increases.
Outside the plateaus, advancing $r_p$ lifts the raw profile $h_{\rvec}(z)$ at rate $4q_{r_p}(z)$ and contributes a local term proportional to the spatial slope weight $w(z)$ in Equation~\eqref{eqn:fitderiv}.
Across the excursions and plateaus, moving $r_p$ also shifts the extremum levels $M_i$ and $m_i$ at rates $4q_{r_p}(a_i)$ and $4q_{r_p}(b_i)$, displacing the affine weights throughout each excursion by an amount enhanced by the excursion depth.
We now establish a pointwise lower bound combining both contributions.

\subsection{Response to moving a single position}\label{subsec:response}
We retain the notation of Section~\ref{subsec:pressure}.
For each upper excursion $I_i^+=(a_i,y_i)$ choose $v_i^+\in[a_i,y_i]$.
For each lower one $I_i^-=(x_i,b_i)$ choose $v_i^-\in[x_i,b_i]$.
The choices are independent.
With $A_i^\pm$ from Equation~\eqref{eqn:fitH}, put
\begin{equation}\label{eqn:Li}
 L_i^+(z)=A_i^+(z)
       \left(2+\frac{M_i-h(v_i^+)}2\,\one_{\{z<v_i^+\}}\right),\qquad
 L_i^-(z)=A_i^-(z)
       \left(2+\frac{h(v_i^-)-m_i}2\,\one_{\{z>v_i^-\}}\right).
\end{equation}
For a mark at location $b$ define
\begin{equation}\label{eqn:response}
 \mathcal R_b(z)=4q_b(z) w(z)
       +4\sum_i \bigl(q_b(a_i)L_i^+(z)+q_b(b_i)L_i^-(z)\bigr).
\end{equation}
The term proportional to the depth at the chosen point will be important for deep excursions.

\begin{proposition}[Directional estimate]\label{prop:response}
Fix $\rvec$ and distinct mark indices $j,k$.
At almost every point of the plane $\rvec+x\ve_j+y\ve_k$ the following assertion holds for both directions $p=j,k$.
Denote the configuration at that point again by $\rvec$.
For every choice in Equation~\eqref{eqn:Li}, for almost every $z$,
\begin{equation}\label{eqn:dini}
 \liminf_{\tau\downarrow0}
 \frac{H_{\rvec+\tau\ve_p}(z)-H_{\rvec}(z)}{\tau}
   \ge\mathcal R_{r_p}(z).
\end{equation}
The statement holds with almost every $x$ followed by almost every $y$.
\end{proposition}

We prove this without differentiating extremum locations.
First we measure the effect of finite changes of endpoint levels with the same neighbor relations.
We then construct a perturbation for which this finite calculation applies.

\subsubsection{The response of the affine system}
For a fixed profile replace Equation~\eqref{eqn:fit} by a system on lines $G_i$ with both missing neighbors zero and right sides $\xi_i^+,\xi_i^-$,
\begin{equation}\label{eqn:forced}
 G_i(u_i)-G_{L(i)}(u_i)=\xi_i^+,\qquad
 G_i(l_i)-G_{R(i)}(l_i)=\xi_i^- .
\end{equation}
It has the same invertible linear part.
Nonnegative right sides give nonnegative $G_i$ on their expanded intervals by Lemma~\ref{lem:max} applied to $-G_i$.
Write $G^{i,+}$ for the solution with the single unit source $\xi_i^+=1$.
In particular $G^{i,+}_i(u_i)\ge1$.
The solution $G^{i,-}$ with the single lower unit source is the reflection of the corresponding upper solution for $h^*$, with argument reversed and no change of sign.

Define $\mathcal B_h(z;G)$ by integrating the selected line at each level $t$ as follows.
Above $h(z)$ use $G_i(t)$ at the last eligible top before $z$.
Below $h(z)$ use $G_i(t)$ at the first eligible bottom after $z$.
Both missing selections give zero.
The resulting integral is a linear functional of $G$, supported in a bounded range of levels for fixed $z$, and nonnegative for lines nonnegative on their expanded intervals.

\begin{lemma}[Integrated response of one top]\label{lem:gain}
Suppose $a_i<z<v$, $h(z),h(v)\le M_i$, and every top with $a_i\le a_k<v$ is at most $M_i$.
Then
\begin{equation}\label{eqn:gain}
 \mathcal B_h(z;G^{i,+})\ge\frac{M_i-h(v)}2.
\end{equation}
The reflected statement holds at a bottom.
\end{lemma}
\begin{proof}
Write $m=h(v)$, $M=M_i$ and $G=G^{i,+}$.
On the indices with $a_i\le a_k<v$ we claim $G_k(t)\ge B(t):=\frac{t-m+2}{M-m+4}\;(l_k\le t\le u_k)$.
Apply Lemma~\ref{lem:max} to $B-G_k$ on this set.
At the first top $B(u_i)=1\le G_i(u_i)$.
At any other upper endpoint the predecessor stays within the set because $M_i\ge M_k$.
At a lower endpoint a positive difference requires $B(l_k)>0$, hence $m_k>h(v)$.
The bottom $b_k$ must precede $v$ by strict decrease on the piece.
The crossing property from $b_k$ to $v$ at level $m_k$ shows that the successor exists and its top precedes $v$.
All passages stay inside.

For $t\in[m,M]$ above $h(z)$, top $i$ is eligible and the selected top belongs to the set.
For $t$ below $h(z)$, a crossing between $z$ and $v$ guarantees that the selected bottom has top before $v$.
Its top cannot precede $a_i$ because its bottom is after $z>a_i$.
In both cases the selected line dominates $B(t)$.
Outside this level range it is nonnegative.
Integration yields $\int_m^M B(t)\,\dd t=(M-m)/2$.
\end{proof}

\subsubsection{An exact finite difference}
Consider a profile $\widetilde h\ge h$ with the same descent endpoints in space.
Fix $z$ with $h(z)$ unequal to every top and bottom level.
Require the weak order, including ties, of the top levels together with $h(z)$ to be preserved when all values are replaced by their tilded versions.
Impose the same requirement separately for the bottom levels together with $h(z)$.
Write $d_0=\widetilde h(z)-h(z)$, $d_i^+=\widetilde M_i-M_i$, $d_i^-=\widetilde m_i-m_i$.
The neighbors are unchanged, as are the two record lists evaluated at the respective splitting levels $h(z)$ and $\widetilde h(z)$.
The lines $G_i=\widetilde f_i-f_i$ solve Equation~\eqref{eqn:forced} in the \emph{new} system with
\begin{equation}\label{eqn:sources}
 \xi_i^+=\gamma_i^+d_i^+,\qquad \xi_i^-=\gamma_i^-d_i^-.
\end{equation}
Indeed evaluate the old identities Equation~\eqref{eqn:packet} at the new endpoints and subtract them from the new fits.
All these sources are nonnegative and use the old slope differences.

There is an exact identity
\begin{equation}\label{eqn:difference}
 \begin{aligned}
 H_{\widetilde h}(z)-H_h(z)
 &=w(z)d_0+\mathcal B_{\widetilde h}(z;G)\\
 &\quad+\sum_i A_i^+(z)
    \left(2d_i^++\frac{d_0^2-(d_i^+)^2}{2}\right)\\
 &\quad+\sum_i A_i^-(z)
    \left(2d_i^--\frac{d_0^2-(d_i^-)^2}{2}\right).
 \end{aligned}
\end{equation}
To see this, telescope the upper part of $\mathcal B_{\widetilde h}$ over the new selected lines, as for Equation~\eqref{eqn:fitH}.
For an active top the difference $G_i-G_{L(i)}$ integrates from $\widetilde h(z)$ to $\widetilde M_i$ to give $(\widetilde\gamma_i^+-\gamma_i^+) \Phi(\widetilde M_i-\widetilde h(z)) +\gamma_i^+d_i^+(\widetilde M_i-\widetilde h(z))$.
Subtracting this from the corresponding change in the upper term of Equation~\eqref{eqn:fitH} leaves $\gamma_i^+[2d_i^+ +(d_0^2-(d_i^+)^2)/2-(2+M_i-h(z))d_0]$.
For an active bottom, put $\Delta=h(z)-m_i$ and $\widetilde\Delta=\Delta+d_0-d_i^-$.
The corresponding integral of $G_i-G_{R(i)}$ over $[\widetilde m_i,\widetilde h(z)]$ is $-(\widetilde\gamma_i^{-}-\gamma_i^-)\Phi(\widetilde\Delta) +\gamma_i^-d_i^-\widetilde\Delta$.
Subtracting it from the change in the lower term of Equation~\eqref{eqn:fitH} leaves $\gamma_i^-[2d_i^{-}-(d_0^2-(d_i^-)^2)/2-(2+\Delta)d_0]$.
Adding the direct change $d_0$ proves Equation~\eqref{eqn:difference}.

By linearity, the integral in Equation~\eqref{eqn:difference} is a sum of unit responses weighted by Equation~\eqref{eqn:sources}.
Discard only nonnegative terms.
For an active top with $z<v_i^+$ keep the contribution $\gamma_i^+d_i^+\frac{\widetilde M_i-\widetilde h(v_i^+)}2$.
This is a lower bound by Lemma~\ref{lem:gain}, since all intervening top comparisons were preserved.
If the new depth is negative the bound holds by nonnegativity alone.
For an active bottom with $v_i^-<z$ keep the reflected expression.
This proves the required finite estimate without a limit of inverses of linear systems.

\subsubsection{Tied levels for almost every parameter}
For a configuration and a chosen direction $p$, call the variation \emph{compatible} if equal top levels have equal values of $q_{r_p}$ at their locations, and the same holds for equal bottom levels.
No condition between a top and a bottom is needed.

Vary $r_p$ along a line, with parameter $t$.
The profile is continuously differentiable in that parameter and its derivative is $4q_{r_p}(z)$.
If two local maxima have equal values and distinct parameter derivatives at some parameter, enclose their locations in disjoint bounded open intervals with rational endpoints.
These can be chosen so that the maxima give the respective suprema there and so that, on their compact closures, the parameter derivatives on the first interval exceed a constant $c_1$ strictly greater than an upper bound $c_2$ for those on the second, possibly after interchanging the intervals.
By joint continuity on the compact closures, the same bounds $c_1>c_2$ persist across a rational open interval of parameters containing the given one.
Applying the mean value theorem pointwise in space shows that the first supremum grows at rate at least $c_1$ and the second at rate at most $c_2$, so their difference is strictly increasing on that parameter interval without tracking individual extrema across degeneracies.
It can vanish at most once.
There are countably many such triples of rational intervals.
The same reasoning applied to the negative profile treats minima.
Hence the exceptional set on every parameter line is countable.

For use on a plane we record measurability explicitly.
Fix two open rational spatial intervals.
In the space of a parameter pair and two spatial locations require membership in those intervals and inequality of the two variations.
These are open conditions.
Equality of profile values and the requirement that each dominates all values on its assigned interval are closed conditions by continuity.
Domination on an open interval implies a local maximum.
Conversely every local maximum, even at a degenerate critical point, dominates on some such interval with rational endpoints.
Within $\R^4$ the intersection of the closed and open conditions is a countable union of compact sets, so its projection onto the parameter pair is Borel.
Taking a countable union over interval pairs and repeating for minima shows that incompatibility in each direction is Borel.
Because every line section along the varied coordinate is countable, Fubini's theorem gives planar measure zero for each direction's incompatible set, hence compatibility in both directions at almost every point of the plane and for almost every $x$ followed by almost every $y$.

\subsubsection{A perturbation with fixed descents}
Fix such a configuration, one compatible direction $p$ and the choices $v_i^\pm$.
Exclude $z$ with $h(z)$ equal to any top or bottom level.
There are only finitely many such points since $h$ has finitely many strictly monotone pieces.
Let $S$ be the finite set consisting of $z$, all top and bottom locations, and all the chosen points.
For $0<\lambda<1$ put $r(x)=4\lambda q_{r_p}(x)$.
For $\tau>0$ use
\begin{equation}\label{eqn:tent}
 \rho_\tau(x)=\max\left(0,\ \max_{y\in S}
   \left[\tau r(y)-\tfrac12\max_{u\in[x,y]_*}|h(u)-h(y)|\right]\right),\qquad
 \widetilde h_\tau(x)=h(x)+\rho_\tau(x),
\end{equation}
where $[x,y]_*$ is the closed interval with those endpoints in either order.
Three facts make this perturbation useful.

\begin{enumerate}
\item On a monotone piece the change of $\rho_\tau$ between two arguments is at most half the absolute change of $h$.
Indeed extending the interval from a given center by that segment increases its maximum oscillation from the center by at most the oscillation on the segment.
The bound in both directions follows by containment in the union of intervals, then by taking maxima.
Thus $\widetilde h_\tau$ is continuous and has exactly the same strictly monotone pieces as $h$.
\item For all sufficiently small $\tau$ we have $\rho_\tau(y)=\tau r(y)$ at every $y\in S$.
Between any two distinct centers the oscillation exceeds zero, and there are finitely many pairs.
All strict comparisons among the relevant endpoint levels and with $h(z)$ persist.
Compatibility preserves the ties among tops and among bottoms.
Hence Equation~\eqref{eqn:difference} applies to the perturbed profile $\widetilde h_\tau$.
\item For all sufficiently small $\tau$,
\begin{equation}\label{eqn:sandwich}
 h\le\widetilde h_\tau\le h_{\rvec+\tau\ve_p}.
\end{equation}
To see this, near each $y\in S$ the actual parameter derivative is strictly greater than $r(y)$ for small positive changes, by positivity of $q_{r_p}(y)$ and $\lambda<1$.
Outside this neighborhood the interval from $y$ to the argument traverses a fixed positive oscillation on either side, so the corresponding term in Equation~\eqref{eqn:tent} is nonpositive for small $\tau$.
Use the mean value theorem inside the neighborhood and take the minimum of the finitely many thresholds.
\end{enumerate}

\begin{proof}[Completion of the proof of Proposition~\ref{prop:response}]
Use the order preservation of Equation~\eqref{eqn:area} in Equation~\eqref{eqn:sandwich}.
In Equation~\eqref{eqn:difference} for $\widetilde h_\tau$ we have $d_0=\tau r(z)$, $d_i^+=\tau r(a_i)$, $d_i^-=\tau r(b_i)$.
After division by $\tau$ the quadratic terms tend to zero.
The lower bounds on the unit responses give exactly the depths in Equation~\eqref{eqn:Li} in the limit, since $\widetilde h_\tau$ converges uniformly to $h$.
Thus the lower right derivative is at least $\lambda\mathcal R_{r_p}(z)$.
Let $\lambda$ increase to one.
The plane assertion follows from compatibility just proved.
No assumption of simple critical points was used.
\end{proof}

Proposition~\ref{prop:response} bounds the lower directional rate of the fitted profile $H_{\rvec}$ at almost every point on any two-coordinate slice.
Averaging $\mathcal R_{r_j}$ against $q_{r_i}$ and $\mathcal R_{r_i}$ against $q_{r_j}$ transfers this profile sensitivity directly to the lower directional rates $A_{ij}$ and $A_{ji}$ of the preliminary scores $P_i$ and $P_j$.
Because the directional estimate holds simultaneously for all interior excursion witness points on a common full-measure set of configurations, both cross directions can share a single witness selection tailored to the pair $(i,j)$.
Combining the two response integrals via a quadratic form in a free positive parameter $t$ then decomposes the normalized gap $W_{ij}$ into a local slope piece and a sum over excursions.

\subsection{The product of the two responses}\label{subsec:comparison}
For a pair $i\ne j$ keep $a=r_i$, $b=r_j$ and $c,g,T$ from Equation~\eqref{eqn:gdef}.
The preceding analysis makes no separation assumption on $a,b$.
For $\tau_m=1/(m+1)$ define
\begin{equation}\label{eqn:lower-rate}
 A_{ij}(\rvec)=\liminf_{m\to\infty}
       \frac{P_i(\rvec+\tau_m\ve_j)-P_i(\rvec)}{\tau_m}.
\end{equation}
These lower rates are measurable, being formed from continuous functions, and lie in $[0,1]$.
They agree with the partial derivatives where the latter exist.

\begin{theorem}[Almost-everywhere comparison]\label{thm:weakcross}
On every coordinate plane obtained by varying $r_i,r_j$ and fixing all other positions, at almost every point,
\begin{equation}\label{eqn:weakcross}
 W_{ij}^2\le A_{ij}A_{ji} .
\end{equation}
\end{theorem}

\subsubsection{Reducing the derivative to an integral}
Fix a configuration in the full-measure set of Proposition~\ref{prop:response} and put $C=A_{ij}$, $D=A_{ji}$.
For every choice of the points in Equation~\eqref{eqn:Li},
\begin{equation}\label{eqn:boundsCD}
 \int q_a\mathcal R_b\le C,\qquad
 \int q_b\mathcal R_a\le D .
\end{equation}
Indeed, for fixed choices in Equation~\eqref{eqn:Li} put $U_m(z)=q_a(z) \frac{H_{\rvec+\tau_m\ve_j}(z)-H_{\rvec}(z)}{\tau_m}$.
By monotonicity and the supremum norm bound, $0\le U_m\le q_a$.
Since $i\ne j$, Equation~\eqref{eqn:weak-P} gives $C=\liminf_m\int U_m$.
The response is measurable in $z$ and is the sum of a bounded multiple of $q_b$ and finitely many bounded terms of compact support.
By Equation~\eqref{eqn:dini} and Fatou's lemma, $\int q_a\mathcal R_b\le\int\liminf_m U_m\le C$.
Exchange $i,j$ for the second bound.
Both bounds hold for every choice at the fixed configuration.
Thus the same witnesses may be used for both directions, with no need to select them measurably as functions of the configuration.

\subsubsection{The contribution of one excursion}
Define the functions
\begin{equation}\label{eqn:Jdef}
 \begin{aligned}
 B&=1-4(q_a+q_b),\qquad E=B-h'=4\sum_{k\ne i,j}q_{r_k}\ge0,\\
 J&=8g\left[\left(1-\frac{\ell_a+\ell_b}2\right)^2+
                      \frac{(\ell_a-\ell_b)^2}{12}\right],
 \qquad J_*=J+4T .
 \end{aligned}
\end{equation}
Here $J$ is a scalar function of $z$.
Differentiation using $\ell_a'=q_a$, $\ell_b'=q_b$ and Equation~\eqref{eqn:g-id} gives
\begin{equation}\label{eqn:primitives}
 T'=4q_aq_b-gB,\qquad J'=-TB-2T'.
\end{equation}
For a direct check put $X=\ell_a+\ell_b-1$ and $Y=\ell_a-\ell_b$.
Then $B=X^2+Y^2$, $X'=(1-B)/4$, $Y'=-XY/2$ and $g'=-gX/2$.
Also $4c^2g=\ell_a+\ell_b-2\ell_a\ell_b=(1-X^2+Y^2)/2$.
Thus $T'=g((1-B)/2-X^2)=4q_aq_b-gB$.
Since $J+2T=2g(1+X^2+Y^2/3)$, its derivative is $-2gX(X^2+Y^2)=-TB$, proving the second identity.

\begin{lemma}[Endpoint estimate]\label{lem:endpoint}
Let $h$ be as in Equation~\eqref{eqn:profile}, $x<y$, and let $x$ be a local maximum with $h(x)=h(y)=M$ and $h\le M$ on $[x,y]$.
For the pair above there exists $v\in[x,y]$ such that
\begin{equation}\label{eqn:exit}
 J(y)-J(x)+8c^2g(x)\int_x^y g
       +2c^2g(x)\bigl(M-h(v)\bigr)\int_x^v g\ \ge0 .
\end{equation}
\end{lemma}

The proof in Section~\ref{subsec:scalar} reduces Equation~\eqref{eqn:exit} to a scalar inequality in the logistic coordinates of the two endpoints.
It uses a sum of positive terms from the other positions, with no bound on their number.
The first two terms of Equation~\eqref{eqn:exit} alone may leave a deficit.
The final term is the contribution supplied by Lemma~\ref{lem:gain}.
The estimates in Section~\ref{subsec:scalar} select where that contribution is needed.

For the summation below, let $(x,y)$ denote one excursion, $\chi=\one_{(x,y)}$, $\gamma$ its coefficient, $L$ the corresponding function in Equation~\eqref{eqn:Li}, and $\xi$ its distinguished extremum, the left endpoint for an upper excursion and the right endpoint for a lower one.
Use $M=h(x)$ for an upper excursion and $m=h(y)$ for a lower one.
The following two expressions are exact derivatives by Equation~\eqref{eqn:primitives},
\begin{equation}\label{eqn:derivativeA}
 A_+=-(2+M-h)T'-ET=[J+(h-M)T]',\qquad
 A_-=-(2+h-m)T'+ET=[-J_*-(h-m)T]'.
\end{equation}
Consequently $\int_x^y A_+=J(y)-J(x)$ for an upper excursion, and $\int_x^y A_-=J_*(x)-J_*(y)$ for a lower one.
On reflection $r_k\mapsto-r_k$, $z\mapsto-z$, the raw profile becomes $-h(z)-4N$, while $g$ is unchanged and $J$ becomes $J_*$.
For a lower excursion apply Lemma~\ref{lem:endpoint} on $[-y,-x]$, where $-y$ is a local maximum of the reflected profile.
The additive constant $-4N$ cancels from the depth.
Writing $-v$ for the witness yields $J_*(x)-J_*(y)+8c^2g(y)\int_x^y g +2c^2g(y)(h(v)-m)\int_v^y g\ge0$.
We can choose the points in Equation~\eqref{eqn:Li} so that on \emph{each} excursion
\begin{equation}\label{eqn:paid}
 \int\bigl(\gamma\chi A_\pm+4c^2g(\xi)gL\bigr)\ge0.
\end{equation}
For an upper excursion, integrating the second term of Equation~\eqref{eqn:paid} over $(x,y)$ gives $\gamma$ times the sum of the two nonnegative integral terms in Equation~\eqref{eqn:exit}.

\subsubsection{Summing before taking absolute values}
\begin{proof}[Proof of Theorem~\ref{thm:weakcross}]
Use the simultaneous choices just made.
Sum over both finite families of excursions and set $\mathcal F=T'+\sum \bigl(\gamma\chi A_\pm+4c^2g(\xi)gL\bigr)$.
Every correction has bounded support.
The remaining terms are integrable by Equations~\eqref{eqn:g-id} and~\eqref{eqn:primitives}, boundedness of the densities and $2g\le q_a+q_b$.
The integral of $T'$ vanishes by its primitive's limits at infinity.
Hence $\int\mathcal F\ge0$.
Using Equations~\eqref{eqn:ws} and~\eqref{eqn:derivativeA} we obtain almost everywhere
\begin{equation}\label{eqn:slope-cancellation}
 gwh'+T'+\sum\gamma\chi A_\pm
    =gwh'+wT'-sET
 =4q_aq_bw-E(gw+sT)
 \le4q_aq_bw .
\end{equation}
The nonnegativity of the subtracted term follows from $E\ge0$, $|T|\le2g$ and $2|s|\le w$.
Keeping the signed sum until this step controls overlaps between excursions.

For any $t\ge0$ and any $\xi,z\in\R$, the arithmetic and geometric means give $2t c^2g(\xi)g(z) \le t^2 q_a(z)q_b(\xi)+q_b(z)q_a(\xi)$ because $q_aq_b=c^2g^2$ at both points.
For each excursion take $\xi$ to be its distinguished extremum, multiply by $4L\ge0$ and sum.
For the direct term take $\xi=z$ and multiply by $4w$.
Together the inequalities yield $2t(gwh'+\mathcal F) \le t^2 q_a\mathcal R_b+q_b\mathcal R_a$.
With $\int\mathcal F\ge0$, Equation~\eqref{eqn:fitderiv}, Equation~\eqref{eqn:weak-W}, and Equation~\eqref{eqn:boundsCD} give $2t W_{ij}\le t^2 C+D$ for all $t\ge0$.
Since $W_{ij}\ge0$, taking $t=W_{ij}/C$ proves Equation~\eqref{eqn:weakcross} for $C>0$.
If $C=0$, taking arbitrarily large $t$ forces $W_{ij}=0$.
\end{proof}

The proof of Theorem~\ref{thm:weakcross} rests on Lemma~\ref{lem:endpoint} to certify that every upper or reflected lower excursion makes a nonnegative net contribution after pairing the two cross responses.
On an excursion $[x,y]$ below a local maximum $M=h(x)=h(y)$, the boundary difference $J(y)-J(x)$ together with the baseline integral $8c^2g(x)\int_x^y g$ can turn negative only when additional coordinates cluster near $[x,y]$ and pull the raw profile sharply downward.
That same clustering forces $h(v)$ well below $M$ at an interior point $v\in[x,y]$, so the depth-weighted response term $2c^2g(x)(M-h(v))\int_x^v g$ compensates the boundary deficit with constants independent of the total number of positions $N$.

\subsection{The scalar inequality on one excursion}\label{subsec:scalar}

We prove Lemma~\ref{lem:endpoint}.
Let $x<y$, let $x$ be a local maximum of $h$, and assume $h(x)=h(y)=M$ and $h\le M$ on $[x,y]$.
We may have further contacts with $M$ inside the interval.
The two selected indices $i,j$ are distinct, but their locations $a=r_i$ and $b=r_j$ may agree.
We retain $c,g,J$ from the lemma.
Our goal is to find $v\in[x,y]$ with
\begin{equation}\label{eqn:sc-goal}
 J(y)-J(x)+8c^2g(x)\int_x^y g
   +2c^2g(x)\bigl(M-h(v)\bigr)\int_x^v g\ge0 .
\end{equation}
Only the last term uses the depth of the excursion.
We first bound the possible deficit in the other terms using only the two endpoints.
We then find a witness point deep enough to cover that deficit.
The number of other positions will enter only through sums of positive weights.

\subsubsection{Reducing the deficit to two scalar variables}

Use the logistic coordinate centered halfway between the selected positions.
Write $m_0=(a+b)/2$, $p(z)=\ell_{m_0}(z)$, $u=p(x)$, $s=1-p(y)$, $\delta=c-1$, $\rho=1-c^{-2}$.
In particular $u,s>0$ and $u+s<1$.
For $0<t<1$ put
\begin{equation}\label{eqn:scaled-variables}
 A(t)=t(1-t),\qquad B_\delta(t)=1+2\delta A(t),\qquad
 L(t)=\frac{t+\delta A(t)}{B_\delta(t)},\qquad
 R(t)=\frac{cA(t)}{B_\delta(t)} .
\end{equation}
At $t=p(z)$ we have
\begin{equation}\label{eqn:sc-axis}
 \begin{aligned}
 L(t)&=\tfrac12(\ell_a(z)+\ell_b(z)),&
 R(t)&=2c^2g(z),\\
 \tfrac14(\ell_a(z)-\ell_b(z))^2&=\rho R(t)^2,&
 A(L(t))&=R(t)-\rho R(t)^2 .
 \end{aligned}
\end{equation}
Indeed with $U=e^{(m_0-z)/2}$ and $V=e^{(b-a)/4}$ the three logistic values are $V/(V+U)$, $1/(1+UV)$ and $1/(1+U)$.
These formulas also show that $L$ is increasing, $L(1-t)=1-L(t)$ and $R(1-t)=R(t)$.
Moreover $L(t)-t=\delta A(t)(1-2t)/B_\delta(t)$.

Set $X=R(u)$, $Y=R(s)$ and define
\begin{equation}\label{eqn:area-variables}
 \mathcal M=\int_x^y R(p(z))^2\,\dd z,\qquad
 D_0(u,s)=(1-u-s)\left(A(u)+A(s)+\frac{(1-u-s)^2}{3}\right).
\end{equation}
The identities and bounds we need are
\begin{align}
 c^2\int_x^y g&=1-L(s)-L(u)+\rho\mathcal M,
 &c^2\int_x^v g&\ge p(v)-u\quad(x\le v\le y),\label{eqn:sc-mass}\\
 \mathcal M&\ge D_0(u,s),
 &\mathcal M&\ge X^2-Y^2 .\label{eqn:sc-area}
\end{align}
For the equality use $c^2g=(q_a+q_b)/2+\rho R(p)^2$, by Equation~\eqref{eqn:sc-axis}.
Since $A\le1/4$, we have $R\ge A$ and $c^2g\ge p'=A(p)/2$.
Also $A(p)^2$ has antiderivative $p^2-2p^3/3$ in $z$.
Its endpoint difference is $D_0(u,s)$.
For the last bound use $(-R(p)^2)'=R(p)^2(\ell_a+\ell_b-1)\le R(p)^2$.

Define the normalized deficit $C$ and an auxiliary factor $B_*$ by
\begin{equation}\label{eqn:scaled-deficit}
 B_*=X-L(s)^2-\frac{\rho}{3}(2X+Y)^2,\qquad
 C=\frac{Y-X}{X}B_*-\rho\mathcal M .
\end{equation}
Substitution of Equations~\eqref{eqn:sc-axis} and~\eqref{eqn:sc-mass} gives
\begin{equation}\label{eqn:cost-identity}
 \begin{aligned}
 \frac{J(x)-J(y)}{8g(x)}-c^2\int_x^y g
 &=(1-L(u))^2+\frac{\rho X^2}{3}
  -\frac YX\left(L(s)^2+\frac{\rho Y^2}{3}\right)
  \\
 &\quad-1+L(s)+L(u)-\rho\mathcal M=C .
 \end{aligned}
\end{equation}
The last equality follows by expanding the two identities for $A(L)$.
If $C\le0$, take $v=x$.
Henceforth suppose $C>0$.

\paragraph*{Consequences of a positive deficit.}
We first show $Y>X$.
If $Y\le X$, then $s\le u$ because $A(s)-A(u)=(s-u)(1-u-s)$ and $R$ increases as a function of $A$.
Thus $L(s)\le L(u)<1-L(s)$, so $L(s)^2\le A(L(u))$.
Consequently $B_*+\rho X(X+Y)=A(L(u))-L(s)^2+\tfrac{\rho}{3}(X-Y)(2X+Y)\ge0$.
Multiplying by $(Y-X)/X\le0$ gives $C\le\rho(X^2-Y^2-\mathcal M)\le0$, a contradiction.
It follows that $u<s$ and $B_*>0$.
Since $2X+Y\ge3X$, we get $L(s)^2<A(L(u))\le1/4$, hence $s<1/2$.

We next bound the separation of the selected positions.
Put $\theta=L(s)$, $A_1=A(L(u))$ and $A_2=A(\theta)$.
Then
\begin{align}
 \frac{Y-X}{X}B_*
 &\le \frac{(A_1-\theta^2)(A_2-A_1)}{A_1}
 \le \frac{\theta(1-2\theta)^2}{1+4A_2}
 \le \frac{D_0(\theta,\theta)}5
 \le \frac{\mathcal M}{5} .\label{eqn:sc-coarse}
\end{align}
For the first inequality the difference times $XA_1$ is $\rho X(Y-X)\left[(1-\rho X)\frac{X^2+XY+Y^2}{3}+Y\theta^2\right]\ge0$, since $1-\rho X=A_1/X$.
For the second, the difference times $A_1(1+4A_2)$ is $(A_1-2\theta A_2)^2+A_2(\theta-2A_1)^2$.
The third reduces to $(1+4A_2)(1+2A_2)-15\theta(1-2\theta) =24(\theta-3/16)^2+5/32+8A_2^2\ge0$.
The last follows from $u<s\le\theta<1/2$ and Equation~\eqref{eqn:sc-area}, since $D_0(u,s)=\int_u^{1-s}2A(t)\,\dd t$ and $[\theta,1-\theta]\subset[u,1-s]$.
Now $C>0$ implies $\rho<1/5$.
Therefore $0\le\delta\le1/8$, and $\rho=\delta(2+\delta)/(1+\delta)^2\ge5\delta/3$ on this range.

For the sharper estimate define
\begin{equation}\label{eqn:sc-target}
 \tau(u,s)=\frac{(A(u)-s^2)(A(s)-A(u))}{A(u)},\qquad
 \kappa(u,s)=\tfrac53D_0(u,s)-(A(s)-A(u)).
\end{equation}
Use $\frac{Y-X}{X}=\frac{A(s)-A(u)}{A(u)B_\delta(s)}$, $0<B_*\le(1+\delta)A(u)-s^2$, and Equation~\eqref{eqn:sc-area} to obtain
\begin{equation}\label{eqn:sc-cost}
 0<C\le \tau(u,s)-\delta\kappa(u,s).
\end{equation}
Here $\kappa>0$ because the parenthesis in $D_0$ is $(1+u(1-2u)+s(1-2s)+2us)/3>1/3$ while $s-u<1/2<5/9$.
In particular $\tau>0$ and $s^2<A(u)$.

\subsubsection{Depth and the other positions}

Let $I$ index the positions other than $i,j$.
For $k\in I$ set $v_k=\ell_{r_k}(x)$ and $W_k=A(v_k)$.
For $l>0$ and $u<t<1$ put
\begin{equation}\label{eqn:test-functions}
 \begin{aligned}
 \mathcal X(l)&=\sum_{k\in I}\frac{W_k}{v_k+l},&
 k_u(t)&=\frac{u(1-t)}{t-u},\\
 F_\delta(t)&=\tfrac12\ln\frac{t}{1-t}+\frac{1-2t}{B_\delta(t)},&
 D(t)&=\mathcal X(k_u(t))-F_\delta(t)+F_\delta(u).
 \end{aligned}
\end{equation}
For $z>x$, $k_u(p(z))=1/(e^{(z-x)/2}-1)$, so the summand in $\mathcal X$ equals $\ell_{r_k}(z)-\ell_{r_k}(x)$.
By Equation~\eqref{eqn:sc-axis}, $F_\delta(p(z))=(z-m_0)/4+1-\ell_a(z)-\ell_b(z)$.
Therefore
\begin{equation}\label{eqn:sc-depth}
 D(p(z))=\frac{M-h(z)}4\quad (z>x),\qquad
 D(t)\ge0\quad (u<t\le1-s),\qquad D(1-s)=0 .
\end{equation}
The conditions $h'(x)=0$ and $h''(x)\le0$ give $\sum_k A(\ell_{r_k}(x))=1/2$ and $\sum_k A(\ell_{r_k}(x))\ell_{r_k}(x)\le1/4$, with both sums over \emph{all} positions.
Subtract the selected pair using Equation~\eqref{eqn:sc-axis}.
We obtain the mass and first moment bounds
\begin{align}
 P:=\sum_{k\in I} W_k
   &=\tfrac12-\frac{2A(u)[1+\delta(1-2A(u))]}{B_\delta(u)^2},
   \label{eqn:sc-P}\\
 \sum_{k\in I} W_kv_k
   &\le Q:=\tfrac14-2\left[L(u)^2(1-L(u))+
             (1-3L(u))\rho X^2\right]. \label{eqn:sc-Q}
\end{align}

It remains to find $u<t\le1-s$ such that
\begin{equation}\label{eqn:sc-test}
  (t-u)D(t)\ge\tau(u,s)-\delta\kappa(u,s).
\end{equation}
Indeed the unique $v\in(x,y]$ with $p(v)=t$ then satisfies $2c^2g(x)\bigl(M-h(v)\bigr)\int_x^v g \ge 8g(x)(t-u)D(t)\ge 8g(x)C$ by Equation~\eqref{eqn:sc-mass}, Equation~\eqref{eqn:sc-cost}, and Equation~\eqref{eqn:sc-depth}.
This proves Equation~\eqref{eqn:sc-goal} once we establish Equation~\eqref{eqn:sc-test}.
We split the proof according to the left coordinate $u$.
All terminating decimals below denote exact rational numbers.

\paragraph*{A bound for the first two ranges.}
For $u\le.07$ we have $s<.26$, since $s^2<A(u)\le A(.07)$.
Expanding Equation~\eqref{eqn:sc-target} gives $\frac{\kappa(u,s)}{1-u-s} =\frac{5+14u-4s-10(u^2-us+s^2)}9\ge .36+u$.
The inequality follows by dropping $10us$, using $s\le.26$ and $u^2\le.07u$.
Thus $\kappa\ge(.74-u)(.36+u)\ge1/4$.

\subsubsection{Small left coordinate}

Suppose $0<u\le3/2000$.
Then $s<1/25$ and $\tau\le s(1-s^2/A(u))\le s-2000s^3/3\le1/60$.
The last cubic has its maximum on the positive axis at $1/\sqrt{2000}$.
All five points in the linear functional $\mathcal L(f)=-4f(1/33)+85f(1/9)-357f(1/3)+340f(2/3)-64f(8/9)$ lie in $(u,1-s]$.
The coefficients sum to zero.
For $l>0$, summing the fractions gives
\begin{equation}\label{eqn:positive-functional}
 \mathcal L\left(t\mapsto\frac{t}{t+(1-t)l}\right)
 =\frac{1445850\,l^3}{(1+32l)(1+8l)(1+2l)(2+l)(8+l)}>0.
\end{equation}
Each term $W_k/(v_k+k_u(t))$ is of this form minus $v_k$, with $l=u(1-v_k)/((1-u)v_k)$.
Thus $\mathcal L(\mathcal X\circ k_u)\ge0$.

Put $d(t)=2A(t)(2t-1)$.
We have $F_\delta(t)=F_0(t)+\delta d(t)/B_\delta(t)$ and $|d|\le1/4$ at all five points.
Their odds are powers of two with exponents $-5,-3,-1,1,3$, respectively.
Hence $\mathcal L(F_\delta)\le135\ln2-11900/99+850\delta/4 \le-25+220\delta$, where $\ln2<.7$ follows by truncating the series of $e^{.7}$ after the fourth power.
By Equation~\eqref{eqn:sc-depth},
\begin{equation}\label{eqn:five-point-bound}
 25-220\delta\le\mathcal L(D)
       \le85D(1/9)+340D(2/3)
       \le1300\max_{t\in\{1/9,2/3\}}(t-u)D(t).
\end{equation}
For the last step use $85/(1/9-u)+340/(2/3-u)\le1300$.
Since $(25-220\delta)/1300\ge1/60-\delta/4$, one of these two points satisfies Equation~\eqref{eqn:sc-test}.

\subsubsection{Two depth tests and one sign check}
We now use the geometry of the remaining positions only through the positive sum $\mathcal X$.
In the middle range we probe it between two points of known nonnegative depth.
In the last range its first two moments suffice.
Both tests reduce to signs of bivariate polynomials over $\mathbb Q$.

\paragraph*{Certifying polynomial signs.}
Let $f\in\mathbb Q[w_1,w_2]$ be a polynomial obtained after cancelling common factors.
On a closed rectangle $[l_1,r_1]\times[l_2,r_2]$ with $l_1<r_1$ and $l_2<r_2$, if $f$ is nonzero of coordinate degrees $(n_1,n_2)$, replace $w_1^i$ by $(l_1+r_1z_1)^i(1+z_1)^{n_1-i}$ and $w_2^j$ by $(l_2+r_2z_2)^j(1+z_2)^{n_2-j}$ and expand in $z_1,z_2$.
Strictly positive coefficients certify $f>0$ on the entire closed rectangle.
On $[l_1,r_1)\times[l_2,r_2)$ this follows from the substitution $z_m=(w_m-l_m)/(r_m-w_m)\ge0$, while positivity on the right and top boundaries $w_1=r_1$ or $w_2=r_2$ follows from the leading terms in $z_1^{n_1}$, $z_2^{n_2}$ and $z_1^{n_1}z_2^{n_2}$.
Nonpositive coefficients (or $f=0$) likewise certify $f\le0$ on the closed rectangle.
If a sign is undecided, bisect both intervals and test the four children recursively.
Where a domain condition $q>0$ is specified, discard a subrectangle once $q\le0$ is certified on it.
A successful check of maximum subdivision depth $k$ partitions the initial rectangle into dyadic leaves of depth at most $k$, on each of which either $q\le0$ holds everywhere or $f>0$ holds everywhere, thereby proving $f>0$ at every point of the rectangle satisfying $q>0$.

The script \texttt{check\_excursion.py} in Ref.~\cite{quair2026lean} implements this test in SymPy using exact rational arithmetic.
In addition to the bivariate sign certifications reported with their maximum subdivision depths below, it verifies the five-point rational functional identities and rational constants of the small-$u$ range, checks that the eleven windows below tile $.0015\le u\le.07$ and cover $0\le s<\sqrt{A(u)}$ with $0<u<\xi<\eta<\zeta<1$, constructs the rational $\arctanh$ enclosures for $F_0$, checks the square completion and the rational majorant identities symbolically, and verifies $\mathcal R(.3)<.01$ in the large-$u$ range.

\paragraph*{Intermediate range, $.0015\le u\le.07$.}
Here $P\le1/2-2A(u)$ by Equation~\eqref{eqn:sc-P}, since $1-6A(u)-4\delta A(u)^2\ge0$.
Use the following rectangles, which cover $s^2<A(u)$ by inspection of their right endpoints.
For each row define $\zeta=1-s_{\max}$ and the midpoint $\mu=(u_{\min}+u_{\max})/2$.
\begin{center}\small
\begin{tabular}{ccccc}
\toprule
$u$ & $s$ & $\xi$ & $\eta$ & $\lambda$\\
\midrule
$[.0015,.006]$&$[0,.08]$&.35&.74&17\\
$[.006,.015]$&$[0,.13]$&.30&.72&15\\
$[.015,.03]$&$[0,.15]$&.25&.70&15\\
$[.015,.03]$&$[.15,.18]$&.25&.68&16\\
$[.03,.05]$&$[0,.18]$&.20&.68&20\\
$[.03,.05]$&$[.18,.22]$&.20&.64&23\\
$[.05,.07]$&$[0,.18]$&.18&.68&25\\
$[.05,.07]$&$[.18,.20]$&.18&.66&27\\
$[.05,.07]$&$[.20,.22]$&.18&.64&29\\
$[.05,.07]$&$[.22,.24]$&.18&.62&31\\
$[.05,.07]$&$[.24,.26]$&.18&.62&31\\
\bottomrule
\end{tabular}
\end{center}
For $u<\xi<\eta<\zeta\le1-s$ let $\alpha,\sigma,\nu$ be the values of $k_u$ there, in decreasing order, and $r=\lambda(\xi-u)(\eta-u)(\zeta-u)/(1-u)$.
For this choice of points, define the coefficients
\begin{equation}\label{eqn:window-coefficients}
 \begin{aligned}
 X_*&=\frac{(1-\zeta)(\eta-\xi)}{(1-\eta)(\zeta-\xi)}
          [1-\lambda u(\zeta-\eta)(\xi-u)]^2,\qquad
 Y_*=\frac{(1-\xi)(\zeta-\eta)}{(1-\eta)(\zeta-\xi)}
          [1+\lambda u(\eta-\xi)(\zeta-u)]^2,\\
 Z_*&=\lambda^2 u(\zeta-\eta)(\eta-\xi)(\xi-u)(\zeta-u)(\eta-u)/(1-\eta).
 \end{aligned}
\end{equation}
The choice is a square completion.
Clearing denominators gives
\begin{equation}\label{eqn:square-completion}
 \frac1{w+\sigma}+Z_*-\frac{X_*}{w+\nu}-\frac{Y_*}{w+\alpha}
 =\frac{w(\sigma-\nu)(\alpha-\sigma)[1-r(w+\sigma)]^2}
        {\sigma(w+\nu)(w+\sigma)(w+\alpha)}\ge0\qquad(w>0).
\end{equation}
Multiply by $W_k$ at $w=v_k$, sum and use $D(\xi),D(\zeta)\ge0$.
Then $D(\eta)\ge X_*F_\delta(\zeta)+Y_*F_\delta(\xi)-F_\delta(\eta) -(X_*+Y_*-1)F_\delta(u)-Z_*P$.
Here $X_*+Y_*\ge1$ by expansion in $\lambda$ (the constant is one and the linear coefficient is positive).
Across all eleven rows we have $u<\xi<1/2<\eta<\zeta$, so $d(u),d(\xi)<0<d(\eta),d(\zeta)$.
Since $F_\delta=F_0+\delta d/B_\delta$, we have $F_\delta(u)\le F_0(u)$, and concavity of $F_0$ on $(0,1/2)$ (where $F_0''(t)=-(1-2t)/(2A(t)^2)<0$) bounds $F_0(u)$ above by its tangent at $\mu$.
Denote rational lower and upper enclosures of $F_0(p)$ by $l_p,h_p$.
Using $1\le B_\delta\le1+A/4$ for $0\le\delta\le1/8$ gives $(\eta-u)D(\eta)\ge G-\delta H$ with
\begin{equation}\label{eqn:window-bounds}
 \begin{aligned}
 G&=(\eta-u)\left[X_*l_\zeta+Y_*l_\xi-h_\eta-(X_*+Y_*-1)
 \left(h_\mu+\left(\frac1{2A(\mu)}-2\right)(u-\mu)\right)-Z_*(1/2-2A(u))\right],\\
 H&=(\eta-u)\left[d(\eta)-X_*\frac{d(\zeta)}{1+A(\zeta)/4}-Y_*d(\xi)\right].
 \end{aligned}
\end{equation}
For the enclosures write $p/(1-p)=2^j v$ with $j\in\mathbb Z$ and $1\le v<2$, so $0\le(v-1)/(v+1)<1/3$.
In $F_0(p)=1-2p+\arctanh((v-1)/(v+1))+j\arctanh(1/3)$ keep odd powers through $23$ and add or subtract $(1+|j|)9/(8\cdot25\cdot3^{25})$ by the geometric tail $\sum_{m\ge12}z^{2m+1}/(2m+1)\le z^{25}/(25(1-z^2))$ for $0\le z\le1/3$.
On each rectangle, the sign rule in $(u,s)$ at depth at most one gives $A(u)(G-s+A(u))+s^3(1-s)>0$, $1/4-H>0$.
The first is $A(u)(G-\tau)>0$.
Since $\kappa\ge1/4$, this proves Equation~\eqref{eqn:sc-test}.

\paragraph*{Large range, $.07\le u<1/2$.}
Set $a=1-2u$, $r=(1-2s)/a$, $c=.3$, so $0<a\le.86$ and $0<r<1$.
The symbols $a,r,c,Y_0,L_0,U,V$ are local to this subsection, while $L(u)$ retains its meaning from Equation~\eqref{eqn:sc-axis}.
With $d_0=1-a^2>0$, $h_0=1-r+r^2$, $H_0=a^2h_0$ and $E=5/3-5H_0/9-a+ar$, we have $E\ge5/3-5(.86)^2/9-.86>0$ on all of $[0,.86]\times[0,1]$, and Equation~\eqref{eqn:sc-target} gives
\begin{equation}\label{eqn:rescaled-ratio}
 \kappa=a(1+r)E/4,\quad
 \tau=\frac{a^3(1-r^2)(2r-a(1+r^2))}{4d_0},\quad
 0\le\delta<\tau/\kappa=a^2 Z,\qquad
 Z=\frac{(1-r)(2r-a(1+r^2))}{d_0 E}.
\end{equation}
In particular $\kappa>0$ and, since $0<C\le\tau-\delta\kappa$, also $\tau>0$ and $Z>0$.
For $f(z)=\arctanh z-z$, $e(z)=z(1-z^2)/2$ and $0\le z\le.86$ use
\begin{equation}\label{eqn:rational-envelope}
 F_\delta((1+z)/2)=-F_\delta((1-z)/2)\le f(z)+\delta e(z),\qquad
 f(z)\le\mathcal R(z):=\frac{z^3(280-182z^2+z^4)}{21N(z)}
 \le z^3 b(z),
\end{equation}
where $N(z)=40-50z^2+13z^4=3+(1-z^2)(37-13z^2)>0$ and $b(z)=(5-2z^2)/(15(1-z^2))$ increases on $[0,1)$.
Indeed $(\mathcal R-f)'=z^8(248-298z^2-13z^4)/(7(1-z^2)N^2)\ge0$ on $[0,.86]$ and clearing $315(1-z^2)N>0$ in $z^3b(z)-\mathcal R(z)$ gives $z^7(720-531z^2)\ge0$.
Also $\mathcal R(c)<.01$.

We first locate a probe inside the excursion.
From Equation~\eqref{eqn:sc-P}, $2P=a^2+\frac{\delta d_0(1-3a^2)/2+\delta^2 d_0^3/4}{B_\delta(u)^2} \ge a^2-\delta/6$, since $d_0(3a^2-1)\le1/3$.
At $t=1-s$ the depth is zero.
Insert $\mathcal X(l)\ge P/(1+l)$ at $l=k_u(t)$ in Equation~\eqref{eqn:sc-depth}.
This gives $\frac{2Pa(1+r)}{(1+a)(1+ar)} \le f(a)+f(ar)+\delta(e(a)+e(ar))$.
Using $2P\ge a^2-\delta/6$, $f(a)+f(ar)\le a^3(1+r)b(a)h_0$, $e(a)+e(ar)=a(1+r)(1-H_0)/2$ and $\delta<a^2Z$, division by $a^3(1+r)$ forces $1\le Z/6+(1+a)(1+ar)\left[b(a)h_0+Z(1-H_0)/2\right]$.
Since $d_0E>0$ on $[0,.86]\times[0,1]$, the sign rule in $(a,r)$ after clearing $d_0E$ certifies a strictly positive gap in the opposite direction on $[0,.5]\times[0,1]$ at depth zero and on $[.5,.72]\times[0,1]$ under $c-ar>0$ at depth four.
If $ar<c$, then $s^2<A(u)$ implies $a^2<2ar-(ar)^2<.51<(.72)^2$.
Hence $a>.5$ and $ar\ge c$, so $t=(1+c)/2$ lies in $(u,1-s]$.

At this probe let $l=k_u(t)=(1-a)(1-c)/(2(a+c))$ and use $\mathcal X(l)\ge Y_0-\delta L_0$ with
\begin{equation}\label{eqn:regime-bounds}
 \begin{array}{c|cc}
 a & Y_0 & L_0\\ \hline
 [.50,.62]& a^2(a+c)/((1+a)(1+c)) &(a+c)/(6(1+a)(1+c))\\
 {[.62,.86]}& a^3(a+c)/n &a(a+c)d_0(3a^2-1)/n
\end{array}
\qquad n=2a+c-a^3>0.
\end{equation}
The first row again uses $P/(1+l)$.
For the second, Equation~\eqref{eqn:sc-Q} gives $Q\le1/4-2u^2(1-u)=a(1+a-a^2)/4$ since $u\le L(u)\le u+\delta A(u)<1/3$.
On $[.62,.86]$ we have $3a^2-1>0$, and the exact formula for $2P$ above gives $P\ge a^2/2-\delta d_0(3a^2-1)/4$.
Summing the squares $W_k[1-b_1(v_k+l)]^2/(v_k+l)$ gives $\mathcal X(l)\ge(2b_1-b_1^2l)P-b_1^2Q$.
Take $b_1=2a(a+c)/n$, so $0<b_1l=a(1-a)(1-c)/n<1$ and $0<2b_1-b_1^2l<2b_1$.
Substitution gives the second row.

Consequently $(t-u)D(t)\ge U-\delta V$ where $U=\tfrac{a+c}2(Y_0-\mathcal R(a)-.01)$ and $V=\tfrac{a+c}2(L_0+e(a)+e(c))$.
On each of the two rectangles with $0\le r\le1$ under $ar-c>0$, the sign rule with at most three subdivisions along any branch gives $U-\tau>0$ and $\kappa U-\tau V>0$ after multiplying by the strictly positive denominator factor $84d_0 N(a)(1+a)$ or $84d_0 N(a)n$, respectively.
When $ar=c$ with $a\ge.50$, we have $r=c/a\le.6<1$, so $(a,r)$ is a limit of points in the same rectangle with $ar>c$, and continuity gives $U-\tau\ge0$ and $\kappa U-\tau V\ge0$.
Since $\kappa>0$ and $\tau>0$, these two inequalities check the affine relation $U-\delta V\ge\tau-\delta\kappa$ at $\delta=0$ and $\delta=\tau/\kappa$, hence for all $0\le\delta<\tau/\kappa$.
This proves Equation~\eqref{eqn:sc-test} throughout and completes Lemma~\ref{lem:endpoint}.\hfill\qedsymbol

Completing Lemma~\ref{lem:endpoint} finishes the proof of Theorem~\ref{thm:weakcross} and establishes the cross-response product inequality for the preliminary scores $P_i$ almost everywhere on every two-coordinate plane.
Discrete circuit histories, however, evaluate the comparison on a countable lattice of log-odds configurations that includes repeated coordinates and could intersect the measure-zero exceptional set where Theorem~\ref{thm:weakcross} fails pointwise or where $P_i$ is nondifferentiable.
We now regularize the preliminary scores over $[-2/\theta,2/\theta]^N$ to obtain everywhere-differentiable functions $F_i$ and slopes $J_{ij}$ meeting all finite-step conditions of Definition~\ref{def:smooth}.

\subsection{Regularization on the interval the circuit uses}\label{subsec:smooth}
Two analytical properties let us average $P_i$ across a small cube $[0,\delta]^N$ while keeping the per-coordinate cost within $4+\theta$ on $[-2/\theta,2/\theta]^N$.
First, the normalized gap $W_{ij}$ in Equation~\eqref{eqn:weak-W} is Lipschitz in the supremum norm with a constant independent of $N$, controlling the averaging error even at coincident coordinates.
Second, on a bounded cube, adding a small common linear drift supplies the residual margin in both cross derivatives at an extra per-coordinate cost of at most $\theta$ on the target domain.
\begin{proof}[Proof of Theorem~\ref{thm:smooth}]
\emph{Uniform control of the normalized gap.} For $i\ne j$ write $W=W_{ij}$ and compare configurations at sup distance $u$, using tildes for the second.
We claim \phantomsection\label{eqn:Wlip}$|W-\widetilde W|\le 5u/2$.
Indeed Equation~\eqref{eqn:gdef} is a product of three logistic factors.
Since their log derivatives in the difference variable have magnitude at most $1/2$, $|\ln g-\ln\widetilde g|\le 2u$.
Since $|g-\widetilde g|/(g+\widetilde g)=\tanh(|\ln g-\ln\widetilde g|/2)\le u$ and $\int g\le1$ by Equation~\eqref{eqn:g-id}, we get $\int|g-\widetilde g|\le2u$.
In $W=\int gH'$ use $0\le H'\le1$ for this change.
For the other change, integration by parts gives $\left|\int \widetilde g(H'-\widetilde H')\right| \le\|H-\widetilde H\|_\infty\int|\widetilde g'| \le u/2$.
Here $H=H_{\rvec}$, the boundary term vanishes by exponential decay, and $|g'|\le g/2$ by Equation~\eqref{eqn:g-id}.
This estimate avoids a factor of $N$ from bounding $H(z)-z$.

\emph{Averaging without dividing by the gap.} Put $\delta=\theta^2/64$.
An overbar averages $\rvec+\xi$ for $\xi$ uniform in $[0,\delta]^N$.
For all $i,j$, the derivative $\partial_j\overline P_i$ is the difference of the two opposite face averages divided by $\delta$, so it lies in $[0,1]$ and is $2/\delta$-Lipschitz in the supremum norm.
For $i\ne j$, absolute continuity of $P_i$ on coordinate lines identifies $\partial_j\overline P_i$ with the average of the almost-everywhere derivative $A_{ij}$.
Thus Theorem~\ref{thm:weakcross}, Fubini and Cauchy--Schwarz give
\begin{equation}\label{eqn:cube}
 \overline W\le\overline{\sqrt{A_{ij}A_{ji}}}
 \le B:=\sqrt{\partial_j\overline P_i\,\partial_i\overline P_j}.
\end{equation}
Suppose $t=r_j-r_i\ge0$ and put $v=\xi_j-\xi_i$.
At $\rvec-t\ve_j$ the two averaged scores coincide by permutation symmetry.
Subtract their gap there using the same $\xi$.
With $W_1=W(\rvec+\xi)$ and $W_2=W(\rvec+\xi-t\ve_j)$, Equation~\eqref{eqn:gapfactor} gives $\overline P_j-\overline P_i =\E\big[(K(t+v)-K(v))W_1+K(v)(W_1-W_2)\big]$.
Now $0\le K(t+v)-K(v)\le e^{\delta/2}K(t)\le(1+\delta)K(t)$ by expanding the exponentials.
Also $|K(v)|\le2\delta$, $|W_1-W_2|\le5t/2$ and $t\le K(t)$.
Since $0\le B\le1$, $|\overline P_j-\overline P_i|\le K(t)(B+6\delta)$.

\emph{A common slope pays for the error.} Set $\sigma=\theta^2/10\ge6\delta$ and define
\begin{equation}\label{eqn:smoothed-score}
 F_i=\frac{\overline P_i-\delta+\sigma\sum_k(r_k-4/\theta)}{1+N\sigma},
 \qquad J_{ij}=\partial_jF_i .
\end{equation}
On the cube $0\le r_i-r_k+4/\theta\le8/\theta$.
Thus $0\le r_i-F_i\le4N+\delta+8N\sigma/\theta\le(4+\theta)N$.
The common term cancels from differences and adds $\sigma$ to both derivative numerators.
Since $\sqrt{(a+\sigma)(b+\sigma)}\ge\sqrt{ab}+\sigma$ for $a,b\ge0$, this proves Equation~\eqref{eqn:cross} including ties.
Monotonicity and the normalization give $0\le J_{ij}\le1$.
Swapping $i,j$ changes the argument by $|r_i-r_j|$ in the supremum norm, so the face Lipschitz bound $2/\delta=128\theta^{-2}$ gives Equation~\eqref{eqn:change}.
Integrating the same bound on one coordinate segment gives Equations~\eqref{eqn:monodrop} and~\eqref{eqn:drop}.
\end{proof}

To apply Theorem~\ref{thm:smooth} to a cell addition, we buffer both ends of the log-odds interval by a margin $L$.
Equation~\eqref{eqn:mobius} converts the continuous gap factor into the weight $g_{ij}^2$ of Equation~\eqref{eqn:dual}.
A common correction absorbs the error from taking a finite step.
We first evaluate the endpoint displacements, then verify the one-step inequalities.

\subsection{Two discrete endpoint estimates}\label{subsec:counts}
\subsubsection{From real coordinates to a query count}
Assume $X=\ln d\ge100$ and consider a feasible circuit of cost $q\le dX$.
Choose \phantomsection\label{eqn:globals}$\theta=X^{-1}$, $\epsilon_0=X^{-2}$, and $L=2^{13}X^4$.
For brevity write $e=\epsilon_0$ in the discrete estimates below, using $\exp$ for the exponential where needed.
For $N\le2X$ the constants of Theorem~\ref{thm:smooth} give
\begin{equation}\label{eqn:globalbudget}
 64D_N\le eL,\qquad X^{17}\le d,\qquad e\le1/64 .
\end{equation}
The first holds with equality since $D_N=128X^2$.
The second holds at $X=100$ by $\ln100<5$, and $X-17\ln X$ increases thereafter.
In particular $2^{13}X^7\le d$.
All real positions below and one-step extensions in Section~\ref{subsec:discrete} lie in $[-2X,2X]$.

\paragraph*{Reset endpoint.}
Apply Theorem~\ref{thm:dual} first with $V=0$.
This gives a unique integer $k\ge1$ with $q=(k-1)d+1$.
In particular $k\le X+1$.
We may now choose a comparison depending on this $k$ and apply the theorem again, with the same terminal rectangle.
On $h_k=0$ store the $N=k+1\le2X$ positions
\begin{equation}\label{eqn:resetpos}
 r_i=\ln\frac{d+L+c_i}{k+L-c_i},\quad
 V(h,i)=F_i(\rvec)+3e\sum_{\nu=0}^k r_\nu,\qquad 0\le i\le k .
\end{equation}
The denominator and numerator are both at least $L$.
The scalar term is independent of the mark and adds a small positive allowance to each one-step drop.
In Section~\ref{subsec:discrete} we check that Equation~\eqref{eqn:resetpos} extends to a comparison on \emph{all} diagrams, including rotations whose one output leaves the region.

At the seed $r_0\le\ln(L+1)-X$, and at the terminal rectangle $r_k\ge X-\ln L$.
Since $k\le1+X\le d$, the two quantities in the log ratio differ by at most $2d$ and each is at least one.
Thus $|r_i|\le2X$, and the scalar term has magnitude at most $12$.
The reset inequality in Theorem~\ref{thm:dual} and Equation~\eqref{eqn:price} imply $2X\le\ln(L+1)+\ln L+\kappa(k+1)+24$.
Using $\ln(L+1)\le\ln L+1$, $\ln L\le4\ln X+10$ and $(k+1)/X\le2$ gives
\begin{equation}\label{eqn:resetlower}
 \frac qd\ge k-1\ge\frac X2-2\ln X-14.
\end{equation}

\paragraph*{Variable environment.}
The final diagram can have many more columns.
We keep only coordinates whose contents are sufficiently close to $-d$, and provide a common value for the others.
Here $n$ denotes a column cutoff, local to this argument and Section~\ref{subsec:discrete}.
Set
\begin{equation}\label{eqn:cap}
 M=d/X,\quad R=d/X^3,\quad n=\left\lceil\frac{q+d}{d-M}\right\rceil,
 \quad N=n+1,\quad \pi(i)=\min(i,n).
\end{equation}
Then $n\le q/d+5$, so $N\le2X$.
Indeed division by $1-1/X$ adds at most $(X+1)/(X-1)$ to $q/d+1$.
For $t\le q$ and $i\ge n$, $i h_i\le |h|=d-1+t<q+d\le i(d-M)$.
Such positions have $d+c_i>M$.
Define
\begin{align}
 X_i&=d+L+c_i,\quad Y_i=\min(X_i,M),\quad
 r_i=\ln\frac{Y_i}{1+Y_i/R},\label{eqn:freer}\\
 V(h,i)&=F_{\pi(i)}(\rvec)+16e
     \left(\sum_{\nu=0}^n r_\nu-X\frac{|h|}{d}\right),\label{eqn:freeV}
\end{align}
where only the first $N$ coordinates are stored.
In particular column $n$ is permanently clipped.
On the actual levels, $|h|$ can be evaluated by summing through column $q+1$.
The time term pays for moves at the clipping boundary.
We prove the comparison in Section~\ref{subsec:discrete}.

The endpoint argument uses a finite difference in the dimension.
Keep $h$ and a final zero column $w$ fixed and apply Equation~\eqref{eqn:prob} in dimensions $d,d+1$.
Write the two laws as $p_i^{(d)},p_i^{(d+1)}$.
Their normalizations follow from Equation~\eqref{eqn:trace-law}, which needs only nonincreasing heights bounded by the dimension and a final zero.
For a terminal parent we may take $w=q+1$ and sum over all $0\le i\le w$ in both dimensions, even though the legal indices can change.
Let $B_i$ be the product in Equation~\eqref{eqn:prob} divided by $w+1-c_i$.
Then $B_i\ge0$ and, for $X_i$ in Equation~\eqref{eqn:freer}, $(d+1)p_i^{(d+1)}-d p_i^{(d)} =B_i\ge\frac{d+c_i}{d+c_i+L}B_i =\frac{d\,p_i^{(d)}}{X_i}$.
This also handles $d+c_i=0$ without division by that factor.
Summing and using $(\ln(R/X_i))_+\le R/X_i$ gives
\begin{equation}\label{eqn:terminalcap}
 \sum_i\frac{p_i(h)}{X_i}\le\frac1d,\qquad
 \sum_i p_i(h)\min(\ln X_i,\ln R)\ge\ln R-R/d .
\end{equation}

We have $L\le R\le M$ by Equation~\eqref{eqn:globalbudget}.
Thus $0\le r_i\le X$ and $r_i\ge\min(\ln X_i,\ln R)-1$, since the argument of the logarithm lies between $\min(Y_i,R)/2$ and $R$.
At the seed $r_0\le\ln L+1$.
The positive contribution to the correction in Equation~\eqref{eqn:freeV} is at most $16eNX\le32$.
The negative contribution in magnitude is at most $16eX(1+X)\le17$ at any terminal parent.
Consequently $V(\seed,0)\le\ln L+33$, $V(h,i)\ge\min(\ln X_i,\ln R)-\kappa N-18$.
Apply the second part of Theorem~\ref{thm:dual}, Equation~\eqref{eqn:terminalcap} and $N\le q/d+6$.
We get $X\le \kappa\,q/d+\ln L+3\ln X+6\kappa+52$.
Since $\ln L\le4\ln X+10$, $q/(dX)\le1$ and $6/X\le1$, this gives
\begin{equation}\label{eqn:freelower}
 \frac qd\ge \frac X4-\frac74\ln X-22.
\end{equation}
If $q>dX$, both lower estimates hold immediately in their respective models.
With Theorem~\ref{thm:smooth} already proved, establishing Equations~\eqref{eqn:resetlower} and~\eqref{eqn:freelower} reduces to checking the one-step discrete comparison inequalities for the unclipped and clipped coordinates.

\subsection{Transferring the comparison to integer steps}\label{subsec:discrete}
We now verify that the reset score extended from Equation~\eqref{eqn:resetpos} and the clipped variable-environment score in Equation~\eqref{eqn:freeV} define valid comparisons through time $q$.
Throughout this verification $e=X^{-2}$ and $L=2^{13}X^4$.
We use only Definition~\ref{def:smooth}, the parameter bounds in Equation~\eqref{eqn:globalbudget}, and the coordinate range estimates established above to check the required one-step real inequalities.

\subsubsection{A sufficient margin in the two-position test}
Use $x,y,u,v$ from Equation~\eqref{eqn:dual}, $g\ge1$ and put $p=x-u$, $s=y-v$.
Suppose $A,B\ge0$, $U,Z>0$, $\lambda>0$ and
\begin{align}
 (y-x)^2&\le g^2AB,\label{eqn:realpair}\\
 A+2\lambda U\le p&\le2U,\qquad B+2\lambda Z\le s\le2Z,\label{eqn:margins}\\
 \max(U,Z)&\le(1+\lambda g)\min(U,Z),\qquad |p-s|\le2g\lambda\max(U,Z).\label{eqn:changes}
\end{align}
Then the trace condition is immediate.
If the larger of $U,Z$ is at most twice the smaller, Equation~\eqref{eqn:changes} gives $|p-s|\le4g\lambda\min(U,Z)$.
Otherwise $\max(U,Z)\le2\lambda g\min(U,Z)$ and the same conclusion follows from $0\le p,s\le2\max(U,Z)$.
Thus $(p-s)^2\le4g^2(2\lambda)^2 UZ\le4g^2(p-A)(s-B)$.
Multiplying by Equation~\eqref{eqn:realpair} and taking the arithmetic mean of the two cross terms yields $(y-x)(p-s)\le g^2\bigl[A(s-B)+B(p-A)\bigr]$.
Adding Equation~\eqref{eqn:realpair} and using $(p-A)(s-B)\ge0$ gives $(x-y)(u-v)=(y-x)((y-x)+(p-s)) \le g^2\bigl(ps-(p-A)(s-B)\bigr)\le g^2ps$.

For a horizontal move from a legal mark $i$, put $j=i+1$ and assume $h_j=h_i$, so $g=1$.
In the reset region we use the following argument only for $i<k$.
Evaluate the two auxiliary values $y=V(h,j)$ and $u=V(h+j,i)$ by the coordinate formulas even though $j$ is not yet legal and $h+j$ is not a diagram.
Only $x=V(h,i)$ and $v=V(h+i,j)$ are needed for the actual move.
The formal increment is allowed in the estimates below since $h_j=h_i<d$.
At $g=1$ the algebraic conditions in Equation~\eqref{eqn:dual} are $u+v\le x+y$ and $(x-v)(y-u)\ge0$.
If $v>x$, the first forces $u<y$, contradicting the second.
Thus $v\le x$.

\subsubsection{Log odds on the reset region}
First work with Equation~\eqref{eqn:resetpos} on $h_k=0$, and use its formula for one more increment whenever needed.
For $i\le k$ set $l_i=d+L+c_i$, $b_i=k+L-c_i$, $w_i=1/l_i+1/b_i$.
We have $0<w_i\le2/L$.
For $i<j\le k$ write $g=c_j-c_i\ge1$.
As $l_j=l_i+g$, $b_i=b_j+g$, Equation~\eqref{eqn:mobius} gives
\begin{equation}\label{eqn:weight-comparison}
 K(r_j-r_i)^2=g^2w_iw_j,\qquad
 |r_j-r_i|\le2g/L,\qquad
 \frac{\max(w_i,w_j)}{\min(w_i,w_j)}
      \le1+g/L\le1+eg/4 .
\end{equation}
For the middle bound apply $\ln(1+v)\le v$ to both $\ln(l_j/l_i)$ and $\ln(b_i/b_j)$.
For the ratio compare the two reciprocal terms separately in each direction.

When column $j$ grows put $\delta_j=r_j(h)-r_j(h+j)$.
The logarithmic differences in $\delta_j=\ln\frac{l_j}{l_j-1}+\ln\frac{b_j+1}{b_j}$ lie between the reciprocals at their two endpoints.
Hence $\delta_j\ge0$ and $|\delta_j-w_j|\le2w_j/L$.
Write $a=J_{ij}(\rvec)$, $b=J_{ji}(\rvec)$.
By Equation~\eqref{eqn:drop}, $\left|p-(a+3e)w_j\right| \le D_N\delta_j^2+(a+3e)|\delta_j-w_j| \le (8D_N+4)w_j/L \le ew_j/4$.
Here $\delta_j\le2w_j\le4/L$, $D_N\ge1$ and $64D_N\le eL$.
The same estimate holds for $s$ with $b,w_i$.
These bounds include the nonnegative drop when $i=j$, giving the vertical test.
For $i<j$, Equation~\eqref{eqn:change} gives $|a-b|\le2D_Ng/L\le eg/4$.
Consequently $|p-s|\le \frac e4(w_i+w_j)+\frac{eg}{4}w_j+ (b+3e)|w_i-w_j|\le2eg\max(w_i,w_j)$.
The scalar correction cancels in $y-x$.
Thus Equation~\eqref{eqn:cross} and the bounds just proved yield Equation~\eqref{eqn:realpair}--Equation~\eqref{eqn:changes} with $A=aw_j$, $B=bw_i$, $U=w_j$, $Z=w_i$ and $\lambda=e$.

\paragraph*{Extension past the last column.}
At a parent with $h_k=0$ every legal mark is at most $k$.
In the pair test with $j=k$, the value $u$ after adding at $k$ has just been tested by the formula on the one-step extension.
Choose a common number $b_*$ no greater than any of the formula values on the original region or its legal one-step extension at marks through $k$.
Such a number exists since $h_{k+1}=0$ there and all heights are bounded.
Use the constant $b_*$ on every parent with $h_k>0$.
When $j=k$ in a legal pair, replacing $u$ by $b_*$ adds $R_g^T\diag(u-b_*,0)R_g\succeq0$ to the matrix preceding Theorem~\ref{thm:dual}.
A vertical or horizontal move consuming $k$ has output value $b_*$, at most its input value.
In particular a horizontal exit can leave the mark $k+1$ without evaluating a coordinate formula at that index.
Once $h_k>0$ it stays positive and all further tests are equalities.
This proves comparison on the unrestricted set of parents.

\subsubsection{Clipped positions for the variable environment}
Now use Equation~\eqref{eqn:cap}, Equation~\eqref{eqn:freer}, and Equation~\eqref{eqn:freeV} and put $\phi(y)=\ln\frac{y}{1+y/R}$, $w_i=\frac R{Y_i(R+Y_i)}$.
Then $0<w_i\le1/L$.
For $i<j$ the difference $Y_j-Y_i$ is between $0$ and $g=c_j-c_i$.
Direct subtraction gives
\begin{equation}\label{eqn:capped-weights}
 \begin{aligned}
 K(r_j-r_i)^2&=(Y_j-Y_i)^2 w_iw_j\le g^2 w_iw_j,\\
 |r_j-r_i|&\le g/L,\qquad
 \frac{w_i}{w_j}-1=\frac{(Y_j-Y_i)(R+Y_i+Y_j)}{Y_i(R+Y_i)}
                   \le eg .
 \end{aligned}
\end{equation}
For the last inequality use $1+2M/R=1+2X^2\le eL$.
For an increment in column $j$, set $x'=\min(X_j-1,M)$ and $y'=Y_j$.
Thus $L\le x'\le y'\le x'+1$.
Applying the elementary log inequality to the ratio in $\phi(y')-\phi(x')$ and its reciprocal gives $(y'-x')\frac{R}{y'(R+y')}\le \delta_j=\phi(y')-\phi(x')\le (y'-x')\frac{R}{x'(R+y')}$.
The upper bound is at most $(1+e)w_j$.
If $X_j\le M$ the lower bound equals $w_j$.
Otherwise $w_j=R/[M(R+M)]\le R/M^2=eX/d$.
In either case
\begin{equation}\label{eqn:stepfree}
 0\le\delta_j\le 2/L,\qquad |\delta_j-w_j|\le e(w_j+X/d).
\end{equation}

If $j\ge n$, the original parent satisfies $d+c_j>M$, whence $X_j-1>M+L-1\ge M$.
Thus $\delta_j=0$ even for a formal increment.
If $j>n$, the stored coordinate $n$ does not move either.
For $j<n$ only coordinate $j$ can change.
In every case the stored vector changes by $-\delta_j\ve_{\pi(j)}$, and its coordinate sum drops by $\delta_j$.
This remains true when $\pi(i)=\pi(j)$.
At a level $t<q$ every legal index is at most $t+1$, and the auxiliary horizontal index is at most $t+2\le q+1$.
Thus $\sum_{\nu=0}^{q+1}h_\nu$ increases by one in every increment used here, even if the resulting array is unsorted.
With $a=J_{\pi(i),\pi(j)}(\rvec)$, $b=J_{\pi(j),\pi(i)}(\rvec)$, put $U=w_j+X/d$, $Z=w_i+X/d$.
We have $p=a\delta_j+16e(\delta_j+X/d)+E$, $|E|\le D_N\delta_j^2\le eU$ by Equations~\eqref{eqn:drop} and~\eqref{eqn:stepfree}.
Indeed $\delta_j\le w_j+eU\le2U$ and $\delta_j\le2/L$, so $D_N\delta_j^2\le(4D_N/L)U\le eU$.
Also $a+16e\le2$, hence replacing $\delta_j$ by $w_j$ in the linear part costs at most $2eU$.
Thus $aw_j+13eU\le p\le aw_j+19eU\le2U$ and $bw_i+13eZ\le s\le bw_i+19eZ\le2Z$.
The first bound also proves the vertical test when $i=j$.
For $i<j$, $|a-b|\le D_Ng/L\le eg$ by Equation~\eqref{eqn:change}.
To bound $p-s$ use $p-s\le (a-b)w_j+(b+13e)(w_j-w_i)+6eU \le12eg\max(U,Z)$.
Interchange roles for $s-p$.
Adding $X/d$ to both weights can only decrease the ratio of the larger to the smaller.
Finally $r_i=r_{\pi(i)}$ and the scalar correction is common to both marks.
This gives Equation~\eqref{eqn:realpair}--Equation~\eqref{eqn:changes} with $A=aw_j$, $B=bw_i$ and $\lambda=6e$.

\subsection{Proof of the leading costs}\label{subsec:conclusion}
\begin{proof}[Proof of Theorem~\ref{thm:main}]
By Corollary~\ref{cor:reset}, the feasible query counts in either model form a nonempty set of nonnegative integers for every $d\ge2$, so both minima $\Qcl(d)$ and $\Qenv(d)$ exist.
Recall $X=\ln d$ and $n=\lfloor X^{1/3}\rfloor$ from Section~\ref{subsec:estimates} in Appendix~\ref{appendix:model}.
For $n\ge10^6$, the explicit constructions of Corollary~\ref{cor:reset} and Proposition~\ref{prop:env} in Appendix~\ref{appendix:construction} give the upper bounds in Equations~\eqref{eqn:rate-cl} and~\eqref{eqn:rate-env}.
For $X\ge100$, the smooth comparison of Theorem~\ref{thm:smooth} and its discrete transfer in Equations~\eqref{eqn:resetlower} and~\eqref{eqn:freelower} give the lower bounds in Equations~\eqref{eqn:rate-cl} and~\eqref{eqn:rate-env} for every feasible query count, and hence for $\Qcl(d)$ and $\Qenv(d)$.

Since $n/X\to0$ and $(\ln X)/X\to0$ as $d\to\infty$, dividing Equations~\eqref{eqn:rate-cl} and~\eqref{eqn:rate-env} by $X$ proves both limits in Equation~\eqref{eqn:limits}.
Because both limits are positive, the ratio $\Qcl(d)/\Qenv(d)$ tends to two.
Finally, the phase reduction in Appendix~\ref{appendix:model} shows that restricting the unknown unitary to $\SU(d)$ leaves both minima unchanged for every $d\ge2$.
\end{proof}

\subsection{Formalization scope}\label{subsec:formal}
The Lean~4 development~\cite{quair2026lean} exports \texttt{Transpose.Paper.theorem1} via \texttt{import Results}.
It proves attainment of both minima on $\UU(d)$ and $\SU(d)$ for every $d\ge2$, their leading constants and their ratio limit.
It also establishes all four estimates in Equations~\eqref{eqn:rate-cl} and~\eqref{eqn:rate-env}, including the lower bounds for $X\ge100$, the cube comparison with $D_N=128/\theta^2$ and the scalar inequality with rational constants.
The formal proof derives the comparison test directly from circuits.
Proposition~\ref{prop:exactflow} in full and the independent results below are outside its scope.
\section{Matching and erasing the workspace record}\label{appendix:records}

Two operations on the record $\ket{e(U)}$ of Equation~\eqref{eqn:output} have different costs.
Matching it between two arms preserves interference without extra queries.
Erasing it after releasing the output can require additional calls, whose minimum we determine from the width of the terminal diagrams.

\subsection{Coherent direction control with a shared record}
A control qubit selects $U\in\UU(d)$ on $\ket{0}$ and $U^T$ on $\ket{1}$ to realize $U\oplus U^T=\ketbra{0}{0}\otimes U+\ketbra{1}{1}\otimes U^T$.
This unitary quantum time flip~\cite{chiribella2022quantum} has been probed optically with physical bidirectional access~\cite{stromberg2024experimental}.
Here every slot queries $U$ alone in fixed causal order without controlled calls.

\begin{figure}[t]
\centering
\includegraphics{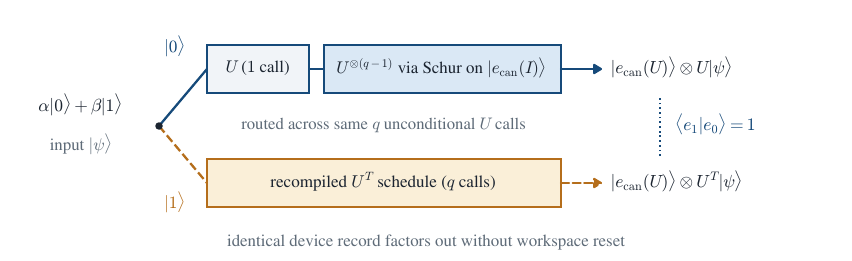}
\caption{Coherent direction control $U\oplus U^T$ at cost $q=\Qenv(d)$ via selector-controlled swaps across $q$ unconditional calls to $U$.
Branch $\ket{1}$ outputs $\ket{e_{\mathrm{can}}(U)}\otimes U^T\ket{\psi}$, and branch $\ket{0}$ applies $U$ to $\ket{\psi}$ while encoding the first matrix index of each sector of $\ket{e_{\mathrm{can}}(I)}$ into $q-1$ parallel calls so $\braket{e_1}{e_0}=1$ without reset.}
\label{fig:records}
\end{figure}

Implementing $I\oplus U$ is impossible in this model because $U\mapsto e^{\iu\varphi}U$ shifts the relative branch phase whereas $q$ unconditional calls scale the global state by $e^{\iu q\varphi}$~\cite{araujo2014quantum}.
In $U\oplus U^T$ both branches gain $e^{\iu\varphi}$.
Tracing out the branch records $e_0,e_1$ of Figure~\ref{fig:records} maps the selector block $\rho_{01}$ on $\ketbra{0}{1}$ to $\braket{e_1}{e_0}\,U\rho_{01}U^*$.
Matching $\ket{e_0}=\ket{e_1}$ including phase preserves the desired interference even for device-dependent records~\cite{abbott2020communication,vanrietvelde2021universal}.

\begin{corollary}[Coherent direction control]\label{cor:choice}
For each $d\ge2$, exact implementation of $U\oplus U^T$ in fixed order has the same minimum query count as $U^T$, both with and without reset.
\end{corollary}
\begin{proof}
Fixing the selector to $\ket{1}$ gives the lower bound.
Conversely, any $q$-call transpose isometry is homogeneous of degree $q$ in $U$, so factoring out $U^T$ leaves a polynomial record of degree $m=q-1$ as in Section~\ref{subsec:readout}.
Recompiling its schedule via Proposition~\ref{prop:exactflow} and Equation~\eqref{eqn:environment-gram} gives the canonical record
\begin{equation}\label{eqn:canonical}
 \ket{e_{\rm can}(U)}=
 \bigoplus_\lambda \sqrt{w_\lambda}\,
 \frac{\operatorname{vec} U_\lambda}{\sqrt{\dim U_\lambda}} .
\end{equation}
Here $\sum_\lambda w_\lambda=1$, $\operatorname{vec}M=\sum_{a,b}M_{ab}\ket{a}\otimes\ket{b}$, and each unitary irreducible polynomial representation $U_\lambda$ is indexed by a Young diagram $\lambda$ with $m$ cells and at most $d$ rows.
Known Schur--Weyl isometries $V_\lambda$ satisfy $U^{\otimes m}V_\lambda=V_\lambda U_\lambda$.
Branch $\ket{0}$ prepares $\ket{e_{\rm can}(I)}$, embeds each first index of $\operatorname{vec} I_{\dim U_\lambda}$ via sector-controlled $V_\lambda$ into $m$ parallel calls to $U$, and applies a fixed unitary extending $V_\lambda^\adj$ from $\operatorname{Im}V_\lambda$ to the padded register.
The remaining call applies $U$ to the data.
Selector-controlled swaps route the wires through all $q$ unconditional calls.
For a reset circuit, $q=1+dR$ and only the $d\times R$ rectangle occurs, with $U_\lambda=(\det U)^R$.
On branch $\ket{0}$, $R$ antisymmetric blocks match this phase.
\end{proof}

\subsection{The minimum total cost at fixed delivery time}\label{subsec:width}
Suppose a circuit releases $U^T\ket{\psi}$ permanently after $q\ge\Qenv(d)$ calls to $U$, leaving $\ket{e(U)}$ of Equation~\eqref{eqn:output}, and then uses $r\ge0$ internal workspace calls and fixed isometries to reach $\omega(U)\ket{0}$.
Concatenation forces $q+r\ge\Qcl(d)$, yet even asymptotically optimal delivery can leave a record that costs more than $\Qcl(d)-q$ calls to erase.

On $U=A\,\diag(z,1,\ldots,1)\,B$ with $|z|=1$, let $W(e)$ be the highest power of $z$ in $e(U)$ over $A,B\in\UU(d)$, with minimum $W_q^{\min}$ over $q$-call delivery circuits.
The minimum total count $C_d(q)$ over delivery circuits and erasers satisfies
\begin{equation}\label{eqn:widthletter}
 C_d(q)=1+dW_q^{\min}.
\end{equation}
Deleting the first full column of each occupied parent $h$ in Equation~\eqref{eqn:ro-terminal} gives a zero-padded partition $\lambda=(\lambda_1,\ldots,\lambda_d)$ of $m=q-1$ cells whose width $\lambda_1$ counts nonzero columns, with $\lambda_1=0$ when empty.

\begin{proposition}[Minimum total cost with early delivery]\label{prop:width}
Among circuits delivering after $q$ calls, the minimum total cost of delivery and reset without accessing the data again is $1+dW_q^{\min}$. Here $W_q^{\min}$ equals the smallest possible maximum width of the occupied terminal partitions of a $q$-layer schedule after the deletion above. A parallel final stage suffices to reset the workspace.
\end{proposition}
\begin{proof}
For a fixed delivery circuit set $D(z)=\diag(z,1,\ldots,1)$ and let $b_k(A,B)$ be the $z^k$ coefficient of $e(AD(z)B)$.
Setting $U=D(z)$ and $V=D(w)$ in Equation~\eqref{eqn:ro-terminal} and matching $(z^*)^k w^k$ coefficients gives
\begin{equation}\label{eqn:record-multiplicity}
 \int\!\!\int\|b_k(A,B)\|^2\,\dd A\,\dd B
 =\sum_h w_h\frac{\text{multiplicity of }z^k\text{ in }D_h(D(z))}{n_h}.
\end{equation}
By continuity $b_k\not\equiv0$ exactly when this integral is positive, and squared norms prevent sector cancellations.
In the tableau basis of polynomial $D_h=U_\lambda$, the $z$-exponent counts entries equal to one, at most one per column and reaching $\lambda_1$ on the highest-weight tableau~\cite{fulton1997young}, so $W(e)=\max_{w_h>0}\lambda_1$.

If an $r$-call isometry $E_r(U)$ erases this fixed record, Equation~\eqref{eqn:reset-phase} gives $m+r=dR$ and $e(U)=(\det U)^R E_r(U)^\adj\ket{0}$ up to constant phase.
The adjoint on $AD(z)B$ contains only nonpositive powers of $z$, so $R\ge W(e)$.

Conversely, recompiling the schedule of Proposition~\ref{prop:exactflow} into $\ket{e_{\rm can}(U)}$ of Equation~\eqref{eqn:canonical} preserves $q$, $w_h$, and $W=\max_{w_h>0}\lambda_1$.
The complement representation $(\det U)^WU_\lambda^*$ has nonnegative highest weight $(W-\lambda_d,\ldots,W-\lambda_1)$ of size $dW-m$.
All sectors thus embed into the same tensor power with known encodings controlled by the sector label.
Applying the complement to the second matrix index in one parallel layer of $dW-m$ calls yields $(\det U)^W\ket{e_{\rm can}(I)}$, which a fixed unitary clears.
Minimizing over schedules or circuits therefore gives the same $C_d(q)$.
The construction allows redesign of delivery and works directly for any canonical record.
\end{proof}

\begin{proposition}[Identical delivery and reset times]\label{prop:times}
For $d\ge2$ and a feasible delivery count $q$, the attainable total counts $Q$ for exact transposition and for coherent direction control coincide. Both tasks allow exactly the counts $Q=1+dR$ with $R\in\mathbb Z$ and $R\ge W_q^{\min}$.
At $q$ the processor relinquishes all access to the data and any selector.
\end{proposition}
\begin{proof}
Fixing the selector to $\ket{1}$ embeds $U^T$ in $U\oplus U^T$ and reduces necessity to Proposition~\ref{prop:width}, giving $q\ge\Qenv(d)$ and $q+r=1+dR$ with $R\ge W_q^{\min}$.
Conversely, the construction of Corollary~\ref{cor:choice} applied to a width-minimizing schedule delivers $U\oplus U^T$ at query $q$ with a shared width-$W_q^{\min}$ canonical record that the complement layer of Proposition~\ref{prop:width} resets at $1+dW_q^{\min}$, and $R-W_q^{\min}$ extra antisymmetric $d$-call blocks reach $1+dR$.
\end{proof}

\subsection{A small change before release can be expensive}\label{subsec:expensive}
Before releasing the output of a clean circuit, apply $d$ extra calls either to one $d$-partite antisymmetric state or to halves of $d$ entangled pairs $\ket{\Phi_d}=\frac1{\sqrt d}\sum_{j=1}^d\ket{j}\otimes\ket{j}$.
This appends the fixed records $(\det U)\ket{0}$ or $[(U\otimes I)\ket{\Phi_d}]^{\otimes d}$ of single-phase degrees $1$ and $d$.
The first is already clean, whereas erasing the second fixed record costs $d(d-1)$ further calls by Proposition~\ref{prop:width}, attained by applying $U^*$ up to phase to each remaining half~\cite{miyazaki2019complex}.
Appending those $d$ pairs to any $q$-call delivery circuit with fixed record $e(U)$ increases $W(e)$ by $d$ because each pair has nonzero $z$-linear term $\operatorname{vec}(A\ketbra{1}{1}B)/\sqrt d$ on $AD(z)B$ for all $A,B\in\UU(d)$.
Since $dW(e)\ge q-1$ by cell count, erasing the released record requires at least $1+d(W(e)+d)-(q+d)\ge d(d-1)$ further calls even when appended to a fastest delivery circuit where the pairs add only $d=o(d\ln d)$ calls before release.

\subsection{Which records can be tolerated?}
Proposition~\ref{prop:width} and Proposition~\ref{prop:times} show that exact reset is sensitive even to sectors of arbitrarily small weight, because any occupied diagram with $\lambda_1>R$ blocks exact erasure within $1+dR$ total calls.
To quantify how this sensitivity relaxes with error, keep the delivered gate $U^T$ exact and, for an integer $R$ with $1+dR\ge q$, compare the final workspace vector after $1+dR$ total calls directly in norm to the phase reference $(\det U)^R\ket{0}$, as required when interfering with a clean branch of matching degree.
For the canonical record in Equation~\eqref{eqn:canonical} let $\eta_R=\sum_{\lambda_1>R} w_\lambda$.
The smallest worst-case squared vector error after delivery is
\begin{equation}\label{eqn:tailerror}
 \varepsilon_R^2=2-2\sqrt{1-\eta_R}.
\end{equation}
Sectors with $\lambda_1\le R$ fit inside the $d\times R$ rectangle and erase coherently together, whereas sectors with $\lambda_1>R$ have zero Haar-averaged overlap with any $r$-query adjoint vector twisted by $(\det U)^R$, as proved immediately below.
A tail weight $\eta_R=0.01$, for instance, yields a worst-case vector error $\varepsilon_R\approx0.10$.
This error measure fixes the determinant phase reference while keeping the delivered channel $U^T$ exact.
For inversion the quadratic lower bound survives a small constant diamond-norm error~\cite{chen2026approximation}.
For transposition it remains open whether the $\Theta(d\ln d)$ scaling and the factor-of-two reset ratio persist when the data channel itself may incur such an error.

At fixed $q$ and $R$, minimizing $\eta_R$ over the finite schedule cone constraints developed in Appendix~\ref{appendix:finite} achieves the global minimum of Equation~\eqref{eqn:tailerror} over all exact $q$-query delivery circuits, replacing the hard width cap with a linear objective on terminal weights above width $R$.
Recompiling the delivery circuit into the canonical form of Equation~\eqref{eqn:canonical} can strictly lower this error even at fixed sector weights, as demonstrated by the seven-query qubit example below.
Whether a finite-dimensional catalyst prepared once can be returned unchanged after each exact transposition using fewer than $\Qcl(d)$ queries per input, analogous to the qutrit protocol using three preparation queries and four service queries~\cite{chen2026catalytic}, remains open for $d>3$, as does extending our fixed-order converse to indefinite causal order.

\subsection{Reset relative to a phase reference}\label{subsec:tail}
Fix the canonical record of Equation~\eqref{eqn:canonical} of degree $m=q-1$ and an integer $R$ with $r=dR-m\ge0$ further calls.
For an erasing isometry $E_r(U)$ the squared error is
\begin{equation}\label{eqn:erasure-error}
 \left\|E_r(U)e_{\rm can}(U)-(\det U)^R\ket{0}\right\|^2
 =2-2\operatorname{Re}\braket{b(U)}{e_{\rm can}(U)},\qquad
 b(U)=(\det U)^R E_r(U)^\adj\ket{0} .
\end{equation}
Each entry of $b$ is a linear combination of matrix coefficients of $(\det U)^R(U^*)^{\otimes r}$.
A constituent indexed before conjugation by $\mu$ has highest weight $(R-\mu_d,\ldots,R-\mu_1)$ after the twist, with first entry at most $R$.
By Schur orthogonality, every term of $e_{\rm can}$ with $\lambda_1>R$ has zero integrated overlap with $b$.
The remaining part has pointwise norm $\sqrt{1-\eta_R}$, and $\|b(U)\|\le1$.
The minimum real overlap is at most its Haar average, bounded by $\sqrt{1-\eta_R}$.

For equality, use the complement construction of Proposition~\ref{prop:width} with width $R$ on all fitting sectors.
Route the same $r$ calls through spare registers on the other sectors, keeping an orthogonal flag.
The fitting part is a fixed vector of norm $\sqrt{1-\eta_R}$ times $(\det U)^R$.
Align its normalized direction with $\ket{0}$ by a known unitary.
If all sectors are too wide, reserve $\ket{0}$ orthogonal to the output.
In both cases the bound holds with equality for every $U$.
This construction completes the proof of Equation~\eqref{eqn:tailerror}.

\paragraph*{Optimization over delivery circuits.}
Fix a feasible delivery time $q$ and an integer $R$ with $r=dR-(q-1)\ge0$.
Write $\eta_*$ for the minimum of $\eta_R$ over schedules with the exact terminal law and no width cap.
The feasible set is compact.
At fixed $q$ there are finitely many blocks, the constraints are closed and the unit mass bounds every positive block's trace.
We claim that the minimum worst-case squared error over delivery and erasure circuits is $2-2\sqrt{1-\eta_*}$.

Indeed, take any exact delivery circuit.
In the expansion preceding Equation~\eqref{eqn:ro-terminal}, let $e_{\le R}$ denote the terms with $\lambda_1\le R$.
Their pointwise norm may vary, but Schur orthogonality gives $\int\|e_{\le R}(U)\|^2\,dU =\sum_{\lambda_1\le R}\|C_\lambda\|_{\rm HS}^2/n_h =1-\eta_R$.
The same orthogonality removes the wide terms against $b$.
Thus $\min_U\operatorname{Re}\braket{b(U)}{e(U)} \le\operatorname{Re}\int\braket{b(U)}{e_{\le R}(U)}\,dU \le\sqrt{1-\eta_R}$ by Cauchy--Schwarz.
The weights belong to a feasible schedule by Proposition~\ref{prop:exactflow}.
Conversely, compile a minimizing schedule with its canonical record and use the eraser above.
The optimum also holds for coherent direction control.
Fixing the control to select transposition gives the lower bound. Matching the canonical record attains it.

\paragraph*{Why recompilation matters.}
Append two calls on a spare qubit to the five-call reset circuit of Section~\ref{subsec:qubit}.
With $q=7$, $R=3$ and $r=0$ the record is $(\det U)^2 U^2\ket{0}$.
After dividing by the reference phase it takes opposite values at $I$ and $\diag(\iu,-\iu)$.
Any fixed isometry therefore has worst-case squared error at least two, attained by reserving a unit target vector orthogonal to the output.

Only the determinant sector of $U^2$ fits after removing the factor $(\det U)^2$.
Its coefficient is $-I/2$, since $\int_{\mathrm{SU}(2)} V\otimes V\,dV=(I-\mathrm{SWAP})/2$ and contracting the middle indices gives $\int V^2\,dV=-I/2$.
The fitting weight is $1/4$.
Recompiling with the same sector weights reduces the squared error to one by Equation~\eqref{eqn:tailerror}.
Optimizing the weights as well permits exact reset at seven calls.

\subsection{Post-delivery reset overhead of asymptotic delivery circuits}
Proposition~\ref{prop:width} determines the minimum reset cost over circuits that deliver $U^T\ket{\psi}$ at the asymptotic threshold $q=(\tfrac14+o(1))d\ln d$ and release the output system immediately.
By Theorem~\ref{thm:main}, any subsequent reset requires at least $\Qcl(d)-q=(\tfrac14-o(1))d\ln d$ additional calls.

In the delivery protocol of Section~\ref{subsec:free} and Proposition~\ref{prop:env}, the full-size chain contributes $N+1$ full columns with $N=(\tfrac14+o(1))\ln d$, and the finishing cascade halves the height parameter across $j+1$ variable stages plus two fixed stages of sizes $2000$ and $1000$, exiting at height zero on the next column.
Deleting the first full column leaves $N$ full columns and $j+3$ nonzero frozen columns containing $S_j\le2d$ cells in total, so $W=N+j+3$ and $q-1=Nd+S_j$.
Although those frozen columns hold at most $2d$ cells, their number means that resetting this canonical record requires $r=dW-(q-1)=d(j+3)-S_j=(1/\ln2+o(1))d\ln d$ additional calls by the per-record degree bound and complement eraser in the proof of Proposition~\ref{prop:width}, since $j=(\ln d)/\ln2+O(1)$.
Choosing successive stage sizes in a ratio approaching four halves this leading coefficient.

\begin{proposition}[Fewer frozen columns]\label{prop:sparse}
For all sufficiently large $d$ an exact transpose can be delivered after $(1/4+o(1))d\ln d$ calls with at most $d$ slots from the first exit of the full-size chain to delivery. Its canonical record requires $r=(1/\ln4+o(1))d\ln d$ additional calls on the workspace for reset.
\end{proposition}

\subsection{A shorter sequence of frozen columns}\label{subsec:sparse}

\begin{proof}[Proof of Proposition~\ref{prop:sparse}]
Retain the full-size chain, compensation rule and last two fixed stages.
We change the intervening sizes.
Put $X=\ln d$, $n=\lfloor X^{1/3}\rfloor\ge10^6$, $B=\lfloor n/16\rfloor$ and $\alpha=4(1-32/B)$, $u_0=1$, $u_{s+1}=\lfloor\alpha u_s\rfloor$, $m_s=B(u_s+1)$.
Use the largest $j$ with $2m_j\le d$.
Then $3u_s\le u_{s+1}<4u_s$ and $m_{s+1}\ge2m_s$.
In particular $d<2B(u_{j+1}+1)\le10B u_j\le n u_j$.
The partial chain in Lemma~\ref{lem:chains} with $C=n$ can therefore reach $b=d-u_j$.
Its exit heights are at most $u_j$.
The first physical stage has no old frozen columns, so its entrance heights are at least $u_j$ by Lemma~\ref{lem:short}.
This proves the first join.
All subsequent variable stages have the required separation of frozen heights.
Their ideal arrays in Equation~\eqref{eqn:shortatom} have support $0\le t\le u_s$, with $3t\le2m_s$ and $G_t\ge0.99/(u_s+1)\ge1/m_s$.

\emph{Every intermediate cut.} Let $w=u_{s+1}$ be the old parameter, $u=u_s$ the new one, $M=B(w+1)$ and $m=B(u+1)$.
It suffices to compare cuts $1\le i\le w$.
Set $z=i/(w+1)$.
The exit estimate at the end of Section~\ref{subsec:freeze}, before rounding its coefficient to $24/25$, gives $C_{v_{\rm old}}(i)\ge(1-24/M)C_{G_{\rm old}}(i) \ge (1-24/M)(1-1/B)z\ge (1-25/B)z$.
The middle inequality uses $(M-w)/(M+1-i)\ge1-1/B$.
For $i>u$ we have $\frac{i-u}{i+1}\frac{w+1}{i} =\frac{i-u}{i^2}\,\frac{i(w+1)}{i+1} \le\frac{w}{4u}\le1-\frac{32}{B}$.
Here $(i-2u)^2\ge0$ supplies the first factor and $i\le w$ the second.
Since $(m+1)/(m-u)\le1+2/B$, the entrance formula in Equation~\eqref{eqn:shortatom} yields $C_{F_{\rm new}}(i)\le(1-30/B)z$.
This also holds for $i\le u$, where the ideal prefix vanishes.
The physical error $1/(10m)$ is at most $2z/(5B)$ since $w+1\le4(u+1)$.
Thus $C_{U_{\rm new}}(i)\le C_{v_{\rm old}}(i)$ at every cut.

\emph{Last stages and time.} The parameter-one stage has size $2B$ and supplies exit prefix at least $(24/25)(0.99/2)$ at $i=1$.
The same last two stages of sizes $2000,1000$ in Section~\ref{subsec:stages} therefore still work.
Their supports and all frozen-height ratios obey Lemma~\ref{lem:short}.
Each next size is at least the preceding maximum exit height.
The clock argument in Section~\ref{subsec:stages} applies verbatim, with $S'_j=\sum_{s=0}^j m_s+3000\le 2m_j-m_0+3000\le d$.
Consequently delivery uses $Nd+1+S'_j$ calls.
The first inequality sums a geometric series of stage sizes and the last bound uses $m_0=2B\ge3000$.

\emph{Cost of the remaining record.} Iteration of $\alpha u_s-1\le u_{s+1}\le\alpha u_s$ gives $(1-1/(\alpha-1))\alpha^s\le u_s\le\alpha^s$.
Also $d/(10B)<u_j\le d/(2B)$.
Since $\ln B=o(X)$ and $\alpha\to4$, the number of variable stages is $j+1=(1/\ln4+o(1))X$.
The final parent still has $N+1$ full and $j+3$ frozen columns.
The per-record degree bound and complement eraser in the proof of Proposition~\ref{prop:width} give $r=d(j+3)-S'_j$, proving the claim.
\end{proof}

Widening the ratio between consecutive stage heights toward four reduces the post-delivery reset overhead from $(1/\ln2+o(1))d\ln d$ to $(1/\ln4+o(1))d\ln d$ additional queries.
Because $1/\ln4\approx0.721$ exceeds the concatenation lower bound of $1/4$, the best total count certified above for an early-delivery family is $(\tfrac14+1/\ln4+o(1))d\ln d$.
It remains an open problem whether there exists a family of fixed-order circuits indexed by $d$ that delivers $U^T\ket{\psi}$ exactly after $q_d=(\tfrac14+o(1))d\ln d$ queries to $U$, releases the output system, and resets its workspace to $\omega(U)\ket{0}$ within $Q_d=(\tfrac12+o(1))d\ln d$ total queries without accessing the output again.
By Equation~\eqref{eqn:widthletter} and Proposition~\ref{prop:width}, such a joint protocol exists if and only if there are feasible delivery times $q_d=(\tfrac14+o(1))d\ln d$ with $W_{q_d}^{\min}=(\tfrac12+o(1))\ln d$, so some delivery schedule has all its occupied terminal diagrams of width at most $(\tfrac12+o(1))\ln d$ after deleting its first full column, including sectors of arbitrarily small positive weight.
By Proposition~\ref{prop:times}, the same width condition characterizes whether a single circuit family can meet both asymptotic optima for coherent direction control $U\oplus U^T$.\par
\section{Finite query budgets and comparison with parallel circuits}\label{appendix:finite}

At fixed $d$, the schedule and width criteria yield a finite convex feasibility test for a delivery time $q$ and a total query budget $Q$.
We solve the qubit case and compare sequential and parallel protocols for larger $d$.

\subsection{A finite test and a qubit example}\label{subsec:qubit}
For total $Q=1+dR$, terminal parents need a full first column and width at most $R+1$, a cap valid at every layer since columns never vanish.
Weight conservation, Equation~\eqref{eqn:twodiag} and the terminal law are linear in the blocks.
Blocks with diagonal $a,b$ and off-diagonal $c$ obey the second-order cone bound $\|(2c,a-b)\|_2\le a+b$, independent of workspace dimension.
To minimize the error in Equation~\eqref{eqn:tailerror}, keep all widths and minimize the terminal weight above the cap.
Holding the output untouched during early erasure covers all deliveries in $[q,Q]$, making feasibility monotone in $q\le Q$ at fixed $Q$.

At $d=2$, $J=\left(\begin{smallmatrix}0&1\\-1&0\end{smallmatrix}\right)$ gives $JU^T J^\adj=(\det U)U^\adj$, so the four-call inversion optimum~\cite{yoshida2023reversing,odake2025analytical} yields $\Qenv(2)=4$.
The following schedule delivers after four calls and resets after five, the first permitted reset time.
We write $h:i$ for a parent with mark $i$ and omit trailing zeros.
\begin{center}
\begin{tabular}{c@{\qquad}cc}
\toprule
Calls & Weight $3/4$ & Weight $1/4$\\
\midrule
1 & $(1,1):0$ & $(2):1$\\
2 & $(2,1):1$ & $(2,1):2$\\
3 & $(2,2):2$ & $(2,1,1):1$\\
4 & $(2,2,1):3$ & $(2,2,1):2$\\
\bottomrule
\end{tabular}
\end{center}
Calls $1$ and $3$ use $R_2$ on $(1,0)$ and $(\sqrt3/2,1/2)$, swapping weights in surviving-mark order at call $3$.
Calls $2$ and $4$ use horizontal moves.
Row $4$ matches Equation~\eqref{eqn:prob} and leaves width two after deletion of its full first column, so call $5$ gives $C_2(4)=5$ and attains both qubit optima in one circuit.
Delaying delivery to $5$ gives the odd parity and antisymmetric pairs before delivery add two to both counts, so $C_2(q)=1+2\left\lceil(q-1)/2\right\rceil$ for $q\ge4$.

\subsection{Sequential versus parallel query budgets at finite dimension}\label{subsec:parallel}
Causal order separates sequential from parallel strategies even when discriminating two quantum channels~\cite{bavaresco2021strict}.
For $q$ parallel queries to $U$, maximum Haar mean process fidelity for $U^T$ equals optimal mean unitary-estimation fidelity~\cite{quintino2022deterministic}.
This equals the entanglement fidelity of deterministic port-based teleportation over $q+1$ ports~\cite{ishizaka2008asymptotic,yoshida2026one}.
Before port $i\in\{1,\ldots,q+1\}$ is communicated, register $i$ is uncorrelated with the untouched maximally entangled reference.
Its unnormalized branch state is operator-dominated by $\rho_i\otimes I/d$ for normalized $\rho_i$.
Each port overlap is at most $\tr[(\rho_i\otimes I/d)\ketbra{\Phi_d}{\Phi_d}]=1/d^2$, giving $F_{\rm parallel}(q,d)\le \min\{1,(q+1)/d^2\}$ over $q+1$ ports.

At $q=\Qcl(d)=(\tfrac12+o(1))d\ln d$, parallel fidelity is $O((\ln d)/d)\to 0$ as $d\to\infty$, and fixed parallel fidelity $F_0\in(0,1]$ requires $q\ge F_0 d^2-1=\Omega(d^2)$ queries.
At $d=1024$, a seven-row ($N=6$) chain in Table~\ref{tab:chains} certifies $\Qenv(1024)\le\Qcl(1024)\le 6d+1=6145$ sequential queries to $U$ for deterministic exact reset transposition.
One parallel layer has Haar mean process fidelity at most $6146/1024^2<0.0059$ at $q=6145$ and needs at least $524287$ queries for fidelity at least $1/2$, over $85$ times $6145$.

\begin{figure}[htbp]
\centering
\includegraphics{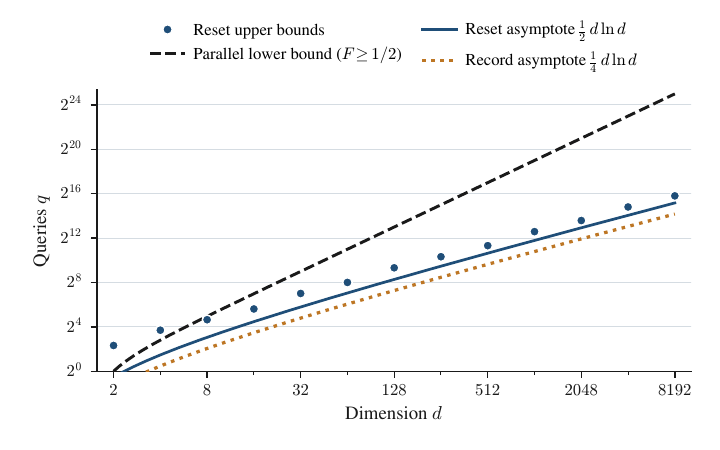}
\caption{Query budgets versus dimension $d$ on base-$2$ log-log axes.
Filled circles show certified reset bounds on $\Qcl(d)$, below the parallel bound $q=d^2/2-1$ (dashed) for Haar mean process fidelity at least $1/2$ at every sampled $d\ge8$.
At $d=8192$ the certified count is $1.55$ times $\tfrac{1}{2}d\ln d$.
Solid and dotted curves plot $\tfrac{1}{2}d\ln d$ for $\Qcl(d)$ and $\tfrac{1}{4}d\ln d$ for $\Qenv(d)$ when a record is allowed, clipped at $q=1$.}\label{fig:budgets}
\end{figure}

\subsection{Construction and verification of finite-dimension certificates}\label{subsec:certificates}

Each bound in Figure~\ref{fig:budgets} for $d = 2^1, \dots, 2^{13}$ uses an $N$-join chain of Appendix~\ref{appendix:construction} with $q = Nd + 1$ queries to $U$.
Across the $13$ chains, $(N, q)$ rises from $(2, 5)$ at $d = 2$ to $(7, 57\,345)$ at $d = 8192$.
Nonzero nonnegative integer tuples $n^{(j)} = (n_1^{(j)}, \dots, n_d^{(j)})$ encode unit entrances $u^{(0)}, \dots, u^{(N)} \in \R^d$.
Table~\ref{tab:chains} lists $d$, $N$, $1 \le j \le \lfloor N/2 \rfloor$ and $254$ nonzero pairs $(i, n_i^{(j)})$ in $26$ rows, omitting zeros.
For $D = d + 1$, $n_i^{(0)} = \delta_{i,1}$ and stored $j \le \lfloor N/2 \rfloor$, reflection $i \mapsto D - i$ defines $j > \lfloor N/2 \rfloor$ via
\begin{equation}\label{eqn:chain-reflection}
 n_i^{(j)} = n_{D - i}^{(N - j)} \qquad (1 \le i \le d).
\end{equation}
Even-$N$ middle rows obey $n_{D - i}^{(N/2)} = n_i^{(N/2)}$, so Equation~\eqref{eqn:chain-reflection} holds for $0 \le j \le N$ with $n_i^{(N)} = \delta_{i,d}$.

\begin{table}[!p]
\caption{Integer certificates for deterministic and exact unitary-transposition reset circuits in dimensions $d = 2, 4, \dots, 8192$. Each row lists $d$, the number of joins $N$, the stored sweep index $j \in \{1, \dots, \lfloor N/2 \rfloor\}$, and the nonzero pairs $(i, n_i^{(j)})$. Setting $n_i^{(0)} = \delta_{i,1}$ and completing $0 \le j \le N$ via Equation~\eqref{eqn:chain-reflection} certifies a feasible budget of $q = Nd + 1$ queries to $U$.}\label{tab:chains}
\centering\small
\begin{tabular*}{\linewidth}{@{\extracolsep{\fill}}rrrl@{}}
\toprule
$d$ & $N$ & $j$ & $(i,n_i^{(j)})$ \\
\midrule
2 & 2 & 1 & $(1,1)\quad (2,1)$ \\
\addlinespace[2pt]
4 & 3 & 1 & $(1,2)\quad (2,2)\quad (3,1)$ \\
\addlinespace[2pt]
8 & 3 & 1 & $(1,6)\quad (3,4)\quad (6,2)\quad (8,1)$ \\
\addlinespace[2pt]
16 & 3 & 1 & $(1,20)\quad (2,7)\quad (3,10)\quad (6,6)\quad (8,2)\quad (9,2)\quad (11,3)\quad (14,6)$ \\
\addlinespace[2pt]
32 & 4 & 1 & $(1,8)\quad (4,5)\quad (11,2)$ \\
 &  & 2 & $(1,3)\quad (4,4)\quad (11,8)\quad (22,8)\quad (29,4)\quad (32,3)$ \\
\addlinespace[2pt]
64 & 4 & 1 & $(1,18)\quad (3,11)\quad (9,4)\quad (23,3)\quad (42,1)$ \\
 &  & 2 & $(3,5)\quad (9,4)\quad (23,4)\quad (42,4)\quad (56,4)\quad (62,5)$ \\
\addlinespace[2pt]
128 & 5 & 1 & $(1,500)\quad (7,143)\quad (35,39)\quad (94,5)\quad (122,2)\quad (128,3)$ \\
 &  & 2 & $(1,300)\quad (7,190)\quad (35,130)\quad (94,92)\quad (122,30)\quad (128,69)$ \\
\addlinespace[2pt]
256 & 5 & 1 & $(1,400)\quad (3,225)\quad (11,116)\quad (35,33)\quad (90,9)$ \\
 &  & 2 & $(1,8)\quad (3,8)\quad (11,9)\quad (35,6)\quad (90,5)\quad (167,3)\quad (222,2)\quad (246,1)$ \\
\addlinespace[2pt]
512 & 5 & 1 & $(1,800)\quad (2,318)\quad (3,193)\quad (4,155)\quad (6,123)\quad (9,88)\quad (13,64)\quad (18,48)\quad (26,39)\quad (37,30)$ \\
 & &  & $(51,22)\quad (71,16)\quad (96,10)\quad (128,7)\quad (166,5)\quad (210,3)\quad (256,2)\quad (257,2)$ \\
 &  & 2 & $(1,19)\quad (2,20)\quad (3,20)\quad (4,20)\quad (6,20)\quad (9,21)\quad (13,20)\quad (18,20)\quad (26,19)\quad (37,17)\quad (51,14)$ \\
 & &  & $(71,12)\quad (96,10)\quad (128,9)\quad (166,9)\quad (210,7)\quad (256,5)\quad (257,5)\quad (303,5)\quad (347,6)\quad (385,5)$ \\
 & &  & $(417,4)\quad (442,4)\quad (462,4)\quad (476,4)\quad (487,3)\quad (495,3)\quad (500,3)\quad (504,3)\quad (507,1)\quad (509,3)$ \\
 & &  & $(510,3)\quad (511,3)$ \\
\addlinespace[2pt]
1024 & 6 & 1 & $(1,120)\quad (4,44)\quad (12,23)\quad (42,7)\quad (134,1)\quad (356,1)$ \\
 &  & 2 & $(1,15)\quad (4,13)\quad (12,14)\quad (42,8)\quad (134,6)\quad (356,2)\quad (669,1)\quad (891,1)$ \\
 &  & 3 & $(12,2)\quad (42,2)\quad (134,3)\quad (356,3)\quad (669,3)\quad (891,3)\quad (983,2)\quad (1013,2)$ \\
\addlinespace[2pt]
2048 & 6 & 1 & $(1,7000)\quad (2,3547)\quad (5,1886)\quad (11,1131)\quad (25,602)\quad (54,300)\quad (116,135)\quad (243,51)\quad (473,21)$ \\
 & &  & $(822,10)$ \\
 &  & 2 & $(1,2981)\quad (2,3000)\quad (5,2940)\quad (11,2930)\quad (25,2331)\quad (54,1579)\quad (116,1118)\quad (243,749)$ \\
 & &  & $(473,513)\quad (822,299)\quad (1227,176)\quad (1576,126)\quad (1806,101)\quad (1933,86)\quad (1995,76)\quad (2024,68)$ \\
 & &  & $(2038,60)$ \\
 &  & 3 & $(1,61)\quad (2,62)\quad (5,64)\quad (11,66)\quad (25,69)\quad (54,72)\quad (116,77)\quad (243,80)\quad (473,75)\quad (822,67)$ \\
 & &  & $(1227,67)\quad (1576,75)\quad (1806,80)\quad (1933,77)\quad (1995,72)\quad (2024,69)\quad (2038,66)\quad (2044,64)$ \\
 & &  & $(2047,62)\quad (2048,61)$ \\
\addlinespace[2pt]
4096 & 7 & 1 & $(1,300)\quad (4,123)\quad (16,50)\quad (63,13)\quad (241,2)$ \\
 &  & 2 & $(1,650)\quad (4,631)\quad (16,463)\quad (63,302)\quad (241,130)\quad (819,34)\quad (2048,10)\quad (2049,10)\quad (3278,5)$ \\
 & &  & $(3856,4)$ \\
 &  & 3 & $(1,646)\quad (4,645)\quad (16,644)\quad (63,650)\quad (241,567)\quad (819,503)\quad (2048,150)\quad (2049,150)$ \\
 & &  & $(3278,167)\quad (3856,143)\quad (4034,140)\quad (4081,141)\quad (4093,143)$ \\
\addlinespace[2pt]
8192 & 7 & 1 & $(1,10000)\quad (3,4313)\quad (7,1768)\quad (17,1178)\quad (44,552)\quad (113,187)\quad (286,57)\quad (700,19)\quad (1591,6)$ \\
 & &  & $(3143,2)$ \\
 &  & 2 & $(1,645)\quad (3,645)\quad (7,645)\quad (17,650)\quad (44,406)\quad (113,262)\quad (286,171)\quad (700,78)\quad (1591,29)$ \\
 & &  & $(3143,13)\quad (5050,8)\quad (6602,5)\quad (7493,4)\quad (7907,4)\quad (8080,3)$ \\
 &  & 3 & $(1,460)\quad (3,460)\quad (7,460)\quad (17,460)\quad (44,462)\quad (113,465)\quad (286,500)\quad (700,360)\quad (1591,305)$ \\
 & &  & $(3143,222)\quad (5050,175)\quad (6602,112)\quad (7493,95)\quad (7907,86)\quad (8080,81)\quad (8149,78)\quad (8176,74)$ \\
 & &  & $(8186,72)\quad (8190,69)$ \\
\bottomrule
\end{tabular*}
\end{table}

Using the knots $t_z$ and widths $\Delta_x$ of Appendix~\ref{appendix:construction}, encode each nonzero tuple $n$ by a step function of height $S_x(n)$ on $(t_{x-1},t_x)$,
\begin{equation}\label{eqn:staircase-density}
 \widetilde{\psi}_n(\xi) = \sum_{i=1}^d (D - i) n_i \, \one_{\{\xi < t_i\}}, \qquad S_x(n) = \sum_{i=x}^d (D - i) n_i \quad (1 \le x \le d).
\end{equation}
With $Z_{d+1}(n) = \int_0^\infty \widetilde{\psi}_n^2\,\dd\xi$, the vector $u$ with entries $u_x = S_x(n)\sqrt{\Delta_x / Z_{d+1}(n)}$ is a positive combination of atoms $A^{[i]}$ in Equation~\eqref{eqn:atom}.
Define strict-prefix sums for $1 \le z \le d + 1$, empty at $z = 1$,
\begin{equation}\label{eqn:prefix-sums}
 L_z(n) = \sum_{1 \le i < z} i \, n_i, \qquad Z_z(n) = \sum_{1 \le i < z} (D - i) n_i \bigl(2 L_i(n) + i \, n_i\bigr).
\end{equation}
Since $(D - i) n_i t_i = i \, n_i$, integrating each pair of steps $k, i < z$ up to $\min(t_k,t_i)$ gives $\int_0^\infty \widetilde{\psi}_{<z}^2\,\dd\xi = Z_z(n)$ for the partial sum over $i < z$ denoted by $\widetilde{\psi}_{<z}$, with integer $Z_{d+1}(n) > 0$.
On $(0, t_z)$, $\widetilde{\psi}_n = \widetilde{\psi}_{<z} + S_z(n)$ with $\widetilde{\psi}_{<z}$ supported in $(0, t_{z-1}]$.
For $\tau \in [t_{z-1}, t_z]$, $\int_0^\tau \widetilde{\psi}_n\,\dd\xi = L_z(n) + S_z(n)\tau$ and $\int_0^\tau \widetilde{\psi}_n^2\,\dd\xi = Z_z(n) + 2 L_z(n) S_z(n) + S_z(n)^2 \tau$.
In Equations~\eqref{eqn:exitcut} and~\eqref{eqn:join}, $M_u(z - 1) = \int_0^{t_{z-1}} \psi^2\,\dd\xi$ and $C_u(z) = M_o(z - 1) = M_u(z) - m_u(z)^2 / t_z$ for $1 \le z \le d$.
Evaluating at $t_{z-1} = (z - 1)/b_z$ with $b_z = D - z + 1$ and $t_z = z / (D - z)$ cancels $S_z(n)$ in $C_u(z)$ and gives
\begin{align}
 M_u(z - 1) &= \frac{m_z(n)}{b_z Z_{d+1}(n)}, & m_z(n) &= \bigl(Z_z(n) + 2 L_z(n) S_z(n)\bigr) b_z + S_z(n)^2 (z - 1), \label{eqn:entrance-prefix} \\
 C_u(z) &= \frac{c_z(n)}{z Z_{d+1}(n)}, & c_z(n) &= z Z_z(n) - (D - z) L_z(n)^2. \label{eqn:exit-prefix}
\end{align}
At $z = D$, Equation~\eqref{eqn:exit-prefix} gives $C_u(d + 1) = 1$.
For $(d, N) = (4, 3)$, $n^{(1)} = (2, 2, 1, 0)$ gives $Z_5 = 94$, cuts $(0, 5/47, 20/47, 295/376)$ and $q = 13$.

Step $i$ matches its running mean on $(0, t_i)$ and adds $i \, n_i / \xi$ above $t_i$, giving exit $\widetilde{\phi}_n(\xi) = \sum_{i=1}^d (i \, n_i / \xi)\,\one_{\{\xi > t_i\}}$.
For $n_k^* = n_{D - k}$ with entrance $u^*$, $1 / t_k = t_{D - k}$ for $0 \le k \le D$, so the $L^2(0, \infty)$ isometry $(J f)(\eta) = \eta^{-1} f(\eta^{-1})$ satisfies
\begin{equation}\label{eqn:step-involution}
 (J \widetilde{\phi}_n)(\eta) = \sum_{i=1}^d i \, n_i \, \one_{\{\eta < t_{D - i}\}} = \sum_{k=1}^d (D - k) n_k^* \, \one_{\{\eta < t_k\}} = \widetilde{\psi}_{n^*}(\eta).
\end{equation}
Thus $Z_{d+1}(n^*) = Z_{d+1}(n)$ and $\widetilde{\psi}_n = J \widetilde{\phi}_{n^*}$.
Setting $\eta = 1 / \xi$ maps $(0, t_{z-1})$ to $(t_{D + 1 - z}, \infty)$ and gives
\begin{equation}\label{eqn:reflection-identity}
 M_u(z - 1) = 1 - C_{u^*}(D + 1 - z) \qquad (1 \le z \le d),
\end{equation}
pairing $z = 1$ with $C_{u^*}(d + 1) = 1$.
Thus Equation~\eqref{eqn:join} is $C_u(z) + C_{v^*}(D + 1 - z) \le 1$ for $1 \le z \le d$.
Reflecting each cut shows that $u \leadsto v$ if and only if $v^* \leadsto u^*$.

The script \texttt{check\_chains.py} in Ref.~\cite{quair2026lean} reads the data for Table~\ref{tab:chains} from \texttt{chains.csv} and verifies each join $u^{(j)} \leadsto u^{(j+1)}$ using exact integer arithmetic.
Over all $13$ chains, $0 \le j < N$ and $1 \le z \le d$ with $\sum_d Nd = 109\,400$ cuts, the script checks Equation~\eqref{eqn:join} by cross-multiplying Equations~\eqref{eqn:entrance-prefix} and~\eqref{eqn:exit-prefix},
\begin{equation}\label{eqn:integer-join}
 c_z(n^{(j)})\, b_z Z_{d+1}(n^{(j+1)}) \le z Z_{d+1}(n^{(j)})\, m_z(n^{(j+1)}),
\end{equation}
and confirms Equation~\eqref{eqn:reflection-identity} against sweep $N - 1 - j$.
With $u^{(0)} = A^{[1]}$ and $u^{(N)} = A^{[d]}$, Proposition~\ref{prop:clock} gives a deterministic exact reset circuit of $Nd + 1$ queries to $U$.
\section{Related unitary transformations and local simulation}\label{appendix:related}

Transposition $U^T$ (Theorem~\ref{thm:main}) and inversion $U^\adj$~\cite{odake2025analytical,chen2026exact} both reverse gate order, $(VU)^T=U^T V^T$ and $(VU)^\adj=U^\adj V^\adj$, yet separate in exact query cost by order $d/\ln d$.
Together with complex conjugation $U^*$~\cite{miyazaki2019complex}, all three arise from the polynomial representations $P_+(U)=U$ and $P_-(U)=(\det U)U^*$ of $U\in\UU(d)$.
Here $P_-$ acts on the $d$-dimensional antisymmetric subspace of $d-1$ qudits in the orthonormal signed-complement basis~\cite{miyazaki2019complex}.
Parallel circuits realize $P_+$ and $P_-$ with workspace reset using $1$ and $d-1$ queries to $U$.
Transposing in these bases gives $P_+(U)^T=U^T$ and $P_-(U)^T=(\det U)U^\adj$.
Matching determinant factors within $(P_\pm,P_\pm^T)$ fixes the shared global phase required for coherent control.
Table~\ref{tab:cost} separates the local cost and the two gaps behind Table~\ref{tab:global}.

\begin{table}[htbp]
\caption{Local query counts and differences of minima for $d\ge3$. The local task requires agreement through second order at $I$ and has the same minimum $Q_{\rm loc}$ with or without reset (Proposition~\ref{prop:local}). Both global counts require exact implementation for every $U\in\UU(d)$, allowing a record for $Q_{\rm env}$ and requiring reset for $Q_{\rm clean}$. The terms $o(1)$ vanish as $d\to\infty$.}
\label{tab:cost}
\centering
\begin{tabular*}{\columnwidth}{@{\extracolsep{\fill}}lccc@{}}
\toprule
Target & $Q_{\rm loc}$ & $Q_{\rm env}-Q_{\rm loc}$ & $Q_{\rm clean}-Q_{\rm env}$\\
\midrule
$U^*$ & $d-1$ & $0$ & $0$\\
$U^T$ & $d+1$ & $(1/4+o(1))d\ln d$ & $(1/4+o(1))d\ln d$\\
$U^\adj$ & $d^2-1$ & $2$ & $d-2$\\
\bottomrule
\end{tabular*}
\end{table}

\subsection{A common test for a representation and its transpose}\label{subsec:common}

The record-matching and rectangle-completion arguments extend to transformations that preserve or reverse products~\cite{quintino2022deterministic}.
For $d\ge2$ let $P$ be a unitary subrepresentation of $U^{\otimes k}$ in a fixed basis, extended to complex matrices as a homogeneous polynomial of degree $k$.
Assume $P(\diag(0,1,\ldots,1))\ne0$, excluding a common factor $\det U$.
Write $F=P$ or $F=P^T$ for the two targets.
At $d=2$, $P_-$ has degree one and inversion up to phase is unitarily equivalent to transposition (Appendix~\ref{appendix:finite}).

\paragraph*{One feasible set for each target.}
The following Gram test specifies reachability without fixing a workspace.
At each step take a finite-rank positive kernel $H_t(U,V)$ with blocks $H_t^{ij}$ acting on the data, $1\le i,j\le d$.
For $G=U^\adj V$, the kernels must satisfy
\begin{equation}\label{eqn:target-kernels}
 K_0=I,\qquad K_t=\sum_i H_t^{ii},\qquad
 K_{t+1}=\sum_{ij}G_{ij}H_t^{ij},\qquad
 K_q(U,V)=g(U,V)F(U)^\adj F(V),
\end{equation}
where $g$ is a scalar positive kernel with unit diagonal.
These are the same query constraints for all targets.
Only the final condition changes.
In a circuit write the pre-query frame as $\sum_i X_i(U)\otimes\ket{i}$.
Then $H_t^{ij}=X_i(U)^\adj X_j(V)$.
Conversely factor each positive kernel in this form.
The equalities glue the frames by Lemma~\ref{lem:alignment}, including a final alignment to $e(U)\otimes F(U)$ with record Gram kernel $g$.
The scalar kernel has finite rank by taking the normalized trace of $K_q(U,V)F(V)^\adj F(U)$.
One can restrict the $X_i$ to degree-$t$ homogeneous polynomials, since every realized frame has this form.
Thus the test can use finite coefficient matrices at each fixed $q$.

\Needspace{10\baselineskip}
\begin{proposition}[Delivery, reset and coherent choice]\label{prop:common}
For $d\ge2$ and a feasible $q$ the record has degree $m=q-k\ge0$. Let $w_q$ minimize its largest occupied first row over feasible records, as defined below. With delivery at $q$ and no further access to the data, the possible total reset counts are $Q=k+dR$ with $R\in\Z$ and $R\ge w_q$.
Consequently the separate minima are $k+d\min_q(m/d)$ and $k+d\min_q w_q$. For $P^T$ every feasible delivery count and every feasible pair $(q,Q)$ is unchanged by replacing the target with $P\oplus P^T$.
\end{proposition}

\begin{proof}
\emph{Degree.} Contract the data output with $F(U)^\adj$ and take a normalized trace to recover each record coordinate.
On unitaries this gives a polynomial divided by a power of $\det U$, since $U^\adj=U^{-1}$.
Multiplication by every entry of $F$ gives a polynomial of degree $q$.
The identities extend after clearing denominators as in Section~\ref{subsec:readout}.
The determinant is irreducible and at least one entry of $F$ is nonzero at $\diag(0,1,\ldots,1)$.
Thus the reduced denominator is constant.
Scaling by $zI$ gives degree $q-k$.

\emph{Canonical records.} Expand $e(U)=\sum_\lambda C_\lambda\operatorname{vec} U_\lambda$ as in Equation~\eqref{eqn:ro-terminal}, now over $d$-row partitions $\lambda=(\lambda_1,\ldots,\lambda_d)$ of $m$ padded with trailing zeros.
Define $w(e)=\max_{C_\lambda\ne0}\lambda_1$ and $w_q=\min_e w(e)$.
The single-phase argument of Proposition~\ref{prop:width} identifies $w(e)$ with the largest exponent on $AD(z)B$.
To obtain a canonical record without a marked schedule, substitute $AUB$ in every query.
The known left and right factors of $F(AUB)$ can be undone on the output and input, in the reversed order for $P^T$.
Average the corrected record kernels over independent Haar $A,B$.
This average is implementable coherently.
All kernel coefficients lie in a finite-dimensional space of polynomials in the entries of $U^*,V$.
By compactness and the convex hull theorem a finite weighted sample gives exactly the same average.
Prepare its label with square-root amplitudes, control the known gates and retain the label.
Every branch calls $U$ unconditionally.
Schur orthogonality gives
\begin{equation}\label{eqn:averaged-overlap}
 g_{\rm av}(U,V)=\sum_\lambda
 \frac{\|C_\lambda\|_{\rm HS}^2}{\dim U_\lambda}
 \frac{\tr U_\lambda(U^\adj V)}{\dim U_\lambda}.
\end{equation}
Align to Equation~\eqref{eqn:canonical} with these weights.
This preserves the entire occupied support.

\emph{Reset.} A clean final record is a scalar polynomial of modulus one, hence a determinant power up to constant phase by Equation~\eqref{eqn:reset-phase}.
Its degree is $Q-k=dR$.
The adjoint eraser test in Proposition~\ref{prop:width} gives $R\ge w(e)$.
Conversely, for a minimizing canonical record use the complements at width $R$.
They all need $dR-m$ calls, giving the claimed total.
Minimizing this total over $q$ gives the clean minimum since a clean circuit can release at its last call.

\emph{Matching.} Given a canonical delivery for $P^T$, use $k$ calls to implement $P$ by encoding and decoding its subspace.
In the other $m$ slots prepare the same record by acting on the first matrix index in Equation~\eqref{eqn:canonical}.
A selector controls only known operations and routing.
The eraser acts on the common record in either branch.
Restricting any such circuit to the second branch proves necessity.
\end{proof}

\paragraph*{An inversion circuit at the first delivery time.}
For $d\ge3$, the $d^2+1$-call construction in Theorem~4.1 of Ref.~\cite{chen2026exact} leaves two Choi pairs and a factor $(\det U)^d$ when the data gate is written as $U^\adj$.
Relative to $P_-^T$ its record is $(\det U)^{d-1}[(U\otimes I)\ket{\Phi_d}]^{\otimes2}$.
The two tensor factors have both symmetric and antisymmetric support.
Their first rows have lengths two and one, so the determinant shift gives $w=d+1$.
The single-phase bound forces at least $2d-2$ additional calls for this record, attained by conjugating the other half of each pair.
The total is $d^2+2d-1$.
In contrast, the unrestricted clean minimum is $d^2+d-1$.
Hence at the earliest delivery the \emph{optimized} total is one of these two integers by Proposition~\ref{prop:common}, matching Section~5.2 of Ref.~\cite{chen2026exact}.
The example alone does not select between them.

\paragraph*{The optimal local circuit.}
We now weaken exactness to agreement through second order at a single known device, taken to be $I$.
All directions must use the same circuit.
At $U=e^{\iu tH}$, $H=H^\adj$, $\|H\|_{\rm op}\le1$, require $\|W_q(U)-e_H(t)\otimes F(U)\|_{\rm op}=O(|t|^3)$ uniformly in $H$ as $t\to0$ at fixed $d$.
The unit vector $e_H(t)$ may vary freely, or only by a phase for local reset.
The targets here are $P_-,P_+^T,P_-^T$, with determinant phases absorbed into the record.

\begin{proposition}[Second-order simulation]\label{prop:local}
For $d\ge3$ the two local minima coincide. They are $d-1$ for conjugation, $d+1$ for transposition and $d^2-1$ for inversion. At each minimum $q$, local reset achieves $\|W_q(e^{\iu tH})-\omega_H(t)\ket{0}\otimes F(e^{\iu tH})\|_{\rm op}\le(q|t|)^3/3$ with $|\omega_H(t)|=1$ for every $t\in\R$ and $H=H^\adj$ satisfying $\|H\|_{\rm op}\le1$.
\end{proposition}
\begin{proof}
\emph{Necessity.} Use the differential argument of Ref.~\cite{odake2025analytical}.
Write $F(e^{\iu tH})=e^{\iu tG_F(H)}$.
The normalized partial trace over the data after multiplication by $F(U)^\adj$ recovers $e_H(t)$ up to $O(|t|^3)$ by an analytic expression.
Its derivative is real-linear in $H$ and tangent to the unit sphere.
Let $V_j$ be the prefix isometry immediately before call $j$ at $I$.
Differentiating $W_q(I)^\adj W_q(e^{\iu tH})$ at zero and dividing by $\iu$ cancels every suffix, giving
\begin{equation}\label{eqn:local-generator}
 \sum_{j=1}^q V_j^\adj(I\otimes H)V_j=G_F(H)+\tr(BH)I ,
 \qquad B=B^\adj,\qquad \tr B=q-k .
\end{equation}
The trace follows by setting $H=I$.
The complex-linear extension is completely positive.
In the order above, $G_F(H)$ is $\tr(H)I-H^T$, $H^T$ or $\tr(H)I-H$.
The unnormalized Choi matrices are respectively $J_{G_F}= I-S$, $S$, $I-d\ketbra{\Phi_d}{\Phi_d}$, where $S$ is swap.
Positivity requires $J_{G_F}+B^T\otimes I\succeq0$.
Average over $V\otimes V$ for the first two matrices and $V^*\otimes V$ for the last, with Haar $V$.
This leaves $J_{G_F}$ fixed and replaces $B^T$ by $aI$ with $a=(q-k)/d$.
The least allowed $a$ is $0,1,d-1$, respectively.
This proves all three bounds using only first derivatives.

\emph{Attainment.} Conjugation is exact by antisymmetric encoding.
For either remaining target take the smallest allowed $q$, so $q\ge4$.
The map $\Phi(H)=(G_F(H)+a\tr(H)I)/q$ is unital and completely positive.
Factor its Choi matrix to obtain an isometry $V$ with $\Phi(H)=V^\adj(I\otimes H)V$.
Put $\Pi=VV^\adj$, $D_z=\Pi+z(I-\Pi)$ for $|z|=1$.
Between encoding and decoding use $q$ conjugated calls to $U$ $D_{z_j}^\adj(I\otimes U)D_{z_j}=e^{\iu t A_j}$, $A_j=D_{z_j}^\adj(I\otimes H)D_{z_j}$.
Choose the phases in palindromic order with sum zero.
For even $q$ use all $q/2$ roots of unity followed by their reverse.
For odd $q=2n+1$ put $1$ in the middle and choose the first $n$ phases to sum to $-1/2$, then reflect them.
Such a sum is possible for $n\ge2$ since two unit vectors fill the disk of radius two and each additional vector enlarges the disk by one.

The zero sum cancels the off-diagonal blocks of $A=\sum_j A_j$ relative to $\Pi$.
Thus $AV=V(G_F(H)+a\tr(H)I)$.
Reflection pairs cancel $\sum_{j<\ell}[A_j,A_\ell]$, so the product and $e^{\iu tA}$ agree through second order.
Their third derivatives each have norm at most $q^3$ by the product rule and unitarity.
Taylor's theorem gives the claimed error.
On the code space the comparison exponential applies $F(U)$ with phase $e^{\iu ta\tr H}$.
A fixed unitary decoding the code space returns the workspace to its initial state to the same accuracy.
\end{proof}
More generally, this construction works whenever $q\ge4$, the target satisfies $F(e^{\iu tH})=e^{\iu tG_F(H)}$ with $G_F(H)$ real-linear in $H$, and $(G_F(H)+\tr(BH)I)/q$ is unital and completely positive for some $B=B^\adj$.
It is local in the device.
When $F$ is multiplicative or anti-multiplicative, for any known center $U_0$ one can replace the oracle by $U_0^\adj U$ and restore the known factor $F(U_0)$ on the output or input side, respectively, while for $P\oplus P^T$ one restores $P(U_0)\oplus I$ on the output and $I\oplus P(U_0)^T$ on the input.
No uniform accuracy away from that center follows.

\subsection{Normalized query costs, diagram geometry, and composition}\label{subsec:shape}

For degree $k$, let $a_{\rm loc}=(Q_{\rm loc}(F)-k)/d$.
In an exact $q$-call circuit, each record diagram has $q-k$ cells, hence mean row length $a=(q-k)/d$ over $d$ rows.
Let $w=\max_\lambda\lambda_1$ be the largest width in the support.
Minimize $a,w$ separately over exact circuits to obtain $a_*,w_*$.
By Proposition~\ref{prop:common}, $Q_{\rm env}(F)=k+da_*$ and $Q_{\rm clean}(F)=k+dw_*$.
Exactness implies local agreement and width bounds mean row length, so $a_{\rm loc}\le a_*\le w_*$.

For $d\ge3$, Table~\ref{tab:cost} gives the local-to-global gap $d(a_*-a_{\rm loc})$ and reset gap $d(w_*-a_*)$ between separately optimized circuits.
The cost of erasing a particular record depends on the delivery circuit (Appendix~\ref{appendix:records}).
For example, the $(d^2+1)$-call inversion circuit in Section~\ref{subsec:common} requires $d^2+2d-1$ total calls with reset, compared with the optimum $d^2+d-1$.
Conjugation ($P_-$) has $a_{\rm loc}=a_*=w_*=0$.
Inversion ($P_-^T$) has $a_{\rm loc}=d-1$, $a_*=d-1+2/d$, and $w_*=\lceil a_*\rceil=d$~\cite{chen2026exact}, so $w_*/a_*\to1$ under order reversal and rounding adds at most $d$ queries.
Transposition ($P_+^T$) has $a_{\rm loc}=1$, $a_*=(\tfrac14+o(1))\ln d$, and $w_*=(\tfrac12+o(1))\ln d$ (Theorem~\ref{thm:main}), so both gaps grow with $d$.
When $k=o(da_*)$, $Q_{\rm clean}/Q_{\rm env}\to2$ requires $w_*\sim2a_*$, as realized by transposition.
For transposition, the ratio of minimum width to minimum mean row length thus approaches two, reflecting the two displacements in Appendix~\ref{appendix:lower}.

Since $P_-(U^T)=(\det U)U^\adj$, calling an optimal transpose circuit in each of the $d-1$ conjugation queries uses $(d-1)\Qenv(d)=(\tfrac14+o(1))d^2\ln d$ queries.
Direct inversion uses $d^2+1$ queries~\cite{chen2026exact}, saving a logarithmic factor.
By Proposition~\ref{prop:common} for $P_-$, coherent choice of $U^*\oplus U^\adj$ up to the shared $\det U$ phase has the same feasible $q$ and $(q,Q)$ as $U^\adj$.
The gate and workspace costs of the required basis changes remain open.\par
\end{document}